\documentclass[12pt,letterpaper]{article}

\usepackage[margin=1in]{geometry}
\usepackage[T1]{fontenc}
\usepackage[utf8]{inputenc}
\usepackage{lmodern}
\usepackage{microtype}
\usepackage{amsmath,amssymb,amsthm}
\usepackage{booktabs,array,tabularx}
\usepackage{graphicx}
\usepackage{float}
\usepackage{setspace}
\usepackage[authoryear,round]{natbib}
\usepackage[colorlinks=true,linkcolor=blue!60!black,citecolor=blue!60!black,urlcolor=blue!60!black]{hyperref}

\usepackage[final]{provenance}

\pvdef{lean}{paper/provenance_metrics.json}{lean.}
\pvdef{sim}{paper/provenance_metrics.json}{sim.}
\pvdef{corp}{paper/provenance_metrics.json}{corpus.}
\pvdef{aud}{paper/provenance_metrics.json}{audit.}

\graphicspath{{./}{../}}

\newtheorem{proposition}{Proposition}

\title{\textbf{When Should We Cluster Standard Errors in Repeated-Measures Survey Experiments? Finite-Population Inference and Moderator-Free Treatment-Effect Heterogeneity}\thanks{I thank Andy Eggers for helpful discussions and Google DeepMind for early access to Co-Scientist Workbench. An early version of this research formed part of my doctoral thesis \citep{RobinsonThomas2020TEoM}. I used general AI tools (Claude) and Google's Co-Scientist Workbench to conduct new analysis, run simulations, implement formal verification of key statistical claims, and assist with paper drafting. Further details appear in the main paper and Online Supplement. The latest replication code, software packages, proofs, and verification code can be found at \url{https://github.com/tsrobinson/clustered_errors}.}}

\author{Thomas S. Robinson\\
\small Department of Methodology, London School of Economics\\
\small \texttt{t.robinson7@lse.ac.uk}}

\date{December 2026}

\begin{document}
\maketitle

\begin{abstract}
  \noindent Researchers running repeated-measures survey experiments---conjoints, repeated vignettes, and multi-round factorials---routinely cluster standard errors by respondent. From a design-based perspective, however, whether to cluster depends on the target estimand rather than respondents' baseline idiosyncrasies. Under independent round randomization and no carryover, baseline within-individual correlations cancel using unclustered robust standard errors. Clustering therefore captures sampling uncertainty when generalizing to a broader population (PATE) but is unnecessary for the experimental sample (SATE). I introduce small-round variance estimators interpolating between sample and population targets, including a sharpened estimator improving on Neyman's finite-population bound. Because the clustered-minus-robust gap isolates cross-round covariance in individual treatment effects, rescaling that same gap also yields a fast, covariate-free heterogeneity test and estimator. Across simulations and \pv[corp]{33}{included_studies} published political science experiments (\pv[corp]{61,475}{n_respondents_total} respondents, \pv[aud]{419}{n_contrasts_ok} contrasts), shifting between population and sample targets flips only \pv[aud]{2.9}{flip_c3_pct_1d}\% of significance calls (\pv[aud]{0}{flip_tier1_qdoc_n}/\pv[aud]{80}{n_contrasts_tier1} at documented elite sampling shares). Yet \pv[aud]{40.3}{c4_bh_pct_1d}\% of contrasts across \pv[aud]{26}{c4_bh_studies}/\pv[corp]{33}{included_studies} studies exhibit detectable heterogeneity (typical spread \pv[aud]{0.34}{dl_re_sqrt_sd_2d} outcome SDs), of which linear covariate interactions explain a median of just \pv[aud]{4.9}{mod_r2_med_pct_1d}\% in-sample.
\end{abstract}


\clearpage

\doublespacing

\section{Introduction}\label{sec:intro}

Repeated-measures survey experiments are a workhorse of political science. Across paired conjoints \citep{HHY2014}, repeated vignettes \citep{eggers2018_jop,gift2026_jeps}, and multi-round factorials \citep{animosity2020_ajps,conspiracy2023_jeps}, researchers routinely pool respondent-round observations in ordinary least squares (OLS) and use respondent-clustered standard errors. These errors are typically justified by pointing to within-individual correlations between observations that would otherwise understate uncertainty.

From a design-based perspective, however, that intuition is incomplete \citep{AAIW2023,DeebDeChaisemartin2022,CHLS2026}. Since treatment is freshly randomized each round, a respondent's baseline idiosyncrasy shifts treated and control rounds alike and cancels out of the treatment contrast on average. Hence, under independent round randomization and the common assumption of no carryover, baseline outcome correlation introduces \emph{zero} asymptotic bias into unclustered heteroskedasticity-robust variance estimators. By contrast, when respondents differ systematically in how they react to \emph{treatment}, a given respondent's treated rounds shift consistently relative to their control rounds, inducing positive cross-round correlation in the very treatment-weighted residuals that cluster-robust estimators use. As this paper demonstrates, the difference between clustered and unclustered variance estimates therefore isolates \emph{persistent cross-round treatment-effect covariance}---a direct and model-free measure of persistent treatment effect heterogeneity.

This finding yields two important and practical applications for researchers, separating this approach from prior design-based clustering work. First, it delivers feasible finite-population variance estimation for short survey panels. While \citet{AAIW2023} link clustering to the sampled population share between the sample average treatment effect (SATE) and population average treatment effect (PATE), their causal cluster variance (CCV) randomly splits each respondent's rounds into halves needing both arms, while their two-stage cluster bootstrap (TSCB) requires treatment variation within each sampled respondent---both of which degrade or fail in surveys fielding ten or fewer rounds. I derive plug-in estimators valid from two rounds onward without cluster splitting, including a sharpened finite-population variance estimator that tightens Neyman's conservative SATE bound \citep{Neyman1923,AronowGreenLee2014} while guaranteeing non-negative variance without ad-hoc flooring.

Second, and often more consequential substantively, rescaling the variance gap repurposes respondent clustering as a \emph{moderator-free} estimator and calibrated one-sided test for persistent individual treatment-effect heterogeneity---bridging econometric cluster-level testing \citep{MNW2023b} and biostatistics work on replicate crossover interactions \citep{Senn2016}. This diagnostic complements existing heterogeneity methods in three ways. First, unlike subgroup interactions \citep{LeeperHoboltTilley2020} and covariate-based machine learning approaches (\texttt{cjbart}; \citealt{RobinsonDuch2024}), it does not depend on pre-specifying or measuring the relevant moderators. Second, unlike random-slope mixed-effects models \citep{BarrEtAl2013,BatesEtAl2015,BolgerEtAl2019}, it avoids severe false-positive inflation under treatment-arm heteroskedasticity. Third, it remains identified even with few rounds, where respondent-level regressions (IMCEs; \citealt{Zhirkov2022}) are noisy or underidentified. Crucially, we find that adding tasks yields far larger power gains per observation than expanding the respondent pool.

Alongside Monte Carlo benchmarks of theoretical performance, I re-evaluate \pv[corp]{33}{included_studies} published experiments (\pv[corp]{61,475}{n_respondents_total} respondents, \pv[aud]{419}{n_contrasts_ok} contrasts) using these tools. In practice, I find that target-population standard-error shifts rarely overturn conclusions: clustering inflates standard errors by a median factor of \pv[aud]{1.0241}{med_r_cr0_base}, PATE-to-SATE adjustments flip only \pv[aud]{2.9}{flip_c3_pct_1d}\% of 95\% calls, and \pv[aud]{0}{flip_tier1_qdoc_n}/\pv[aud]{80}{n_contrasts_tier1} elite contrasts flip at documented sampling shares---though near-census frames cut standard errors by up to \pv[aud]{10.2}{toral_max_red_pct}\% \citep{toral2024_ajps}. In contrast, however, I find that persistent heterogeneity is widespread and largely missed by linear subgroup models: \pv[aud]{40.3}{c4_bh_pct_1d}\% of contrasts across \pv[aud]{26}{c4_bh_studies}/\pv[corp]{33}{included_studies} studies (\pv[aud]{78.8}{c4_bh_studies_pct}\%) show detectable heterogeneity, whereas linear covariate interactions explain little either in-sample (\pv[aud]{8.5}{mod_pooled_all_r2_pct}\% pooled; \pv[aud]{4.9}{mod_r2_med_pct_1d}\% median among significant contrasts) or under cross-fitting (\pv[aud]{-12.0}{mod_cf_pooled_all_r2_pct}\% pooled; \pv[aud]{0.0}{mod_cf_med_trunc_pct}\% truncated median). These two findings are mathematically consistent: at five independent rounds, even heterogeneity of $0.25$ outcome SDs inflates standard errors by roughly 3\%---barely shifting $p$-values---yet represents individual dispersion comparable to or larger than typical average treatment effects.

The remainder of this paper proceeds as follows. Section~\ref{sec:theory} develops the theory (with proofs in Online Supplement Section~A). Section~\ref{sec:sim} validates and benchmarks the estimators, Section~\ref{sec:audit} audits the empirical corpus, and Section~\ref{sec:conclusion} outlines a practitioner workflow and limitations to help guide use of these new tools.

\section{What Does Respondent Clustering Identify?}\label{sec:theory}

This section presents the design-based setup, main theoretical results, and applied design adjustments (self-contained proofs in Online Supplement Section~A).

\subsection{Setup}\label{subsec:setup}

Suppose we sample $N$ respondents without replacement from a finite population of $M$ individuals (with sampled share $q = N/M$), each completing $J \ge 2$ rounds ($j = 1, \dots, J$). Binary treatment $D_{ij} \in \{0, 1\}$ yields potential outcomes $Y_{ij}(1), Y_{ij}(0)$, unit-round effect $\tau_{ij} = Y_{ij}(1) - Y_{ij}(0)$, and respondent mean $\bar{\tau}_i = \frac{1}{J}\sum_{j=1}^J \tau_{ij}$.

The target population average treatment effect estimand $\tau_{\mathrm{PATE}} = \frac{1}{MJ}\sum_{i=1}^M\sum_{j=1}^J \tau_{ij}$ equals the sample average treatment effect $\tau_{\mathrm{SATE}}$ when $q = 1$. Substantively, the two targets differ in whether uncertainty reflects \emph{sampling} new respondents. For the PATE ($q \to 0$), heterogeneous individual effects mean that drawing a different sample of respondents shifts the average effect, and respondent clustering captures that across-respondent sampling variance \citep{AAIW2020,AAIW2023}. For the SATE ($q = 1$)---which applies both to near-census elite frames and when researchers explicitly condition inference on a non-probability convenience sample---the respondent pool is fixed, so only round-level randomization uncertainty remains.

I maintain four baseline assumptions: (A1)~\emph{no interference and no carryover}, $Y_{ij} = Y_{ij}(D_{ij})$ (relaxed in Section~\ref{subsec:design_table}); (A2)~\emph{simple random sampling without replacement} with share $q = N/M$; (A3)~\emph{independent round-level randomization} with constant probability $p$; and (A4)~\emph{standard regularity conditions} with both arms observed (Online Supplement Section~A). Assumption~(A3) allows distinct vignette scenarios across rounds when treatment is freshly randomized, but excludes \emph{within-respondent treatment balancing} (e.g., forcing exactly $J/2$ treated rounds), which induces negative treatment correlation and breaks baseline cancellation, biasing the variance gap downward.

\subsection{Theory}\label{subsec:core_claims}

For pooled OLS $\hat{\tau} = \bar{Y}_1 - \bar{Y}_0$, the treatment-weighted residual (score) for individual $i$ in round $j$ is $u_{ij} = (D_{ij} - \bar{D})\hat{e}_{ij}$. Robust variance ($\hat{V}_{\mathrm{HC0}}$) sums $u_{ij}^2$, while respondent-clustered variance ($\hat{V}_{\mathrm{CR0}}$) squares respondent score sums $(\sum_{j=1}^J u_{ij})^2$. Their difference---the ``variance gap'' $C$---isolates cross-round score co-movement, $c_i = \big(\sum_{j=1}^J u_{ij}\big)^2 - \sum_{j=1}^J u_{ij}^2$:
\begin{equation}\label{eq:ci_C}
  C \equiv \hat{V}_{\mathrm{CR0}} - \hat{V}_{\mathrm{HC0}} = \frac{1}{\big[NJ\,\bar{D}(1 - \bar{D})\big]^2}\sum_{i=1}^N c_i.
\end{equation}

Up to arm-mean estimation error, each score decomposes into baseline and treatment-effect terms:
\[
  u_{ij} \approx (D_{ij} - p)\big(Y_{ij}(0) - \mu_0\big) + D_{ij}(1 - p)(\tau_{ij} - \tau_{\mathrm{PATE}}).
\]
Fresh randomization ensures $\mathbb{E}[D_{ij} - p] = 0$, so baselines $Y_{ij}(0)$ cancel in expectation regardless of serial correlation, leaving expected score $p(1 - p)(\tau_{ij} - \tau_{\mathrm{PATE}})$. Independent randomization across distinct rounds $j \neq k$ yields expected product $p^2(1 - p)^2(\tau_{ij} - \tau_{\mathrm{PATE}})(\tau_{ik} - \tau_{\mathrm{PATE}})$. Averaging across ordered round pairs defines cross-round treatment-effect covariance:
\begin{equation}\label{eq:sigma_tau_sq}
  \sigma_\tau^2 = \frac{1}{MJ(J-1)}\sum_{i=1}^M \sum_{j \neq k} (\tau_{ij} - \tau_{\mathrm{PATE}})(\tau_{ik} - \tau_{\mathrm{PATE}})
  = \mathrm{Var}(\bar{\tau}_i) - \frac{1}{J - 1}\bar{s}_{\tau,\mathrm{within}}^2,
\end{equation}
where $\mathrm{Var}(\bar{\tau}_i) = M^{-1}\sum_{i=1}^M (\bar{\tau}_i - \tau_{\mathrm{PATE}})^2$ and $\bar{s}_{\tau,\mathrm{within}}^2 = (MJ)^{-1}\sum_{i,j} (\tau_{ij} - \bar{\tau}_i)^2$.

Equation~\eqref{eq:sigma_tau_sq} defines a \emph{two-tier identification} structure. Under Assumptions~(A1)--(A4), $\sigma_\tau^2$ is a signed cross-round covariance that can even be negative if respondent effects reverse across rounds without carryover (Online Supplement Section~A); its positive part $\max(\sigma_\tau^2, 0) \le \mathrm{Var}(\bar{\tau}_i)$ provides a nonparametric \emph{lower bound} on between-respondent effect variance. Under a stronger stability assumption, $\sigma_\tau^2 \ge 0$ \emph{point-identifies} persistent heterogeneity---equaling $\mathrm{Var}(\bar{\tau}_i)$ under constant individual effects ($\tau_{ij} = \bar{\tau}_i$), or the variance of latent context-averaged respondent effects when round contexts are drawn i.i.d.\ (while \eqref{eq:sigma_tau_sq} still holds for the realized $J$-round average $\bar{\tau}_i$)---justifying $\sigma_\tau = \sqrt{\sigma_\tau^2}$ and $R^2_{\mathrm{het}} \in [0, 1]$. Notably, random, one-off variation in how a respondent answers a single task or round---``transient round noise''---alone cannot generate $\sigma_\tau^2 > 0$.

\begin{proposition}[Main results]\label{prop:core}
  Under Assumptions~(A1)--(A4) with balanced $J \ge 2$ and $N \to \infty$, let $\hat{V}_{\mathrm{HC2}}$ be leverage-adjusted robust variance and $\mathrm{Var}(\hat{\tau})$ total sampling-and-randomization variance (randomization variance alone at $q = 1$):
  \begin{enumerate}
    \item[\textbf{(1)}] \emph{(Variance-gap identification.)} $NJ\,C \xrightarrow{p} (J - 1)\sigma_\tau^2$, regardless of baseline correlation $\rho_\varepsilon$. Under constant effects ($\sigma_\tau^2 = 0$), $\hat{V}_{\mathrm{HC2}}$ and $\hat{V}_{\mathrm{CR0}}$ are asymptotically equivalent.
    \item[\textbf{(2)}] \emph{(Interpolated finite-population variance.)} The feasible small-$J$ plug-in estimator
          \begin{equation}\label{eq:c2}
            \hat{V}(q) = \hat{V}_{\mathrm{HC2}} + (1 - q)\,C
          \end{equation}
          interpolates continuously from clustered PATE ($q = 0$) to unclustered SATE ($q = 1$), is deterministically non-negative, and is asymptotically conservative for $\mathrm{Var}(\hat{\tau})$ (recovering Neyman's bound at $q = 1$).
    \item[\textbf{(3)}] \emph{(Sharpened finite-population variance.)} Setting $C_{\mathrm{sharp}} = \frac{C}{J - 1}$,
          \begin{equation}\label{eq:c3}
            \hat{V}_{\mathrm{sharp}}(q) = \hat{V}_{\mathrm{HC2}} + (1 - q)\,C - q\max(C_{\mathrm{sharp}}, 0)
          \end{equation}
          is deterministically non-negative without flooring and asymptotically conservative for $\mathrm{Var}(\hat{\tau})$, strictly tightening $\hat{V}(q)$ whenever $q > 0$ and $\sigma_\tau^2 > 0$ (exact when $\tau_{ij} = \bar{\tau}_i$).
    \item[\textbf{(4)}] \emph{(Variance-gap heterogeneity estimator and test.)} The rescaled variance gap
          \begin{equation}\label{eq:c4}
            \hat{\sigma}_\tau^2 = \frac{NJ}{J - 1}\,C
          \end{equation}
          consistently estimates $\sigma_\tau^2$ without covariates or distributional assumptions. Standardized by the sample SD of $c_i$ ($T$) or an influence-function SE ($\mathrm{SE}_{\mathrm{IF}}$; Online Supplement Section~A), both one-sided tests $T$ and $T_{\mathrm{IF}} = \hat{\sigma}_\tau^2/\mathrm{SE}_{\mathrm{IF}}$ converge to $\mathcal{N}(0, 1)$ under constant effects, while $\mathrm{SE}_{\mathrm{IF}}$ remains valid under heterogeneity ($\sigma_\tau^2 > 0$) at $q = 0$.
  \end{enumerate}
\end{proposition}

Three subtleties refine Proposition~\ref{prop:core}(2)--(3). First, when round contexts (e.g., conjoint profiles) are redrawn each round and the estimand is respondents' context-averaged SATE, $\hat{V}_{\mathrm{sharp}}(q)$ is asymptotically exact (whereas $\hat{V}(q)$ overstates variance by $q\sigma_\tau^2$); under fixed realized contexts, $\hat{V}_{\mathrm{sharp}}(q)$ remains conservative. Second, zero-truncation in \eqref{eq:c3} guarantees non-negativity at the cost of a minor constant-effect coverage dip ($\le 0.3$~pp at $J \in \{2, 3\}, q = 1$), which untruncated $\hat{V}_{\mathrm{lin}}(q) = \hat{V}_{\mathrm{HC2}} + (1 - q)C - q C_{\mathrm{sharp}}$ removes (Online Supplement Section~B). Third, under elite nonresponse, treating $q = N/M$ as simple random sampling without replacement assumes ignorable nonresponse; otherwise intermediate $q$ values serve as bounds between $q = 0$ and $q = 1$.

Methodologically, Proposition~\ref{prop:core} extends \citet{AAIW2023}, \citet{DeebDeChaisemartin2022}, and \citet{CHLS2026} from cluster-splitting estimators that fail at small $J$ to plug-in estimators valid for $J \ge 2$. It also offers a repeated-measures route to tightening Neyman's bound alongside \citet{AronowGreenLee2014}, and builds on \citet{MNW2023b}'s score-variance test to produce a heterogeneity estimator paralleling replicate crossover interactions \citep{Senn2016}. Proofs for Proposition~\ref{prop:core} and the design adjustments below appear in Online Supplement Section~A.

\subsection{Design Adjustments for Practitioners}\label{subsec:design_table}

The main results above pertain to balanced two-arm designs. Where particular repeated-measures designs, like conjoints, add additional complexity, specific adjustments are needed to the variance estimation to preserve validity. Table~\ref{tab:practitioner} summarizes these adjustments across common repeated-measures contexts.

\begin{table}[!htbp]
  \centering
  \caption{Required Design Adjustments for Variance Estimation and Heterogeneity Testing}
  \label{tab:practitioner}
  \footnotesize
  \setlength{\tabcolsep}{4pt}
  \renewcommand{\arraystretch}{1.14}
  \begin{tabularx}{\textwidth}{>{\raggedright\arraybackslash}p{2.55cm} >{\raggedright\arraybackslash}p{4.55cm} >{\raggedright\arraybackslash}X}
    \toprule
    \textbf{Design Feature}                                                                                                                                                                    & \textbf{Why the Naive Formula Fails} & \textbf{Practical Adjustment} \\
    \midrule
    \textbf{Unequal rounds ($J_i$)}                                                                                                                                                            &
    Global scaling under-covers if heterogeneity concentrates in high-$J_i$ units; naive $T$ miscalibrates if $J_i$ correlates with $\bar{\tau}_i$.                                            &
    Scale each $c_i$ by $\frac{1}{J_i-1}$ in $C_{\mathrm{sharp}}$ and use unequal-$J_i$ $T_{\mathrm{IF}}$.                                                                                                                                                            \\
    \addlinespace[2pt]
    \textbf{Forced-choice conjoints ($K \ge 2$)}                                                                                                                                               &
    Zero-sum choices couple profiles within tasks, biasing profile-level $C$ even under constant effects (downward in paired $K = 2$ binary tasks; upward under linear continuous allocation). &
    Aggregate scores within each task, treating tasks $T$ as the independent unit.                                                                                                                                                                                    \\
    \addlinespace[2pt]
    \textbf{Multi-attribute / restricted}                                                                                                                                                      &
    Omitting correlated attributes or prohibitions biases AMCEs and $C$; with $L \ge 3$ levels, variance depends on the baseline \citep{LeeperHoboltTilley2020}.                               &
    Estimate attributes jointly, apply IPW or common-support stratification, and check baseline sensitivity.                                                                                                                                                          \\
    \addlinespace[2pt]
    \textbf{Covariates \& respondent FEs}                                                                                                                                                      &
    Respondent FEs wipe out $C$ at $J = 2$ and shrink $\hat{\sigma}_\tau^2$ at $J \ge 3$ (to \pv[lean]{0.556}{phi_fe_J4_p05_dec} at $J = 4, p = 0.5$).                                         &
    Use pooled OLS with additive or \citet{Lin2013} covariates and stratum FEs; avoid respondent FEs.                                                                                                                                                                 \\
    \addlinespace[2pt]
    \textbf{Fatigue \& survey weights}                                                                                                                                                         &
    Round-varying effects bias $\hat{\sigma}_\tau^2$ downward; squared-weight WLS distorts cross-round persistence.                                                                            &
    Check round FEs and round-by-treatment interactions; weight $c_i$ linearly (Supplement Section~A).                                                                                                                                                                \\
    \addlinespace[2pt]
    \textbf{Lag persistence \& small $N$}                                                                                                                                                      &
    Interactive carryover or lag-varying effects bias adjacent pairs; asymptotic cutoffs under-cover at small $N$.                                                                             &
    Run $T_{\mathrm{carry}}$ for $J, T \ge 4$. For $N \le 100$, use CR2 with $t_{N-1}$ critical values.                                                                                                                                                               \\
    \bottomrule
  \end{tabularx}
\end{table}

Briefly, two adjustments are worth expanding on given their ubiquity in applied work. First, in forced-choice conjoints ($K \ge 2$ profiles across $T$ tasks), zero-sum choices link residuals within each task even under constant effects. To overcome this issue, we can compare respondent-clustered against \emph{task}-clustered variance ($\mathbf{C}_{\mathrm{cross}} = \hat{\mathbf{V}}_{\mathrm{CR0}} - \hat{\mathbf{V}}_{\mathrm{task}}$), which eliminates within-task pairs identically and restores Proposition~\ref{prop:core} over $T$ tasks ($\hat{\sigma}_\tau^2 = \frac{NT}{T-1}C_{\mathrm{cross}}$ and $C_{\mathrm{cross,sharp}} = \frac{C_{\mathrm{cross}}}{T-1}$). Second, under first-order carryover, additive lagged effects average out like baselines, whereas \emph{interactive} carryover contaminates only consecutive pairs ($|j - k| = 1$). Hence, we can actually compare consecutive and non-consecutive pairs to generate a diagnostic for interactive carryover ($T_{\mathrm{carry}}$) whenever $J \ge 4$ (or $T \ge 4$ tasks in forced-choice conjoints).\footnote{Strictly, $T_{\mathrm{carry}}$ tests whether treatment-effect persistence varies with temporal distance: non-stationary respondent-by-round effects can also induce lag dependence without carryover, so reading rejection specifically as interactive carryover requires stationary direct effects \citep{LiuZhang2026}. Conversely, non-rejection of $T_{\mathrm{carry}}$ cannot exclude interactive carryover: heterogeneous carryover terms in the adjacent-pair shift can cancel, higher-order ($\ge 2$-round) carryover can bias non-adjacent pairs as well, and power is limited at small $J$ or $T$ (Online Supplement Section~A).}

\section{Monte Carlo Validation and Benchmarking}\label{sec:sim}

To validate Proposition~\ref{prop:core} and Table~\ref{tab:practitioner}, I evaluate these estimators across a \pv[sim]{3,120}{vg_cells}-cell main validation grid fixing $\rho_\varepsilon = 0.5$ and crossing $N \in \{200, 500, 1{,}000, 2{,}000\}$, $J \in \{2, 3, 5, 10, 20\}$, $p \in \{0.2, 0.5\}$, and six $q \in [0, 1]$ ($240$ base cells) with one constant-effect null ($\sigma_\tau = 0$; $240$ cells) plus four nonzero levels $\sigma_\tau \in \{0.1, 0.25, 0.5, 1.0\}$ across three shapes (normal, skewed, two-point; $2{,}880$ cells), alongside power-map and analytical edge-case suites varying $\rho_\varepsilon \in \{0.1, 0.5, 0.9\}$ plus conjoint, design-departure, and competitor benchmarks (\pv[sim]{4,198}{total_cells} cells, \pv[sim]{5,000}{reps_per_cell} replications per cell; Online Supplement Section~B). Because finite simulations introduce Monte Carlo error, I allow three Monte Carlo standard errors ($\pm 0.0092$) around the nominal 95\% coverage and 5\% size targets: a confidence interval satisfies valid coverage when empirical coverage is $\ge \pv[sim]{0.9408}{tol_cov}$, and a test satisfies valid size when null rejection is $\le \pv[sim]{0.0592}{tol_size}$. Because overly wide intervals can trivially exceed 95\% coverage, I also evaluate how closely coverage tracks $0.95$ from above (and compare interval widths directly in Section~\ref{subsec:sim_bench}).

\subsection{Coverage, Size, and Statistical Power}\label{subsec:sim_core}

Across the \pv[sim]{3,120}{vg_cells}-cell main grid (Table~\ref{tab:sim_bench}), $\hat{V}(q)$ and $\hat{V}_{\mathrm{sharp}}(q)$ satisfy valid 95\% coverage in over 99\% of cells with zero negative variances, and $T$ and $T_{\mathrm{IF}}$ control null size in 100\% of null cells. Crucially, this coverage is not achieved through overly wide intervals: baseline $\hat{V}(q)$ averages $0.9509$ overall (rising to a maximum of $0.9738$ at $q = 1$ under strong heterogeneity, reflecting Neyman's conservative bound), whereas sharpened $\hat{V}_{\mathrm{sharp}}(q)$ removes that excess conservatism, averaging $0.9489$ with a maximum of just $0.9596$---placing $98.9\%$ of all cells inside the two-sided band $[0.9408, 0.9592]$ and never exceeding $0.9586$ at $q = 1$. The rare under-coverage misses (\pv[sim]{8}{vg_c2_miss_n} for $\hat{V}(q)$, \pv[sim]{19}{vg_c3_miss_n} for $\hat{V}_{\mathrm{sharp}}(q)$) sit mostly at $N = 200, p = 0.2$ within $0.004$ of tolerance.

Conjoint (\pv[sim]{170}{cg_total_cells} cells) and design-departure (\pv[sim]{128}{st_total_cells} cells) simulations confirm Table~\ref{tab:practitioner}: applying the unaggregated profile-level heterogeneity test to continuous forced-choice tasks produces up to a 99.6\% false-positive rate under constant effects, whereas aggregating scores within tasks passes 100\% of forced-choice coverage (\pv[sim]{52}{cg_fc_c2_pass}/\pv[sim]{52}{cg_fc_cells}) and null-size (\pv[sim]{32}{cg_fc_null_t_pass}/\pv[sim]{32}{cg_fc_null_cells}) benchmarks.

\begin{table}[!htbp]
  \centering
  \caption{Monte Carlo Validation Across $N, J, p, q$, and $\sigma_\tau$ ($\rho_\varepsilon = 0.5$)}
  \label{tab:sim_bench}
  \footnotesize
  \setlength{\tabcolsep}{2.5pt}
  \renewcommand{\arraystretch}{1.12}
  \begin{tabular*}{\textwidth}{@{\extracolsep{\fill}} l r r r r r @{}}
    \toprule
    \textbf{Estimator / Test} & \textbf{Nominal} & \textbf{Cells} & \textbf{Mean Rate} & \textbf{Worst Rate} & \textbf{Negative Var.} \\
    \midrule
    Interpolated variance $\hat{V}(q)$ & 0.950 & \pv[sim]{3,120}{vg_cells} & 0.9509 & \pv[sim]{0.9374}{vg_c2_min} & 0 \\
    Sharpened variance $\hat{V}_{\mathrm{sharp}}(q)$ & 0.950 & \pv[sim]{3,120}{vg_cells} & 0.9489 & \pv[sim]{0.9368}{vg_c3_min} & 0 \\
    Variance-gap test $T$ (null) & 0.050 & \pv[sim]{240}{vg_null_cells} & 0.0329 & \pv[sim]{0.0492}{vg_t_null_max} & --- \\
    Variance-gap test $T_{\mathrm{IF}}$ (null) & 0.050 & \pv[sim]{240}{vg_null_cells} & 0.0338 & \pv[sim]{0.0494}{vg_tif_null_max} & --- \\
    Symmetric $\pm 1.96\,\mathrm{SE}_{\mathrm{IF}}$ CI & 0.950 & \pv[sim]{3,120}{vg_cells} & 0.9388 & \pv[sim]{0.8118}{vg_sig_if_min} & --- \\
    \bottomrule
  \end{tabular*}
  \par\vspace{3pt}
  \begin{minipage}{\textwidth}
    \scriptsize\emph{Notes:} $5{,}000$ replications were run per cell. Pass rates against $\ge \pv[sim]{0.9408}{tol_cov}$: \pv[sim]{99.74}{vg_c2_pass_pct}\% for $\hat{V}(q)$, \pv[sim]{99.39}{vg_c3_pass_pct}\% for $\hat{V}_{\mathrm{sharp}}(q)$, \pv[sim]{59.36}{vg_sig_if_pass_pct}\% for symmetric Wald CIs; 100\% of null cells meet $\le \pv[sim]{0.0592}{tol_size}$. Across \pv[sim]{20}{boot_cells} bootstrap cells, $\mathrm{SE}_{\mathrm{IF}}/\mathrm{SE}_{\mathrm{boot}} \in [\pv[sim]{1.0039}{boot_se_ratio_min}, \pv[sim]{1.0128}{boot_se_ratio_max}]$.
  \end{minipage}
\end{table}

\begin{figure}[!htbp]
  \centering
  \includegraphics[width=\textwidth]{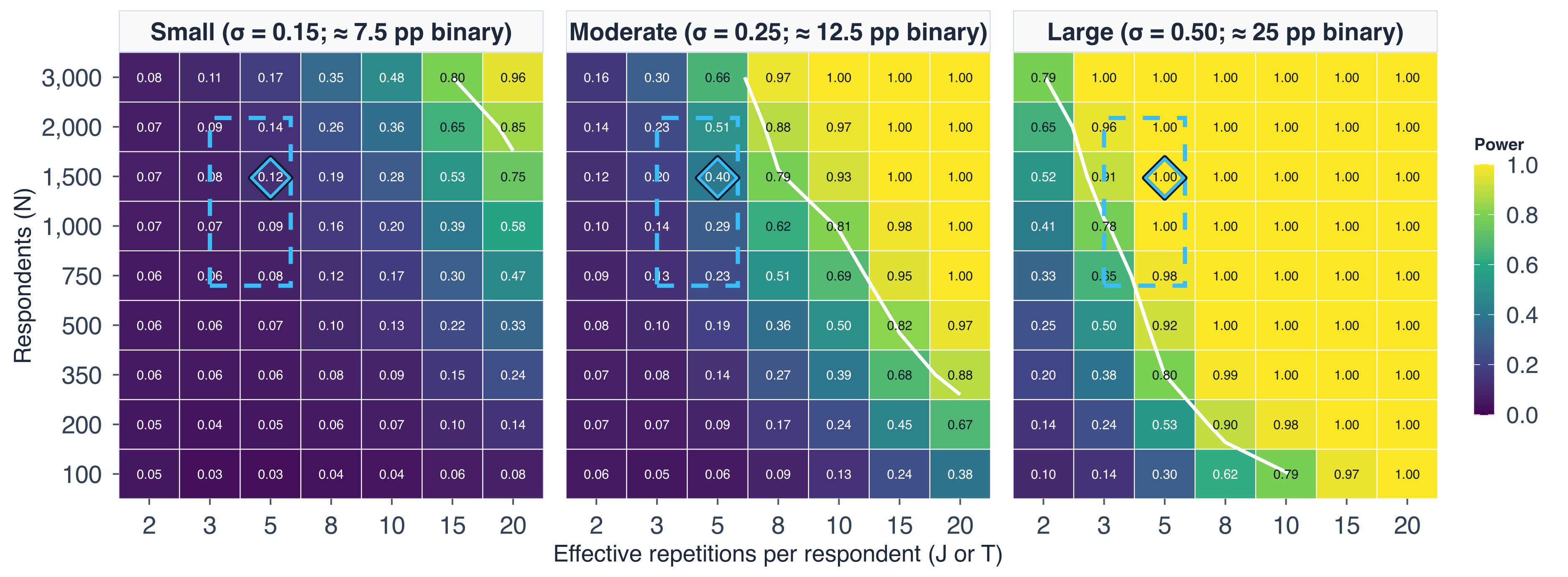}
  \caption{Power of the variance-gap test $T$ across $N$, effective repetitions ($J$ rounds or $T$ tasks), and standardized $\sigma_\tau \in \{0.15, 0.25, 0.50\}$ ($p = 0.5, \rho_\varepsilon = 0.5, \sigma_Y = 1$; $\approx 7.5, 12.5, 25$~pp on binary forced choice). Solid white curves mark 80\% power; the dashed box and diamond show the IQR and median effective-task $(N, T)$ design of the empirical studies audited in Section~\ref{sec:audit}.}
  \label{fig:power_map}
\end{figure}

Figure~\ref{fig:power_map} maps power for $T$. For experimental designs, \emph{adding independent rounds beats adding respondents} for a fixed response budget because within-respondent pairs grow quadratically in $J$ (or $T$). At $\sigma_\tau = 0.25, \rho_\varepsilon = 0.5$, starting from $N = 1{,}000, J = 5$ (power $0.29$), doubling $N$ reaches $0.51$, whereas doubling rounds reaches \pv[sim]{0.811}{pm_N1000_J10_rho05_sig25}. In paired forced-choice conjoints, therefore, since aggregation to tasks is necessary, ten profiles in five pairs yield only $T = 5$ and thus lower power than other repeated-measures designs. I also find that high baseline correlation mutes power without bias (\pv[sim]{0.898}{pm_N1000_J10_rho01_sig25} at $\rho_\varepsilon = 0.1$ vs.\ \pv[sim]{0.622}{pm_N1000_J10_rho09_sig25} at $\rho_\varepsilon = 0.9$). Typical five-task surveys ($N = 1{,}000$--$1{,}500$) reliably detect large dispersion ($\sigma_\tau = 0.50$, power $\ge 0.98$) but have low power against small ($0.09$--$0.12$) or moderate ($0.29$--$0.40$) dispersion, so short-panel nulls cannot rule out moderate heterogeneity.

Although $\mathrm{SE}_{\mathrm{IF}}$ matches cluster-bootstrap SEs within \pv[sim]{0.39}{boot_se_diff_min_pct}\%--\pv[sim]{1.28}{boot_se_diff_max_pct}\%, right skewness in $\hat{\sigma}_\tau^2$ causes symmetric Wald and percentile bootstrap intervals (\pv[sim]{0.8898}{boot_cov_pct_min}--\pv[sim]{0.9410}{boot_cov_pct_max}) to under-cover in the left tail, favoring one-sided tests $T$ and $T_{\mathrm{IF}}$.

\subsection{Benchmarks Against Existing Methods}\label{subsec:sim_bench}

\begin{figure}[!htbp]
  \centering
  \includegraphics[width=\textwidth]{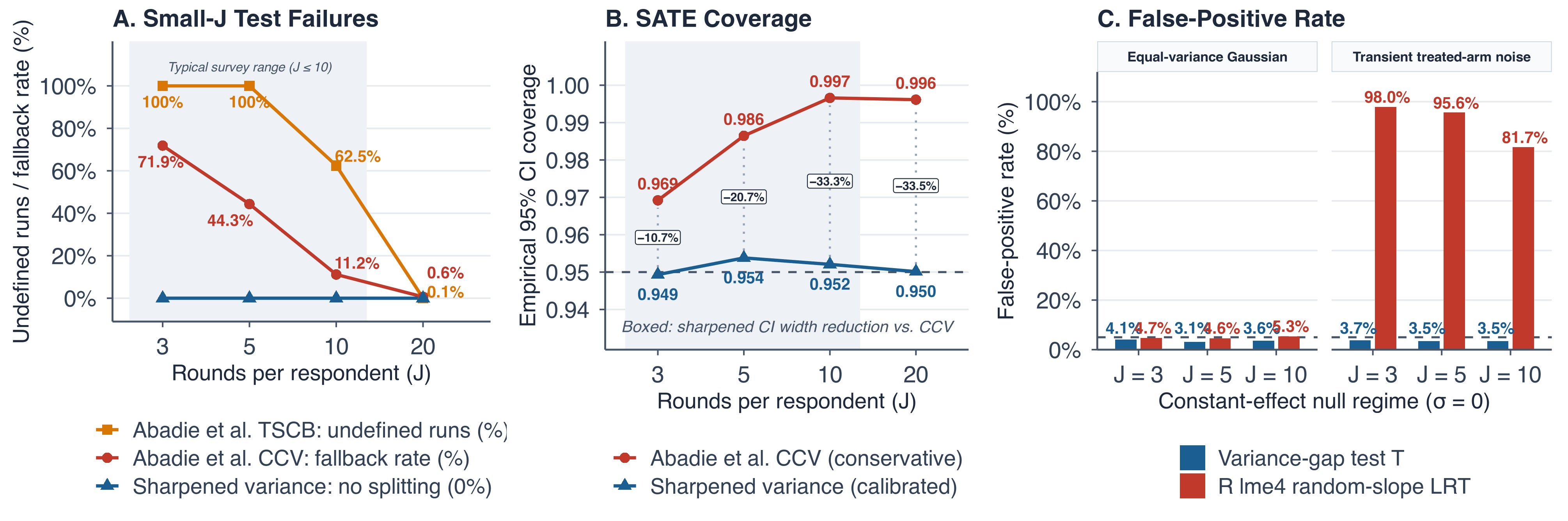}
  \caption{Monte Carlo comparisons of variance estimators ($N = 500$, $5{,}000$ replications). Panel~A: small-$J$ degeneracy for \citet{AAIW2023}'s TSCB (undefined runs lacking within-cluster arm variation) and CCV (respondent-level half-split fallback) vs.\ $\hat{V}_{\mathrm{sharp}}$ (0\% splitting or fallback). Panel~B: empirical 95\% SATE ($q = 1$) coverage and CI width reduction vs.\ CCV. Panel~C: null ($\sigma_\tau = 0$) false-positive rates for $T$ vs.\ R \texttt{lme4} LRT under equal-variance Gaussian errors and transient treated-arm noise ($\sigma_\eta = 0.8$).}
  \label{fig:benchmarks}
\end{figure}

Having established the theoretical performance of the method, in Figure~\ref{fig:benchmarks}  I compare the new estimators against alternatives ($N = 500$, $5{,}000$ replications). For SATEs ($q = 1$), \citet{AAIW2023}'s CCV method randomly splits each respondent's rounds into halves needing both arms, whereas TSCB requires within-cluster arm variation in each original respondent cluster. At $J \le 10$ (Panel~A), CCV's respondent half-split falls back to the pooled estimate for \pv[sim]{71.9}{ccv_fallback_j3_pct}\% of respondents at $J = 3$ and \pv[sim]{44.3}{ccv_fallback_j5_pct}\% at $J = 5$ (matching $2(0.75)^J - 0.5^J$), while TSCB is undefined in 100\% of runs at $J \le 5$ and \pv[sim]{62.5}{tscb_undef_j10_pct}\% at $J = 10$ (\pv[sim]{99.9}{tscb_def_j20_pct}\% computable only at $J = 20$). Even with pooled fallback, CCV \emph{over-covers} up to $0.997$, whereas $\hat{V}_{\mathrm{sharp}}(1)$ stays calibrated near $0.95$ and shortens CIs by roughly one-third at $J \in \{10, 20\}$ (\pv[sim]{31.5}{ccv_j20_q1_narrower_min_pct}\%--\pv[sim]{35.0}{ccv_j20_q1_narrower_max_pct}\% narrower; Panel~B).

I also compare $T$ against \texttt{lme4} random-slope models implemented in R (\citealt{BatesEtAl2015}; Panel~C), which highlight an efficiency--robustness trade-off. Under homoskedastic Gaussian errors, both hold false positives near 5\%, and \texttt{lme4} gains power and RMSE (at \pv[sim]{370.9}{lme4_speedup_min}$\times$--\pv[sim]{561.7}{lme4_speedup_max}$\times$ longer runtime). Under a heteroskedastic stress test adding transient treated-arm noise ($\sigma_\eta = 0.8$ vs.\ baseline residual SD $0.71$, $\sigma_\tau^2 = 0$), however, homoskedastic \texttt{lme4} falsely rejects in \pv[sim]{81.7}{lme4_het_lrt_min_pct}\%--\pv[sim]{98.0}{lme4_het_lrt_max_pct}\% of null runs, while $T$ stays calibrated at \pv[sim]{3.5}{lme4_het_c4_min_pct}\%--\pv[sim]{3.7}{lme4_het_c4_max_pct}\%. While one could use heteroskedastic mixed models (e.g. \texttt{nlme}, \texttt{glmmTMB}) to parameterize arm-specific variance, this comes at greater modeling cost where the closed-form variance-gap test requires none.

\section{Empirical Re-Analysis of 33 Repeated-Measures Survey Experiments}\label{sec:audit}

\subsection{Study Selection and Overview}\label{subsec:corpus}

To understand how these new estimators impact existing repeated-measures survey experiments, I assembled \pv[corp]{33}{included_studies} published studies across five journals---\emph{APSR} (\pv[corp]{8}{journals_APSR}), \emph{AJPS} (\pv[corp]{7}{journals_AJPS}), \emph{JOP} (\pv[corp]{10}{journals_JOP}), \emph{JEPS} (\pv[corp]{7}{journals_JEPS}), and \emph{Political Analysis} (\pv[corp]{1}{journals_PA})---from 2018--2026. Sampling was stratified by conjoint, non-conjoint, and elite survey designs---the latter allowing us to look at cases where $q \rightarrow 1$.\footnote{Further details of the sampling strategy are described in Online Supplement Section~C and E. The screening was outcome-blinded. Replication of results was completed using Google's Co-Scientist Workbench. \pv[corp]{11}{pii_purged} archives containing raw personally identifiable information were excluded and removed prior to harmonization.}

In total, this corpus spans \pv[corp]{61,475}{n_respondents_total} respondents, \pv[corp]{608,517}{n_obs_total} observations, and \pv[aud]{419}{n_contrasts_ok} estimable contrasts (excluding \pv[aud]{7}{n_contrasts_task_constant} task-constant forced-choice contrasts in \citealt{jiang2026_apsr} and \citealt{driscoll2022_jop}), covering \pv[corp]{26}{n_conjoint} conjoints, \pv[corp]{7}{n_nonconjoint} non-conjoint designs, and \pv[corp]{5}{n_tier1} elite surveys with documented frame sizes ($q \in [\pv[corp]{0.0360}{tier1_worldbank2024_apsr_q}, \pv[corp]{0.8919}{tier1_toral2024_ajps_q}]$; \citealt{toral2024_ajps,eady2025_apsr,teele2018_apsr,blair2025_ajps,worldbank2024_apsr}). While every archive was verified against published estimates during harmonization, not all studies report pooled AMCE estimates. Hence, we split our results by those \pv[aud]{15}{pooled15_studies_n}/\pv[corp]{33}{included_studies} studies where the standardized pooled-AMCE audit matches exact published specifications (\pv[aud]{157}{pooled15_contrasts_n} contrasts within $\le 5 \times 10^{-5}$) and \pv[aud]{18}{nonpool18_studies_n}/\pv[corp]{33}{included_studies} studies (\pv[aud]{262}{nonpool18_contrasts_n} contrasts) that originally reported marginal means, subgroup splits, or interactions (Table~\ref{tab:audit_summary}; Online Supplement Table~S5 and Section~D). Most of these studies sit squarely in the small-round regime: median $N = \pv[corp]{1,485}{N_median}$, $J = \pv[corp]{10}{J_median}$ nominal rounds, and $T = \pv[corp]{5}{T_median}$ independent tasks, with \pv[corp]{93.9}{T_le10_pct}\% (\pv[corp]{31}{T_le10_n}/\pv[corp]{33}{included_studies}) fielding $T \le 10$.

\subsection{Target-Population Standard Errors}\label{subsec:audit_se}

\begin{figure}[!htbp]
  \centering
  \includegraphics[width=\textwidth]{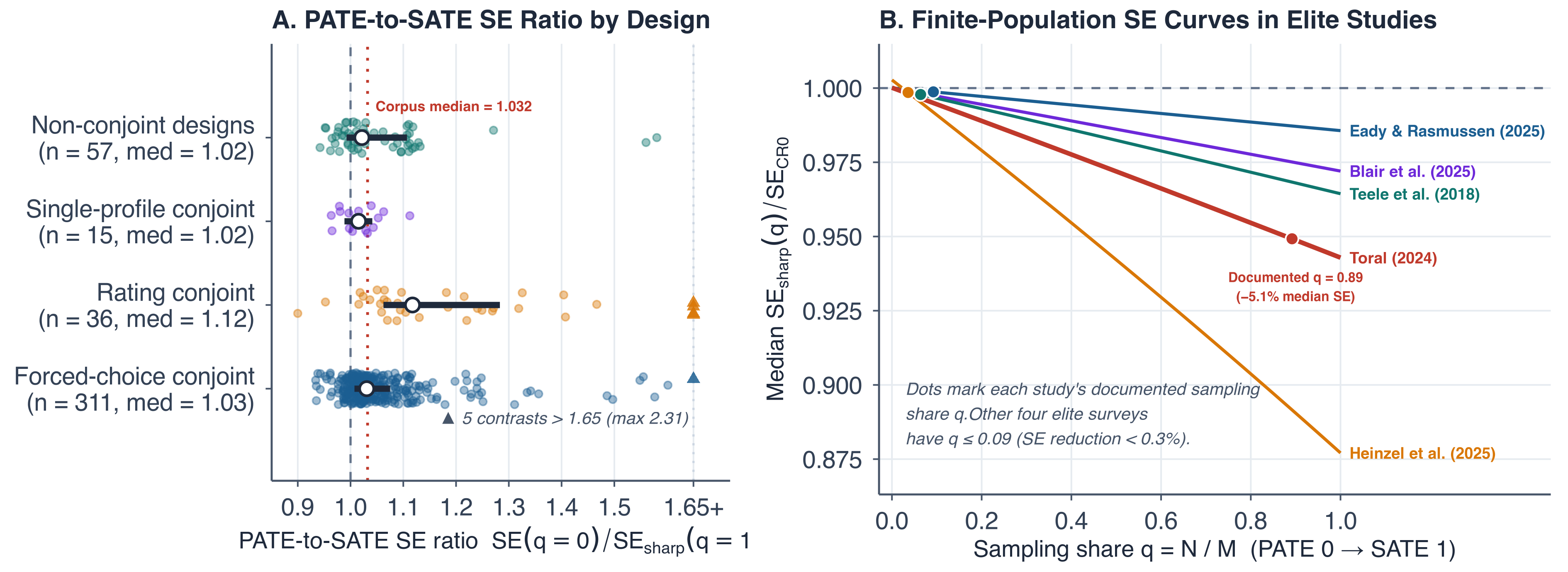}
  \caption{Target-population SE audit (\pv[aud]{419}{n_contrasts_ok} contrasts, \pv[corp]{33}{included_studies} studies). Panel~A: PATE-to-sharpened-SATE SE ratios across designs (five contrasts $> 1.65$ plotted as triangles; max $2.31$). Panel~B: $\mathrm{SE}_{\mathrm{sharp}}(q)/\mathrm{SE}_{\mathrm{CR0}}$ across the \pv[corp]{5}{n_tier1} exact-frame elite surveys, with points at documented $q$.}
  \label{fig:audit_se}
\end{figure}

Table~\ref{tab:audit_summary} reports a comparison of using clustered versus unclustered standard errors. Across all \pv[aud]{419}{n_contrasts_ok} contrasts (Figure~\ref{fig:audit_se}), I find that respondent clustering inflates SEs only modestly relative to the unclustered baseline ($\hat{V}_{\mathrm{HC2}}$ or task-clustered variance): median ratio \pv[aud]{1.0241}{med_r_cr0_base} (IQR \pv[aud]{1.0049}{q25_r_cr0_base}--\pv[aud]{1.0654}{q75_r_cr0_base}), and median PATE-to-sharpened-SATE ratio \pv[aud]{1.0323}{med_pate_sate_c3}, rising substantially only in continuous rating conjoints (\pv[aud]{1.1174}{rating_med_pate_sate_c3}).

Moreover, moving from estimating the PATE ($q = 0$) to the SATE ($q = 1$) flips significance decisions in only \pv[aud]{9}{flip_c2_n}/\pv[aud]{419}{n_contrasts_ok} contrasts (\pv[aud]{2.1}{flip_c2_pct_1d}\%) under $\hat{V}(q)$ and \pv[aud]{12}{flip_c3_n}/\pv[aud]{419}{n_contrasts_ok} (\pv[aud]{2.9}{flip_c3_pct_1d}\%, \pv[aud]{9}{flip_c3_studies} studies) under $\hat{V}_{\mathrm{sharp}}(q)$, with similar rates across exact published pooled-AMCE (\pv[aud]{3.82}{pooled15_flip_c3_pct}\%) and standardized-pooled (\pv[aud]{2.29}{nonpool18_flip_c3_pct}\%) studies. At documented elite sampling shares, \pv[aud]{0}{flip_tier1_qdoc_n}/\pv[aud]{80}{n_contrasts_tier1} contrasts flip: four of five elite surveys sample small fractions ($q \in [\pv[corp]{0.0360}{tier1_worldbank2024_apsr_q}, \pv[corp]{0.0923}{tier1_eady2025_apsr_q}]$, adjustments $< 0.3\%$), leaving only near-census sampling in \citet{toral2024_ajps} ($q = \pv[corp]{0.8919}{tier1_toral2024_ajps_q}$) to cut SEs substantially (median \pv[aud]{5.1}{toral_med_red_pct}\%, max \pv[aud]{10.2}{toral_max_red_pct}\%; Panel~B).

\begin{table}[!htbp]
  \centering
  \caption{Summary Across Designs, Sampling-Frame Tiers, and Published Specifications (\pv[corp]{33}{included_studies} Studies, \pv[aud]{419}{n_contrasts_ok} Contrasts)}
  \label{tab:audit_summary}
  \footnotesize
  \setlength{\tabcolsep}{3pt}
  \renewcommand{\arraystretch}{1.12}
  \begin{tabular*}{\textwidth}{@{\extracolsep{\fill}} l r r r r r r r @{}}
    \toprule
    \textbf{Corpus Stratum} & \textbf{Studies} & \textbf{Contrasts} & \shortstack[r]{\textbf{Cluster}\\\textbf{Ratio}} & \shortstack[r]{\textbf{PATE /}\\\textbf{SATE}} & \shortstack[r]{\textbf{Flips}\\\textbf{(\%)}} & \shortstack[r]{\textbf{Het.\ Sig.}\\\textbf{(\%)}} & \shortstack[r]{\textbf{$\hat{\sigma}_\tau /$}\\\textbf{$\mathrm{SD}(Y)$}} \\
    \midrule
    \textbf{All estimable contrasts} & \pv[corp]{33}{included_studies} & \pv[aud]{419}{n_contrasts_ok} & \pv[aud]{1.0241}{med_r_cr0_base} & \pv[aud]{1.0323}{med_pate_sate_c3} & \pv[aud]{2.86}{flip_c3_pct} & \pv[aud]{40.33}{c4_bh_pct} & \pv[aud]{0.255}{med_sig_sd_y_all} \\
    \addlinespace[3pt]
    \multicolumn{8}{@{}l}{\emph{By experimental design}} \\
    Conjoint designs (all) & \pv[corp]{26}{n_conjoint} & \pv[aud]{362}{n_contrasts_conjoint} & 1.0256 & 1.0332 & 3.31 & \pv[aud]{40.33}{c4_bh_conjoint_pct} & 0.253 \\
    \quad Paired forced-choice ($K = 2$) & \pv[corp]{23}{n_fc_k2} & \pv[aud]{311}{n_contrasts_fc_k2} & 1.0236 & 1.0306 & 2.57 & 37.30 & 0.236 \\
    \quad Single-profile conjoint ($K = 1$) & \pv[corp]{1}{n_fc_k1} & 15 & 1.0115 & 1.0152 & 6.67 & 6.67 & 0.203 \\
    \quad Paired rating conjoint & \pv[corp]{2}{n_rating} & \pv[aud]{36}{n_contrasts_rating} & 1.1075 & \pv[aud]{1.1174}{rating_med_pate_sate_c3} & 8.33 & 80.56 & 0.494 \\
    Non-conjoint designs (all) & \pv[corp]{7}{n_nonconjoint} & \pv[aud]{57}{n_contrasts_nonconjoint} & 1.0115 & 1.0216 & 0.00 & \pv[aud]{40.35}{c4_bh_nonconjoint_pct} & 0.376 \\
    \quad Repeated vignette & \pv[corp]{5}{n_vignette} & 52 & 1.0123 & 1.0215 & 0.00 & 44.23 & 0.329 \\
    \quad Multi-round factorial & \pv[corp]{2}{n_factorial} & 5 & 1.0115 & 1.0243 & 0.00 & 0.00 & 0.376 \\
    \addlinespace[3pt]
    \multicolumn{8}{@{}l}{\emph{By sampling-frame tier}} \\
    Exact-frame elite (known $q$) & \pv[corp]{5}{n_tier1} & \pv[aud]{80}{n_contrasts_tier1} & 1.0219 & 1.0289 & 5.00 & 33.75 & 0.291 \\
    Undocumented-frame elite & \pv[corp]{4}{n_tier3a} & 27 & 1.0238 & 1.0274 & 3.70 & 29.63 & 0.265 \\
    General population ($q \to 0$) & \pv[corp]{24}{n_tier3b} & 312 & 1.0260 & 1.0332 & 2.24 & 42.95 & 0.239 \\
    \addlinespace[3pt]
    \multicolumn{8}{@{}l}{\emph{By published specification}} \\
    Exact published pooled AMCEs & \pv[aud]{15}{pooled15_studies_n} & \pv[aud]{157}{pooled15_contrasts_n} & \pv[aud]{1.0290}{exact15_med_r_cr0_base} & \pv[aud]{1.0382}{exact15_med_pate_sate_c3} & \pv[aud]{3.82}{pooled15_flip_c3_pct} & \pv[aud]{39.49}{pooled15_c4bh_pct} & \pv[aud]{0.233}{exact15_med_sig_sd_y} \\
    Standardized pooled contrasts & \pv[aud]{18}{nonpool18_studies_n} & \pv[aud]{262}{nonpool18_contrasts_n} & \pv[aud]{1.0225}{std18_med_r_cr0_base} & \pv[aud]{1.0300}{std18_med_pate_sate_c3} & \pv[aud]{2.29}{nonpool18_flip_c3_pct} & \pv[aud]{40.84}{nonpool18_c4bh_pct} & \pv[aud]{0.275}{std18_med_sig_sd_y} \\
    \bottomrule
  \end{tabular*}
  \par\vspace{3pt}
  \begin{minipage}{\textwidth}
    \scriptsize\emph{Notes:} Medians shown for Cluster Ratio ($\mathrm{SE}_{\mathrm{CR0}}/\mathrm{SE}_{\mathrm{base}}$), PATE/SATE ($\mathrm{SE}(0)/\mathrm{SE}_{\mathrm{sharp}}(1)$), and truncated $\hat{\sigma}_\tau/\mathrm{SD}(Y)$. Flips (\%) tracks $q = 0 \to 1$ under $\hat{V}_{\mathrm{sharp}}(q)$ (\pv[aud]{0}{flip_tier1_qdoc_n}/\pv[aud]{80}{n_contrasts_tier1} at documented elite shares); Het.\ Sig.\ (\%) reports within-study BH-FDR $\le 0.05$ (\pv[aud]{40.4}{sec_outcomes_c4bh_pct}\% across \pv[aud]{183}{sec_outcomes_contrasts_n} secondary-outcome contrasts in \pv[aud]{14}{sec_outcomes_studies_n} studies).
  \end{minipage}
\end{table}

\subsection{Persistent Treatment-Effect Heterogeneity}\label{subsec:audit_c4}

\begin{figure}[!htbp]
  \centering
  \includegraphics[width=\textwidth,height=0.80\textheight,keepaspectratio]{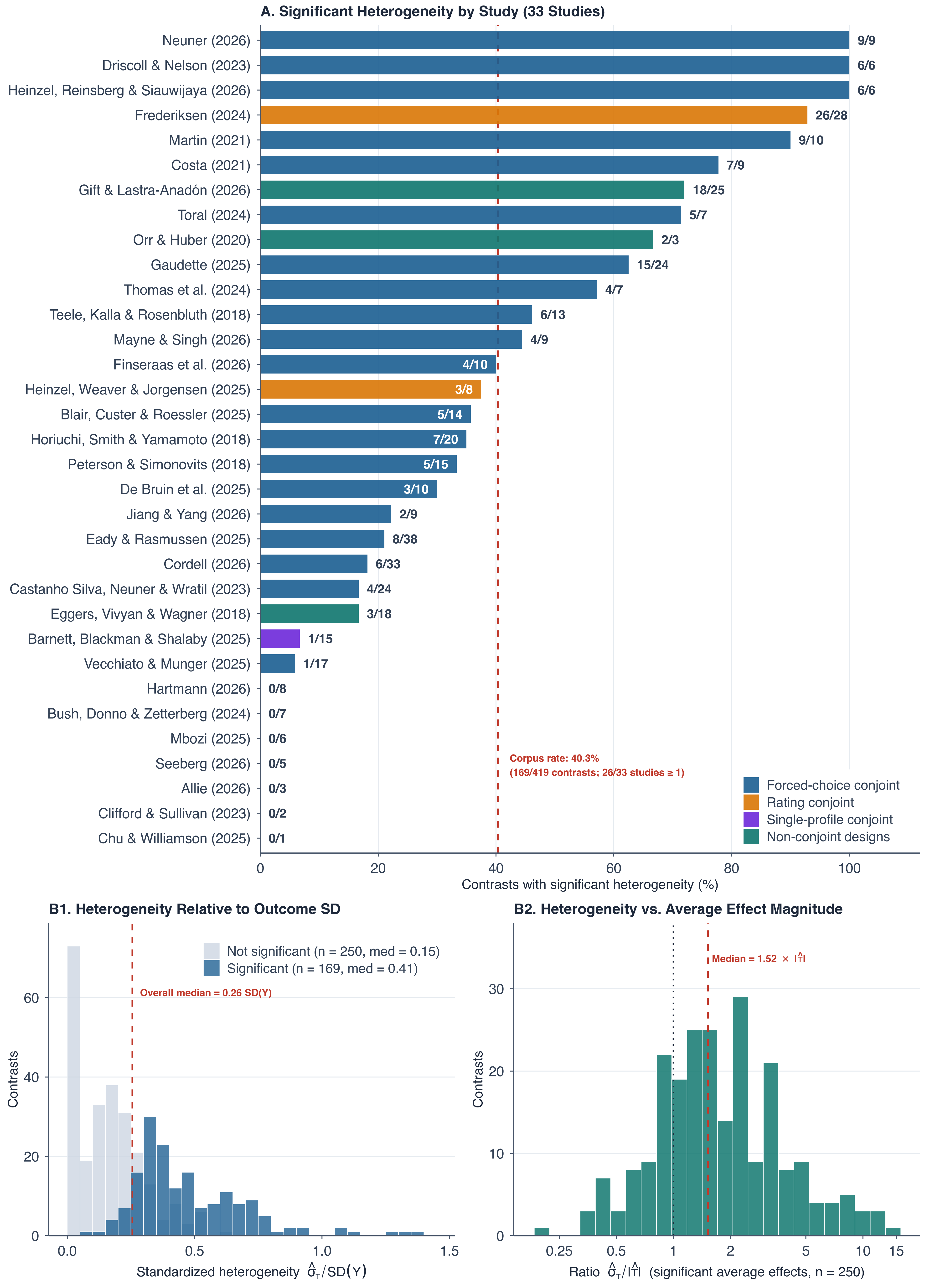}
  \caption{Persistent heterogeneity landscape (\pv[corp]{33}{included_studies} studies, \pv[aud]{419}{n_contrasts_ok} contrasts). Panel~A: per-study BH-significant share; Panel~B1: $\hat{\sigma}_\tau/\mathrm{SD}(Y)$; Panel~B2: $\hat{\sigma}_\tau/|\hat{\tau}|$ among \pv[aud]{250}{n_sig0} significant-ATE contrasts.}
  \label{fig:audit_c4}
\end{figure}

By contrast, the variance-gap test uncovers widespread persistent heterogeneity (Figure~\ref{fig:audit_c4}, Table~\ref{tab:audit_summary}). After multiple comparison adjustment at $\alpha = 0.05$ \citep{BenjaminiHochberg1995}, \pv[aud]{40.3}{c4_bh_pct_1d}\% of contrasts (\pv[aud]{169}{c4_bh_n}/\pv[aud]{419}{n_contrasts_ok}) across \pv[aud]{26}{c4_bh_studies}/\pv[corp]{33}{included_studies} studies (\pv[aud]{78.8}{c4_bh_studies_pct}\%) exhibit significant heterogeneity, with \pv[aud]{46.7}{unique_attr_sig_pct}\% of unique study attributes (\pv[aud]{92}{unique_attr_sig}/\pv[aud]{197}{unique_attr_total}) rejecting the null on at least one contrast. Inspecting secondary outcomes (\pv[aud]{40.4}{sec_outcomes_c4bh_pct}\%) and using alternative multiple-testing adjustments (\pv[aud]{32.94}{c4_by_pct}\% under Benjamini--Yekutieli to \pv[aud]{48.93}{c4_raw_pct}\% unadjusted) do not change these substantive findings.

Because larger studies have more statistical power and test more contrasts, the raw \pv[aud]{40.3}{c4_bh_pct_1d}\% significance rate reflects both true heterogeneity and study size. For example, \citet{frederiksen2024_jop} ($N = 13{,}308$) detects heterogeneity on \pv[aud]{26}{frederiksen_c4_bh_n} of its \pv[aud]{28}{frederiksen_contrasts_n} contrasts while seven smaller studies detect none. Similarly, among non-conjoint designs, \citet{gift2026_jeps} detects heterogeneity on \pv[aud]{18}{gift_c4_bh_n}/\pv[aud]{25}{gift_contrasts_n} contrasts compared with \pv[aud]{5}{nonconj_no_gift_c4_bh_n}/\pv[aud]{32}{nonconj_no_gift_contrasts_n} (\pv[aud]{15.6}{nonconj_no_gift_c4_bh_pct}\%) across the other six studies. Hence, I pool the raw standardized variance estimates across all \pv[corp]{33}{included_studies} studies using a random-effects meta-analysis.\footnote{Estimated via DerSimonian--Laird random effects inverse-variance weighted using $\mathrm{SE}_{\mathrm{IF}}$ with study-clustered SEs. Pooled dispersion remains substantial both in studies replicating an exact published pooled-AMCE specification (\pv[aud]{0.25}{exact15_dl_re_sqrt_sd}\,$\mathrm{SD}(Y)$) and in the remaining standardized-pooled studies (\pv[aud]{0.40}{std18_dl_re_sqrt_sd}\,$\mathrm{SD}(Y)$; Online Supplement Section~D).} Across studies, individual treatment effects typically vary by \pv[aud]{0.34}{dl_re_sqrt_sd_2d} outcome SDs (95\% CI [\pv[aud]{0.25}{dl_re_sqrt_ci_lo_cl}, \pv[aud]{0.42}{dl_re_sqrt_ci_hi_cl}], or \pv[aud]{0.29}{study_eq_sqrt_med} weighting studies equally)---about 17 percentage points on a binary forced-choice outcome. Consistent with widespread heterogeneity, only \pv[aud]{16.95}{c4_neg_pct}\% of contrasts (\pv[aud]{71}{c4_neg_n}/\pv[aud]{419}{n_contrasts_ok}) yield negative variance estimates, compared with roughly half if true effects were constant.

Relative to average effects, this dispersion is large: across the \pv[aud]{250}{n_sig0} contrasts with statistically significant average effects, the median effect SD is \pv[aud]{1.52}{med_sig_abs_tau_sig0}$\times$ the average effect, and \pv[aud]{70.0}{share_sig_ge_tau_sig0_pct}\% have $\hat{\sigma}_\tau \ge |\hat{\tau}|$ (Figure~\ref{fig:audit_c4}, Panel~B). Crucially, this variation is also not simply an artifact of respondent inattention or random clicking. If heterogeneity were driven by some respondents answering attentively and others guessing randomly across all attributes, people who react strongly to one attribute would react strongly to every other attribute in the same survey---yet cross-attribute effect correlations are essentially zero (median \pv[aud]{-0.004}{svt_med_aligned_corr}; Online Supplement Section~D).

It is also worth noting that large substantive heterogeneity can exist even when the variance-gap itself is not very large. In the SE ratio, $\sigma_\tau^2$ is scaled against total outcome variance and square-rooted---at $p = 0.5$ and five independent rounds, even $\sigma_\tau = 0.25\,\mathrm{SD}(Y)$ inflates standard errors by roughly 3\%---whereas substantively that same dispersion is judged against the much smaller average effect $|\hat{\tau}|$. Small clustering adjustments therefore do not imply homogeneous effects.

\subsection{Mixed-Effects Models and Published Moderators}\label{subsec:audit_lme4_mod}

\begin{figure}[!htbp]
  \centering
  \includegraphics[width=\textwidth]{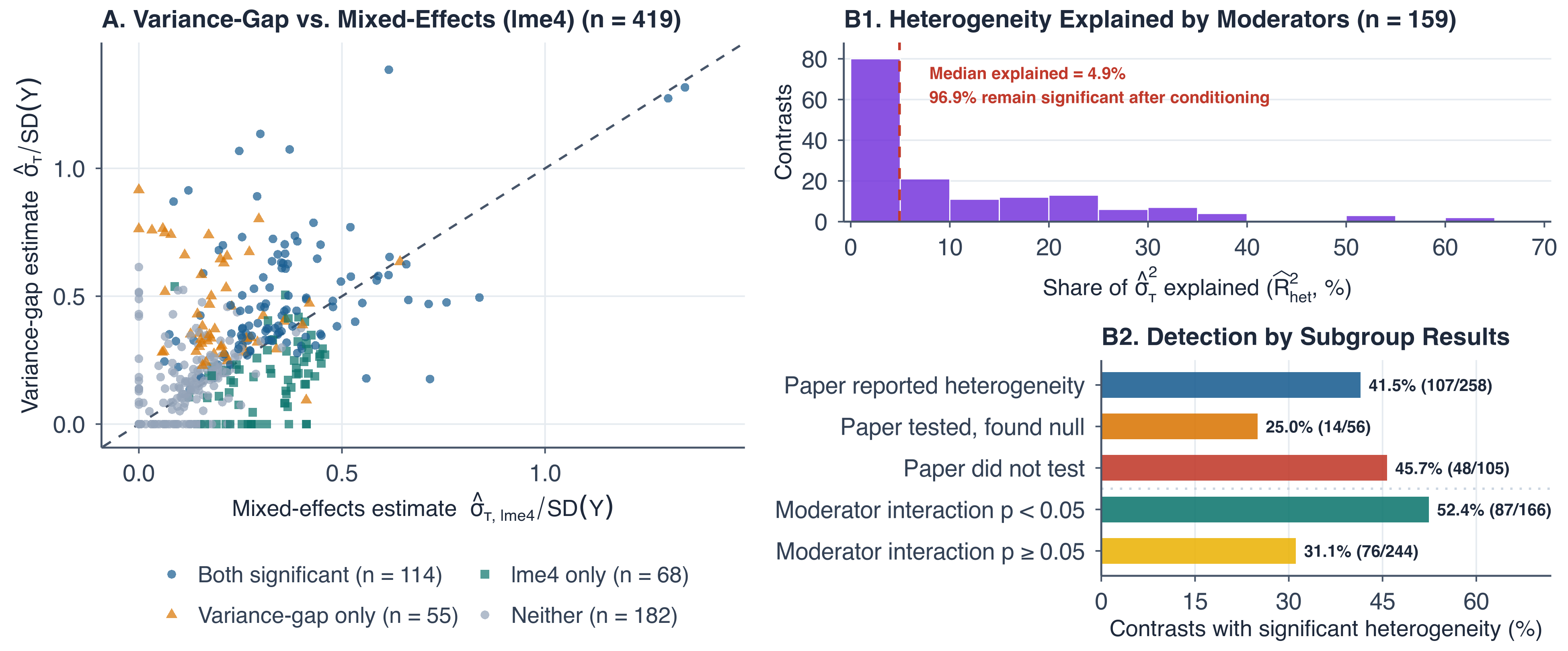}
  \caption{Variance-gap estimator vs.\ mixed-effects models and published moderators. Panel~A: $\hat{\sigma}_\tau/\mathrm{SD}(Y)$ vs.\ R \texttt{lme4} (\pv[aud]{419}{n_contrasts_ok} contrasts); Panel~B1: in-sample linear covariate share $\widehat{R}^2_{\mathrm{het}}$ (\pv[aud]{159}{mod_c4bh_finite_n} non-collinear heterogeneous contrasts); Panel~B2: variance-gap detection rates by published subgroup claims and reproduced interaction tests.}
  \label{fig:audit_lme4_mod}
\end{figure}

Comparing the variance-gap estimator against R \texttt{lme4} random-slope models (task-differenced in paired forced choice; Figure~\ref{fig:audit_lme4_mod}, Panel~A; Online Supplement Table~S6) yields \emph{moderate} agreement across \pv[aud]{419}{lme4_converged_n} contrasts: \pv[aud]{70.6}{lme4_agree_pct_1d}\% multiple-comparisons corrected agreement (Cohen's $\kappa = \pv[aud]{0.40}{lme4_kappa_2d}$) and comparable scale-normalized dispersion estimates. Computationally, the variance-gap method runs \pv[aud]{56.1}{lme4_speedup}$\times$ faster and avoids singular fits, which affect \pv[aud]{36.0}{lme4_singular_pct}\% of \texttt{lme4} fits (analogous to our \pv[aud]{16.95}{c4_neg_pct}\% negative variance-gap estimates).

Most strikingly, standard linear subgroup regressions capture remarkably little of this dispersion. Across the \pv[aud]{31}{mod_studies_n}/\pv[corp]{33}{included_studies} studies preserving respondent covariates (\pv[aud]{410}{mod_contrasts_n} contrasts), I interact treatment linearly with all recorded covariates \citep{Lin2013} and compute the share of persistent variance explained, $\widehat{R}^2_{\mathrm{het}} = 1 - \hat{\sigma}_{\tau,\mathrm{Lin}}^2 / \hat{\sigma}_\tau^2$, both in-sample and via five-fold respondent-level cross-fitting.\footnote{I report both because in-sample estimates can overfit upward while cross-fitting adds finite-sample noise downward (Online Supplement Section~D). Pooled across all contrasts, $\widehat{R}^2_{\mathrm{het}}$ is \pv[aud]{8.5}{mod_pooled_all_r2_pct}\% in-sample (95\% study-cluster bootstrap CI [\pv[aud]{-1.9}{mod_pooled_all_ci_lo_pct}\%, \pv[aud]{20.5}{mod_pooled_all_ci_hi_pct}\%]) versus \pv[aud]{-12.0}{mod_cf_pooled_all_r2_pct}\% cross-fitted (CI [\pv[aud]{-35.4}{mod_cf_pooled_all_ci_lo_pct}\%, \pv[aud]{1.1}{mod_cf_pooled_all_ci_hi_pct}\%]); among significant contrasts, pooled ratios are \pv[aud]{6.1}{mod_insample_pooled_sig_r2_pct}\% in-sample and \pv[aud]{-3.4}{mod_cf_pooled_sig_r2_pct}\% cross-fitted.} Among significant contrasts, linear moderators explain a median of just \pv[aud]{4.9}{mod_r2_med_pct_1d}\% of persistent heterogeneity in-sample (IQR \pv[aud]{0.0}{mod_r2_q25_pct}\%--\pv[aud]{18.4}{mod_r2_q75_pct}\%; Figure~\ref{fig:audit_lme4_mod}, Panel~B1) and \pv[aud]{0.0}{mod_cf_med_trunc_pct}\% under cross-fitting, leaving \pv[aud]{96.9}{mod_resid_sig_fin_pct}\% (\pv[aud]{95.7}{mod_cf_resid_sig_pct}\% cross-fitted) with significant unexplained dispersion. Both checks confirm that standard linear moderators account for very little variation---leaving open whether nonlinear models \citep[e.g.][]{RobinsonDuch2024} capture more. Consistent with this gap (Panel~B2), the variance-gap test detects heterogeneity in \pv[aud]{31.1}{mod_null_wald_c4bh_pct}\% of contrasts with null moderator interactions, \pv[aud]{25.0}{t1_null_c4bh_pct}\% where papers reported null heterogeneity, and \pv[aud]{45.7}{t1_untested_c4bh_pct}\% where heterogeneity went untested (\pv[aud]{65.8}{t1_wp_untested_c4bh_pct}\% in better-powered designs).

For example, \citet{toral2024_ajps} surveys $N = \pv[corp]{916}{tier1_toral2024_ajps_N}$ of $M = \pv[corp]{1,027}{tier1_toral2024_ajps_M}$ Brazilian public-service managers across $T = 4$ paired tasks ($q = \pv[corp]{0.8919}{tier1_toral2024_ajps_q}$). Replacing clustered PATE SEs with $\hat{V}_{\mathrm{sharp}}(q)$ cuts the SE on political appointment versus civil-service selection ($\hat{\tau} = +\pv[aud]{8.3}{toral_appt_tau_pp}$~pp) by \pv[aud]{8.4}{toral_appt_se_red_pct}\% (up to \pv[aud]{10.2}{toral_max_red_pct}\% on political connections), while the variance-gap test uncovers large dispersion ($\hat{\sigma}_\tau = \pv[aud]{19.1}{toral_appt_sigma_pp}$~pp, \pv[aud]{2.29}{toral_appt_ratio_tau}$\times |\hat{\tau}|$; $T = \pv[aud]{3.58}{toral_appt_T}$, $q^{\mathrm{BH}} = \pv[aud]{0.0006}{toral_appt_qbh}$), of which recorded linear moderators explain just \pv[aud]{2.5}{toral_appt_r2_pct}\%.

\subsection{Sensitivity and Lag-Persistence Diagnostics}\label{subsec:audit_sens}

Sensitivity checks confirm stability of the estimators (Online Supplement Table~S8). Using a leave-one-study-out design, significance flips remain within [\pv[aud]{2.43}{loso_flip_min_pct}\%, \pv[aud]{3.11}{loso_flip_max_pct}\%] and heterogeneity detection stays within [\pv[aud]{36.57}{loso_c4_min_pct}\%, \pv[aud]{42.26}{loso_c4_max_pct}\%]. Adding round or fatigue controls, dropping weights, or restricting to complete panels preserves rankings ($\rho \in [\pv[aud]{0.9663}{rho_unw}, \pv[aud]{0.9903}{rho_compj}]$).

Across \pv[aud]{24}{carry_elig_studies_n} ordered studies with $J, T \ge 4$ (\pv[aud]{335}{carry_elig_contrasts_n} contrasts), $T_{\mathrm{carry}}$ flags lag-dependent persistence in \pv[aud]{13}{carry_bh_contrasts_n} contrasts across \pv[aud]{5}{carry_bh_studies_n} studies (\pv[aud]{20.8}{carry_bh_studies_pct}\%). Excluding all \pv[aud]{5}{carry_bh_studies_n} flagged studies leaves detection at \pv[aud]{36.57}{carry_excl5_c4bh_pct}\% (\pv[aud]{22}{carry_excl5_studies_sig}/\pv[aud]{28}{carry_excl5_studies_tot} studies, \pv[aud]{78.6}{carry_excl5_studies_pct}\%), and dropping consecutive pairs ($|j - k| \ge 2$) preserves rankings ($\rho = \pv[aud]{0.788}{rho_nonadj}$) with \pv[aud]{10}{carry_nonadj_pos_flagged_n}/\pv[aud]{13}{carry_bh_contrasts_n} flagged contrasts remaining positive. Nevertheless, flagging one-fifth of testable studies warrants routine testing by applied researchers.

\section{Discussion}\label{sec:conclusion}

Under independent round randomization, respondent clustering is not a nuisance fix. Instead, the clustered-minus-robust variance gap isolates persistent treatment-effect heterogeneity. Across \pv[corp]{33}{included_studies} published experiments, target-population SE shifts rarely change significance outside near-census elite frames, but substantial persistent heterogeneity appears in 40\% of analyzed effects and nearly four of five studies---and overwhelmingly, this heterogeneity is missed by linear subgroup interactions.

Practitioners can implement this workflow in four steps via the open-source Python (\texttt{clustered\_\allowbreak errors}) and R (\texttt{clusterederrors}) packages (Online Supplement Section~D):
\begin{enumerate}
  \item \emph{Match SEs to the target estimand ($q = N/M$).} General-population PATE surveys ($q < 0.10$) can retain clustered SEs (task-aggregated in paired forced choice). Near-census elite frames or analyses explicitly targeting the in-sample SATE ($q = 1$, including convenience samples) should report $\hat{V}_{\mathrm{sharp}}(q)$ (or $\hat{V}_{\mathrm{lin}}(q)$ at $J \le 3$ for exact constant-effect calibration).
  \item \emph{Report the variance-gap audit beside $\hat{\tau}$.} Pair $\hat{\tau}$ with $\hat{\sigma}_\tau^2$, $\hat{\sigma}_\tau = \sqrt{\max(\hat{\sigma}_\tau^2, 0)}$, its ratio to $\mathrm{SD}(Y)$ or $|\hat{\tau}|$, and one-sided $T_{\mathrm{IF}}$ (CR2 for $N \le 100$; within-study FDR). Avoid symmetric CIs on $\hat{\sigma}_\tau^2$, and do not read short-panel nulls as ruling out moderate dispersion.
  \item \emph{Quantify covariate-explained dispersion.} Under plausible stability, re-run with \citet{Lin2013}-interacted covariates alongside cross-fitting as complementary $\widehat{R}^2_{\mathrm{het}}$ sensitivity checks, turning to nonlinear models \citep{RobinsonDuch2024} or new theory when residual dispersion remains large.
  \item \emph{Check lag persistence and fatigue.} For $J, T \ge 4$, report $T_{\mathrm{carry}}$ and round-by-treatment checks; if flagged, report non-consecutive pair estimates ($|j-k| \ge 2$) and sensitivity bounds \citep{LiuZhang2026} (noting a 40\% pair loss at $T = 5$).
\end{enumerate}

Three limitations remain. First, identification requires independent round randomization and no interactive carryover. Within-respondent balanced treatment assignment, for example, breaks the baseline cancellation required. Second, limited repeats ($\le 5$ tasks) have modest power for moderate dispersion, and right skewness prevents valid symmetric CIs or sharp upper bounds on $\sigma_\tau^2$ without further resampling extensions. Third, under non-stationary effects $\sigma_\tau^2$ bounds $\mathrm{Var}(\bar{\tau}_i)$ only from below, and rating-scale response styles can still inflate $\hat{\sigma}_\tau^2$ in individual rating designs (consistent with rating conjoints showing the largest PATE-to-SATE ratio, \pv[aud]{1.1174}{rating_med_pate_sate_c3}).

More generally, separating the \emph{extent} of persistent heterogeneity from the \emph{moderators} that predict it---using the variance gap already sitting inside clustered standard errors---gives political scientists a fast, assumption-light check on whether average effects tell the whole story.

\section*{Declarations}
\addcontentsline{toc}{section}{Declarations}
\noindent\textbf{Data Availability:} Replication scripts, registries, the Python (\texttt{clustered\_\allowbreak errors}) and R (\texttt{clusterederrors}) packages, simulation code, and the Lean~4 archive will be deposited in the \emph{Political Analysis} Dataverse (Harvard Dataverse) upon acceptance. The working, public repository for this project is available at \url{https://github.com/tsrobinson/clustered_errors}. CC0~1.0 datasets (\pv[corp]{22}{n_cc0}/\pv[corp]{33}{included_studies}) are included directly; restricted datasets (\pv[corp]{11}{n_restricted_lic}/\pv[corp]{33}{included_studies}) reproduce from original DOIs. Zero PII is stored or redistributed.\\
\noindent\textbf{Funding \& Competing Interests:} The author received non-financial early research access to Google DeepMind's Co-Scientist Workbench and no financial compensation from Google DeepMind or Anthropic. The original paper was conceived during my DPhil studies when I was a recipient of an ESRC PhD Studentship.\\
\noindent\textbf{AI-Assistance Disclosure:} General AI tools (Claude), Google DeepMind's Co-Scientist Workbench, and Astra (independent technical and proof review) were used to assist with code development, formal verification, empirical harmonization, simulation, and manuscript drafting, review, and editing. No AI tool generated figures directly or is listed as an author. Full details appear in Online Supplement Section~E.

\bibliographystyle{plainnat}
\bibliography{references}

\begin{thebibliography}{31}
\providecommand{\natexlab}[1]{#1}
\providecommand{\url}[1]{\texttt{#1}}
\expandafter\ifx\csname urlstyle\endcsname\relax
  \providecommand{\doi}[1]{doi: #1}\else
  \providecommand{\doi}{doi: \begingroup \urlstyle{rm}\Url}\fi

\bibitem[Abadie et~al.(2020)Abadie, Athey, Imbens, and Wooldridge]{AAIW2020}
Alberto Abadie, Susan Athey, Guido~W. Imbens, and Jeffrey~M. Wooldridge.
\newblock {Sampling-Based versus Design-Based Uncertainty in Regression
  Analysis}.
\newblock \emph{Econometrica}, 88\penalty0 (1):\penalty0 265--296, 2020.
\newblock \doi{10.3982/ecta12675}.

\bibitem[Abadie et~al.(2023)Abadie, Athey, Imbens, and Wooldridge]{AAIW2023}
Alberto Abadie, Susan Athey, Guido~W Imbens, and Jeffrey~M Wooldridge.
\newblock {When Should You Adjust Standard Errors for Clustering?}
\newblock \emph{The Quarterly Journal of Economics}, 138\penalty0 (1):\penalty0
  1--35, 2023.
\newblock \doi{10.1093/qje/qjac038}.
\newblock Published online 2022.

\bibitem[Aronow et~al.(2014)Aronow, Green, and Lee]{AronowGreenLee2014}
Peter~M. Aronow, Donald~P. Green, and Donald K.~K. Lee.
\newblock {Sharp bounds on the variance in randomized experiments}.
\newblock \emph{The Annals of Statistics}, 42\penalty0 (3):\penalty0 850--871,
  2014.
\newblock \doi{10.1214/13-aos1200}.

\bibitem[Barr et~al.(2013)Barr, Levy, Scheepers, and Tily]{BarrEtAl2013}
Dale~J. Barr, Roger Levy, Christoph Scheepers, and Harry~J. Tily.
\newblock {Random effects structure for confirmatory hypothesis testing: Keep
  it maximal}.
\newblock \emph{Journal of Memory and Language}, 68\penalty0 (3):\penalty0
  255--278, 2013.
\newblock \doi{10.1016/j.jml.2012.11.001}.

\bibitem[Bates et~al.(2015)Bates, M{\"a}chler, Bolker, and
  Walker]{BatesEtAl2015}
Douglas Bates, Martin M{\"a}chler, Ben Bolker, and Steve Walker.
\newblock {Fitting Linear Mixed-Effects Models Using lme4}.
\newblock \emph{Journal of Statistical Software}, 67\penalty0 (1), 2015.
\newblock \doi{10.18637/jss.v067.i01}.

\bibitem[Benjamini and Hochberg(1995)]{BenjaminiHochberg1995}
Yoav Benjamini and Yosef Hochberg.
\newblock {Controlling the False Discovery Rate: A Practical and Powerful
  Approach to Multiple Testing}.
\newblock \emph{Journal of the Royal Statistical Society Series B: Statistical
  Methodology}, 57\penalty0 (1):\penalty0 289--300, 1995.
\newblock \doi{10.1111/j.2517-6161.1995.tb02031.x}.

\bibitem[Blair et~al.(2025)Blair, Custer, and Roessler]{blair2025_ajps}
Robert~A. Blair, Samantha Custer, and Philip Roessler.
\newblock {Elites, the aid curse, and Chinese development finance: A conjoint
  survey experiment on elites' aid preferences in 141 low- and middle-income
  countries}.
\newblock \emph{American Journal of Political Science}, 69\penalty0
  (4):\penalty0 1519--1540, 2025.
\newblock \doi{10.1111/ajps.12926}.

\bibitem[Bolger et~al.(2019)Bolger, Zee, Rossignac-Milon, and
  Hassin]{BolgerEtAl2019}
Niall Bolger, Katherine~S. Zee, Maya Rossignac-Milon, and Ran~R. Hassin.
\newblock {Causal processes in psychology are heterogeneous.}
\newblock \emph{Journal of Experimental Psychology: General}, 148\penalty0
  (4):\penalty0 601--618, 2019.
\newblock \doi{10.1037/xge0000558}.

\bibitem[Chetverikov et~al.(2026)Chetverikov, Hahn, Liao, and Santos]{CHLS2026}
Denis Chetverikov, Jinyong Hahn, Zhipeng Liao, and Andres Santos.
\newblock {Standard errors when a regressor is randomly assigned}.
\newblock \emph{Quantitative Economics}, 17\penalty0 (4):\penalty0 1007--1032,
  2026.
\newblock \doi{10.3982/qe2933}.

\bibitem[Clifford and Sullivan(2023)]{conspiracy2023_jeps}
Scott Clifford and Brian~W. Sullivan.
\newblock {Do Survey Questions Spread Conspiracy Beliefs?}
\newblock \emph{Journal of Experimental Political Science}, 10\penalty0
  (2):\penalty0 231--241, 2023.
\newblock \doi{10.1017/xps.2023.1}.

\bibitem[Deeb and De~Chaisemartin(2022)]{DeebDeChaisemartin2022}
Antoine Deeb and Cl{\'e}ment De~Chaisemartin.
\newblock {Clustering and External Validity in Randomized Controlled Trials},
  2022.
\newblock Working paper, arXiv:1912.01052v7.

\bibitem[Driscoll and Nelson(2023)]{driscoll2022_jop}
Amanda Driscoll and Michael~J. Nelson.
\newblock {The Costs of Court Curbing: Evidence from the United States}.
\newblock \emph{The Journal of Politics}, 85\penalty0 (2):\penalty0 609--624,
  2023.
\newblock \doi{10.1086/723021}.

\bibitem[Eady and Rasmussen(2025)]{eady2025_apsr}
Gregory Eady and Anne Rasmussen.
\newblock {Gendered Perceptions and the Costs of Political Toxicity:
  Experimental Evidence from Politicians and Citizens in Four Democracies}.
\newblock \emph{American Political Science Review}, 119\penalty0 (3):\penalty0
  1446--1462, 2025.
\newblock \doi{10.1017/s0003055424001205}.

\bibitem[Eggers et~al.(2018)Eggers, Vivyan, and Wagner]{eggers2018_jop}
Andrew~C. Eggers, Nick Vivyan, and Markus Wagner.
\newblock {Corruption, Accountability, and Gender: Do Female Politicians Face
  Higher Standards in Public Life?}
\newblock \emph{The Journal of Politics}, 80\penalty0 (1):\penalty0 321--326,
  2018.
\newblock \doi{10.1086/694649}.

\bibitem[Frederiksen(2024)]{frederiksen2024_jop}
Kristian Vrede~Skaaning Frederiksen.
\newblock {Do Partisanship and Policy Agreement Make Citizens Tolerate
  Undemocratic Behavior?}
\newblock \emph{The Journal of Politics}, 86\penalty0 (2):\penalty0 766--781,
  2024.
\newblock \doi{10.1086/726938}.

\bibitem[Gift and Lastra-Anad{\'o}n(2026)]{gift2026_jeps}
Thomas Gift and Carlos~X. Lastra-Anad{\'o}n.
\newblock {Can Politicians Say That? What Shapes Public Responses to Speech
  Scandals}.
\newblock \emph{Journal of Experimental Political Science}, 13\penalty0
  (1):\penalty0 91--107, 2026.
\newblock \doi{10.1017/xps.2025.10010}.

\bibitem[Hainmueller et~al.(2014)Hainmueller, Hopkins, and Yamamoto]{HHY2014}
Jens Hainmueller, Daniel~J. Hopkins, and Teppei Yamamoto.
\newblock {Causal Inference in Conjoint Analysis: Understanding
  Multidimensional Choices via Stated Preference Experiments}.
\newblock \emph{Political Analysis}, 22\penalty0 (1):\penalty0 1--30, 2014.
\newblock \doi{10.1093/pan/mpt024}.

\bibitem[Heinzel et~al.(2025)Heinzel, Weaver, and
  Jorgensen]{worldbank2024_apsr}
Mirko Heinzel, Catherine Weaver, and Samantha Jorgensen.
\newblock {Bureaucratic Representation and Gender Mainstreaming in
  International Organizations: Evidence from the World Bank}.
\newblock \emph{American Political Science Review}, 119\penalty0 (1):\penalty0
  332--348, 2025.
\newblock \doi{10.1017/s0003055424000376}.

\bibitem[Jiang and Yang(2026)]{jiang2026_apsr}
Junyan Jiang and Songpo Yang.
\newblock {Portraits of Power: Facial Appearance and the Tacit Domain of
  Political Selection in China}.
\newblock \emph{American Political Science Review}, pages 1--22, 2026.
\newblock \doi{10.1017/s0003055426101749}.

\bibitem[Leeper et~al.(2020)Leeper, Hobolt, and Tilley]{LeeperHoboltTilley2020}
Thomas~J. Leeper, Sara~B. Hobolt, and James Tilley.
\newblock {Measuring Subgroup Preferences in Conjoint Experiments}.
\newblock \emph{Political Analysis}, 28\penalty0 (2):\penalty0 207--221, 2020.
\newblock \doi{10.1017/pan.2019.30}.

\bibitem[Lin(2013)]{Lin2013}
Winston Lin.
\newblock {Agnostic notes on regression adjustments to experimental data:
  Reexamining Freedman's critique}.
\newblock \emph{The Annals of Applied Statistics}, 7\penalty0 (1):\penalty0
  295--318, 2013.
\newblock \doi{10.1214/12-AOAS583}.

\bibitem[Liu and Zhang(2026)]{LiuZhang2026}
Y.~Liu and M.~Zhang.
\newblock {Within-Subject Experimental Designs: Carryover Bias, Pretesting, and
  Sensitivity Analysis}.
\newblock arXiv preprint arXiv:2608.26606v1, 2026.

\bibitem[MacKinnon et~al.(2023)MacKinnon, Nielsen, and Webb]{MNW2023b}
James~G. MacKinnon, Morten~{\O}rregaard Nielsen, and Matthew~D. Webb.
\newblock {Testing for the appropriate level of clustering in linear regression
  models}.
\newblock \emph{Journal of Econometrics}, 235\penalty0 (2):\penalty0
  2027--2056, 2023.
\newblock \doi{10.1016/j.jeconom.2023.03.005}.
\newblock arXiv:2301.04522v2.

\bibitem[Neyman(1990)]{Neyman1923}
Jerzy Neyman.
\newblock {On the Application of Probability Theory to Agricultural
  Experiments. Essay on Principles. Section 9}.
\newblock \emph{Statistical Science}, 5\penalty0 (4):\penalty0 465--472, 1990.
\newblock Translated by D. M. Dabrowska and T. P. Speed from the 1923 Polish
  original.

\bibitem[Orr and Huber(2020)]{animosity2020_ajps}
Lilla~V. Orr and Gregory~A. Huber.
\newblock {The Policy Basis of Measured Partisan Animosity in the United
  States}.
\newblock \emph{American Journal of Political Science}, 64\penalty0
  (3):\penalty0 569--586, 2020.
\newblock \doi{10.1111/ajps.12498}.

\bibitem[Robinson(2020)]{RobinsonThomas2020TEoM}
Thomas~S. Robinson.
\newblock Three essays on measuring political behaviour, 2020.

\bibitem[Robinson and Duch(2024)]{RobinsonDuch2024}
Thomas~S. Robinson and Raymond~M. Duch.
\newblock {How to Detect Heterogeneity in Conjoint Experiments}.
\newblock \emph{The Journal of Politics}, 86\penalty0 (2):\penalty0 412--427,
  2024.
\newblock \doi{10.1086/727597}.

\bibitem[Senn(2016)]{Senn2016}
Stephen Senn.
\newblock {Mastering variation: variance components and personalised medicine}.
\newblock \emph{Statistics in Medicine}, 35\penalty0 (7):\penalty0 966--977,
  2016.
\newblock \doi{10.1002/sim.6739}.

\bibitem[Teele et~al.(2018)Teele, Kalla, and Rosenbluth]{teele2018_apsr}
Dawn~Langan Teele, Joshua Kalla, and Frances Rosenbluth.
\newblock {The Ties That Double Bind: Social Roles and Women's
  Underrepresentation in Politics}.
\newblock \emph{American Political Science Review}, 112\penalty0 (3):\penalty0
  525--541, 2018.
\newblock \doi{10.1017/s0003055418000217}.

\bibitem[Toral(2024)]{toral2024_ajps}
Guillermo Toral.
\newblock {How Patronage Delivers: Political Appointments, Bureaucratic
  Accountability, and Service Delivery in Brazil}.
\newblock \emph{American Journal of Political Science}, 68\penalty0
  (2):\penalty0 797--815, 2024.
\newblock \doi{10.1111/ajps.12758}.

\bibitem[Zhirkov(2022)]{Zhirkov2022}
Kirill Zhirkov.
\newblock {Estimating and Using Individual Marginal Component Effects from
  Conjoint Experiments}.
\newblock \emph{Political Analysis}, 30\penalty0 (2):\penalty0 236--249, 2022.
\newblock \doi{10.1017/pan.2021.4}.

\end{thebibliography}


\begin{thebibliography}{37}
\providecommand{\natexlab}[1]{#1}
\providecommand{\url}[1]{\texttt{#1}}
\expandafter\ifx\csname urlstyle\endcsname\relax
  \providecommand{\doi}[1]{doi: #1}\else
  \providecommand{\doi}{doi: \begingroup \urlstyle{rm}\Url}\fi

\bibitem[Abadie et~al.(2023)Abadie, Athey, Imbens, and Wooldridge]{AAIW2023}
Alberto Abadie, Susan Athey, Guido~W Imbens, and Jeffrey~M Wooldridge.
\newblock {When Should You Adjust Standard Errors for Clustering?}
\newblock \emph{The Quarterly Journal of Economics}, 138\penalty0 (1):\penalty0
  1--35, 2023.
\newblock \doi{10.1093/qje/qjac038}.
\newblock Published online 2022.

\bibitem[Allie(2026)]{reptrap2026_apsr}
Feyaad Allie.
\newblock {The Representation Trap: How Minority Power Shapes Electoral
  Politics in India}.
\newblock \emph{American Political Science Review}, pages 1--20, 2026.
\newblock \doi{10.1017/s0003055426101774}.

\bibitem[Barnett et~al.(2025)Barnett, Blackman, and Shalaby]{barnett2025_jop}
Carolyn Barnett, Alexandra Blackman, and Marwa Shalaby.
\newblock {Gender Stereotypes in Autocracies: Experimental Evidence from
  Morocco}.
\newblock \emph{The Journal of Politics}, 87\penalty0 (3):\penalty0 995--1011,
  2025.
\newblock \doi{10.1086/733000}.

\bibitem[Blair et~al.(2025)Blair, Custer, and Roessler]{blair2025_ajps}
Robert~A. Blair, Samantha Custer, and Philip Roessler.
\newblock {Elites, the aid curse, and Chinese development finance: A conjoint
  survey experiment on elites' aid preferences in 141 low- and middle-income
  countries}.
\newblock \emph{American Journal of Political Science}, 69\penalty0
  (4):\penalty0 1519--1540, 2025.
\newblock \doi{10.1111/ajps.12926}.

\bibitem[Bush et~al.(2024)Bush, Donno, and Zetterberg]{bush2024_apsr}
Sarah~Sunn Bush, Daniela Donno, and P{\"a}r Zetterberg.
\newblock {International Rewards for Gender Equality Reforms in Autocracies}.
\newblock \emph{American Political Science Review}, 118\penalty0 (3):\penalty0
  1189--1203, 2024.
\newblock \doi{10.1017/s0003055423001016}.

\bibitem[Castanho~Silva et~al.(2023)Castanho~Silva, Neuner, and
  Wratil]{castanhosilva2023_jeps}
Bruno Castanho~Silva, Fabian~Guy Neuner, and Christopher Wratil.
\newblock {Populism and Candidate Support in the US: The Effects of ``Thin''
  and ``Host'' Ideology}.
\newblock \emph{Journal of Experimental Political Science}, 10\penalty0
  (3):\penalty0 438--447, 2023.
\newblock \doi{10.1017/xps.2022.9}.

\bibitem[Chu and Williamson(2025)]{chu2025_jop}
Jonathan~A. Chu and Scott Williamson.
\newblock {Respect the Process: The Public Cost of Unilateral Action in
  Comparative Perspective}.
\newblock \emph{The Journal of Politics}, 87\penalty0 (1):\penalty0 216--230,
  2025.
\newblock \doi{10.1086/730716}.

\bibitem[Clifford and Sullivan(2023)]{conspiracy2023_jeps}
Scott Clifford and Brian~W. Sullivan.
\newblock {Do Survey Questions Spread Conspiracy Beliefs?}
\newblock \emph{Journal of Experimental Political Science}, 10\penalty0
  (2):\penalty0 231--241, 2023.
\newblock \doi{10.1017/xps.2023.1}.

\bibitem[Cordell(2026)]{cordell2026_ajps}
Rebecca Cordell.
\newblock {Unpacking the role of in-group bias in US public opinion on human
  rights violations}.
\newblock \emph{American Journal of Political Science}, 70\penalty0
  (2):\penalty0 786--805, 2026.
\newblock \doi{10.1111/ajps.12995}.

\bibitem[Costa(2021)]{costa2021_ajps}
Mia Costa.
\newblock {Ideology, Not Affect: What Americans Want from Political
  Representation}.
\newblock \emph{American Journal of Political Science}, 65\penalty0
  (2):\penalty0 342--358, 2021.
\newblock \doi{10.1111/ajps.12571}.

\bibitem[De~Bruin et~al.(2025)De~Bruin, Levy, Schubiger, and
  Weintraub]{debruin2025_apsr}
Erica De~Bruin, Gabriella Levy, Livia~I. Schubiger, and Michael Weintraub.
\newblock {Out-Competing Rivals: Armed Group Governance and Civilian Attitudes
  in Colombia}.
\newblock \emph{American Political Science Review}, 119\penalty0 (4):\penalty0
  1792--1805, 2025.
\newblock \doi{10.1017/s0003055424000789}.

\bibitem[Driscoll and Nelson(2023)]{driscoll2022_jop}
Amanda Driscoll and Michael~J. Nelson.
\newblock {The Costs of Court Curbing: Evidence from the United States}.
\newblock \emph{The Journal of Politics}, 85\penalty0 (2):\penalty0 609--624,
  2023.
\newblock \doi{10.1086/723021}.

\bibitem[Eady and Rasmussen(2025)]{eady2025_apsr}
Gregory Eady and Anne Rasmussen.
\newblock {Gendered Perceptions and the Costs of Political Toxicity:
  Experimental Evidence from Politicians and Citizens in Four Democracies}.
\newblock \emph{American Political Science Review}, 119\penalty0 (3):\penalty0
  1446--1462, 2025.
\newblock \doi{10.1017/s0003055424001205}.

\bibitem[Eggers et~al.(2018)Eggers, Vivyan, and Wagner]{eggers2018_jop}
Andrew~C. Eggers, Nick Vivyan, and Markus Wagner.
\newblock {Corruption, Accountability, and Gender: Do Female Politicians Face
  Higher Standards in Public Life?}
\newblock \emph{The Journal of Politics}, 80\penalty0 (1):\penalty0 321--326,
  2018.
\newblock \doi{10.1086/694649}.

\bibitem[Fiebig et~al.(2010)Fiebig, Keane, Louviere, and Wasi]{FiebigEtAl2010}
Denzil~G. Fiebig, Michael~P. Keane, Jordan~J. Louviere, and Nada Wasi.
\newblock {The Generalized Multinomial Logit Model: Accounting for Scale and
  Coefficient Heterogeneity}.
\newblock \emph{Marketing Science}, 29\penalty0 (3):\penalty0 393--421, 2010.
\newblock \doi{10.1287/mksc.1090.0508}.

\bibitem[Finseraas et~al.(2026)Finseraas, Heath, Langsæther, and
  Smets]{finseraas2026_jop}
Henning Finseraas, Oliver Heath, Peter~Egge Langsæther, and Kaat Smets.
\newblock {How Group Appeals Shape Group--Party Linkages in Two Political
  Systems}.
\newblock \emph{The Journal of Politics}, 88\penalty0 (3):\penalty0 1264--1269,
  2026.
\newblock \doi{10.1086/735505}.

\bibitem[Frederiksen(2024)]{frederiksen2024_jop}
Kristian Vrede~Skaaning Frederiksen.
\newblock {Do Partisanship and Policy Agreement Make Citizens Tolerate
  Undemocratic Behavior?}
\newblock \emph{The Journal of Politics}, 86\penalty0 (2):\penalty0 766--781,
  2024.
\newblock \doi{10.1086/726938}.

\bibitem[Gaudette(2025)]{gaudette2025_ajps}
Jennifer Gaudette.
\newblock {Polarization in police union politics}.
\newblock \emph{American Journal of Political Science}, 69\penalty0
  (3):\penalty0 961--980, 2025.
\newblock \doi{10.1111/ajps.12932}.

\bibitem[Gift and Lastra-Anad{\'o}n(2026)]{gift2026_jeps}
Thomas Gift and Carlos~X. Lastra-Anad{\'o}n.
\newblock {Can Politicians Say That? What Shapes Public Responses to Speech
  Scandals}.
\newblock \emph{Journal of Experimental Political Science}, 13\penalty0
  (1):\penalty0 91--107, 2026.
\newblock \doi{10.1017/xps.2025.10010}.

\bibitem[Gottweis et~al.(2026)Gottweis, Weng, Daryin, Tu, Sirkovic, Myaskovsky,
  Glowaty, Weissenberger, Orlandi, Popovici, et~al.]{gottweis2026accelerating}
Juraj Gottweis, Wei-Hung Weng, Alexander Daryin, Tao Tu, Petar Sirkovic, Artiom
  Myaskovsky, Grzegorz Glowaty, Felix Weissenberger, Alessio Orlandi, Dan
  Popovici, et~al.
\newblock Accelerating scientific discovery with co-scientist.
\newblock \emph{Nature}, pages 1--3, 2026.

\bibitem[Hartmann(2026)]{hartmann2026_jop}
Felix Hartmann.
\newblock {Do Voters Value Relief over Preparedness? Evidence from Disaster
  Policies in Malawi}.
\newblock \emph{The Journal of Politics}, 88\penalty0 (4):\penalty0 1674--1680,
  2026.
\newblock \doi{10.1086/736446}.

\bibitem[Heinzel et~al.(2025)Heinzel, Weaver, and
  Jorgensen]{worldbank2024_apsr}
Mirko Heinzel, Catherine Weaver, and Samantha Jorgensen.
\newblock {Bureaucratic Representation and Gender Mainstreaming in
  International Organizations: Evidence from the World Bank}.
\newblock \emph{American Political Science Review}, 119\penalty0 (1):\penalty0
  332--348, 2025.
\newblock \doi{10.1017/s0003055424000376}.

\bibitem[Heinzel et~al.(2026)Heinzel, Reinsberg, and
  Siauwijaya]{heinzel2026_jop}
Mirko Heinzel, Bernhard Reinsberg, and Christian Siauwijaya.
\newblock {Understanding Resourcing Trade-Offs in International Organizations:
  Evidence from an Elite Survey Experiment}.
\newblock \emph{The Journal of Politics}, 88\penalty0 (3):\penalty0 1231--1244,
  2026.
\newblock \doi{10.1086/736339}.

\bibitem[Horiuchi et~al.(2018)Horiuchi, Smith, and Yamamoto]{horiuchi2018_pa}
Yusaku Horiuchi, Daniel~M. Smith, and Teppei Yamamoto.
\newblock {Measuring Voters' Multidimensional Policy Preferences with Conjoint
  Analysis: Application to Japan's 2014 Election}.
\newblock \emph{Political Analysis}, 26\penalty0 (2):\penalty0 190--209, 2018.
\newblock \doi{10.1017/pan.2018.2}.

\bibitem[Jiang and Yang(2026)]{jiang2026_apsr}
Junyan Jiang and Songpo Yang.
\newblock {Portraits of Power: Facial Appearance and the Tacit Domain of
  Political Selection in China}.
\newblock \emph{American Political Science Review}, pages 1--22, 2026.
\newblock \doi{10.1017/s0003055426101749}.

\bibitem[Lin(2013)]{Lin2013}
Winston Lin.
\newblock {Agnostic notes on regression adjustments to experimental data:
  Reexamining Freedman's critique}.
\newblock \emph{The Annals of Applied Statistics}, 7\penalty0 (1):\penalty0
  295--318, 2013.
\newblock \doi{10.1214/12-AOAS583}.

\bibitem[Martin(2021)]{martin2021_jeps}
Lucy E.~S. Martin.
\newblock {All Sins are not Created Equal: The Factors that Drive Perceptions
  of Corruption Severity}.
\newblock \emph{Journal of Experimental Political Science}, 8\penalty0
  (1):\penalty0 15--25, 2021.
\newblock \doi{10.1017/xps.2019.33}.

\bibitem[Mayne and Singh(2026)]{mayne2026_apsr}
Quinton Mayne and Shane~P. Singh.
\newblock {Attitudes Toward Electoral System Reform and Party System Change in
  the U.S.}
\newblock \emph{American Political Science Review}, 120\penalty0 (4):\penalty0
  1527--1550, 2026.
\newblock \doi{10.1017/s0003055426101658}.

\bibitem[Mbozi(2025)]{mbozi2025_jeps}
Fanisi Mbozi.
\newblock {When Do Voters See Fraud? Evaluating the Effects of Poll Supervision
  on Perceptions of Integrity}.
\newblock \emph{Journal of Experimental Political Science}, 12\penalty0
  (1):\penalty0 27--41, 2025.
\newblock \doi{10.1017/xps.2024.5}.

\bibitem[Neuner(2026)]{neuner2026_jeps}
Fabian~Guy Neuner.
\newblock {Can (Thin) Populism be Manipulated without Manipulating Host
  Ideology? Evidence from a Conjoint Validation Approach}.
\newblock \emph{Journal of Experimental Political Science}, 13\penalty0
  (3):\penalty0 289--303, 2026.
\newblock \doi{10.1017/xps.2025.10018}.

\bibitem[Orr and Huber(2020)]{animosity2020_ajps}
Lilla~V. Orr and Gregory~A. Huber.
\newblock {The Policy Basis of Measured Partisan Animosity in the United
  States}.
\newblock \emph{American Journal of Political Science}, 64\penalty0
  (3):\penalty0 569--586, 2020.
\newblock \doi{10.1111/ajps.12498}.

\bibitem[Peterson and Simonovits(2018)]{peterson2018_jop}
Erik Peterson and Gabor Simonovits.
\newblock {The Electoral Consequences of Issue Frames}.
\newblock \emph{The Journal of Politics}, 80\penalty0 (4):\penalty0 1283--1296,
  2018.
\newblock \doi{10.1086/698886}.

\bibitem[Seeberg(2026)]{youthwings2026_jop}
Henrik~Bech Seeberg.
\newblock {Do Politicians Listen to Youth Wings? Evidence from an Elite
  Experiment}.
\newblock \emph{The Journal of Politics}, 88\penalty0 (2):\penalty0 586--600,
  2026.
\newblock \doi{10.1086/734549}.

\bibitem[Teele et~al.(2018)Teele, Kalla, and Rosenbluth]{teele2018_apsr}
Dawn~Langan Teele, Joshua Kalla, and Frances Rosenbluth.
\newblock {The Ties That Double Bind: Social Roles and Women's
  Underrepresentation in Politics}.
\newblock \emph{American Political Science Review}, 112\penalty0 (3):\penalty0
  525--541, 2018.
\newblock \doi{10.1017/s0003055418000217}.

\bibitem[Thomas et~al.(2024)Thomas, Banerjee, Hankla, and
  Banerjee]{thomas2024_ajps}
Anjali Thomas, Sayan Banerjee, Charles Hankla, and Arindam Banerjee.
\newblock {Ethnonationalist Gender Norms: How Parties Shape Voter Attitudes
  toward Female Candidates in India}.
\newblock \emph{American Journal of Political Science}, 68\penalty0
  (3):\penalty0 1057--1074, 2024.
\newblock \doi{10.1111/ajps.12788}.

\bibitem[Toral(2024)]{toral2024_ajps}
Guillermo Toral.
\newblock {How Patronage Delivers: Political Appointments, Bureaucratic
  Accountability, and Service Delivery in Brazil}.
\newblock \emph{American Journal of Political Science}, 68\penalty0
  (2):\penalty0 797--815, 2024.
\newblock \doi{10.1111/ajps.12758}.

\bibitem[Vecchiato and Munger(2025)]{vecchiato2025_jeps}
Alessandro Vecchiato and Kevin Munger.
\newblock {Introducing the Visual Conjoint, with an Application to Candidate
  Evaluation on Social Media}.
\newblock \emph{Journal of Experimental Political Science}, 12\penalty0
  (1):\penalty0 57--71, 2025.
\newblock \doi{10.1017/xps.2024.15}.

\end{thebibliography}

\end{document}


\maketitle

\tableofcontents

\clearpage

\section{Proofs of Main Results and Design Adjustments}\label{sec:proofs}

Here, I provide self-contained, step-by-step proofs of all four main results in Proposition~1, a remark on two-tier heterogeneity identification, and proofs of the design adjustments summarized in Table~1 of the main text. The core finite-sample algebraic identities, exact expectations, variance bounds, and influence-function derivative identities in this section are machine-verified in Lean~4 with zero \texttt{sorry}s and zero custom axioms (found in replication materials \texttt{theory/lean/}). Standard asymptotic steps (laws of large numbers, Lyapunov CLT, delta-method remainder bounds) and the matrix multi-attribute derivations in Section~A.6 are proved analytically.

\paragraph{Shared Notation and Regularity Conditions (A4).} I maintain Assumptions~(A1)--(A4) listed in Section~2 of the main text along an asymptotic sequence $N \to \infty$ with $q = N/M \to q_\infty \in [0, 1]$. Explicitly, Assumption~(A4) requires: (i)~fixed $p \in (0, 1)$ with both arms observed in sample; (ii)~bounded round counts $1 \le J_i \le J_{\max} < \infty$ with a non-vanishing share of respondents having $J_i \ge 2$; (iii)~uniformly bounded $(4 + \eta)$-th moments of potential outcomes, $\sup_M n_{\mathcal{U}}^{-1}\sum_{i,j} |Y_{ij}(d)|^{4+\eta} < \infty$ for some $\eta > 0$ (bounded fourth moments suffice for consistency of variance estimators and $\hat{\sigma}_\tau^2$, while $(4 + \eta)$-th moments ensure $\mathbb{E}[|c_i^*|^{2+\eta/2}] < \infty$ for the Lyapunov CLT and variance-estimator consistency in Section~A.4); and (iv)~non-degenerate limiting variances ($\liminf \mathrm{Var}(c_i^*) > 0$ under the constant-effect null and $\liminf \mathrm{Var}(\psi_i) > 0$ for influence-function inference). For population respondents $i \in \mathcal{U} = \{1, \dots, M\}$ and rounds $j \in \{1, \dots, J_i\}$ (total unit-rounds $n_{\mathcal{U}} = \sum_{i=1}^M J_i$), write potential outcomes $Y_{ij}(d)$, unit-round treatment effects $\tau_{ij} = Y_{ij}(1) - Y_{ij}(0)$, respondent averages $\bar{\tau}_i = J_i^{-1}\sum_{j=1}^{J_i}\tau_{ij}$, population arm means $\mu_d = n_{\mathcal{U}}^{-1}\sum_{i,j} Y_{ij}(d)$, $\tau = \tau_{\mathrm{PATE}} = \mu_1 - \mu_0$, and centered potential errors $e_{ij}(d) = Y_{ij}(d) - \mu_d$. Write $v_p = p(1 - p)$. In the sample $\mathcal{S}$ of $N$ respondents, let $n_S = \sum_{i \in \mathcal{S}} J_i$, $P_i = J_i(J_i - 1)$, $P_S = \sum_{i \in \mathcal{S}} P_i$, $S_{DD} = \sum_{i \in \mathcal{S}}\sum_{j=1}^{J_i}(D_{ij} - \bar{D})^2 = n_S\bar{D}(1 - \bar{D})$, sample observation scores $u_{ij} = (D_{ij} - \bar{D})\hat{e}_{ij}$, and respondent cross-round score sums $c_i = \sum_{j \neq k} u_{ij} u_{ik}$. In two-arm OLS, the heteroskedasticity-robust and cluster-robust variance estimators are $\hat{V}_{\mathrm{HC0}} = S_{DD}^{-2}\sum_{i \in \mathcal{S}}\sum_{j=1}^{J_i} u_{ij}^2$ and $\hat{V}_{\mathrm{CR0}} = S_{DD}^{-2}\sum_{i \in \mathcal{S}}(\sum_{j=1}^{J_i} u_{ij})^2$. Expanding the square $(\sum_{j=1}^{J_i} u_{ij})^2 = \sum_{j=1}^{J_i} u_{ij}^2 + \sum_{j \neq k} u_{ij}u_{ik}$ shows that the variance gap isolates the within-respondent cross-round products:
\[
  C = \hat{V}_{\mathrm{CR0}} - \hat{V}_{\mathrm{HC0}} = \frac{1}{S_{DD}^2}\sum_{i \in \mathcal{S}} c_i.
\]

All proofs below build on the following oracle-score identity. Replacing the sample quantities $(\bar{Y}_1, \bar{Y}_0, \bar{D})$ with their population limits $(\mu_1, \mu_0, p)$, note that $e_{ij}(1) - e_{ij}(0) = (Y_{ij}(1) - \mu_1) - (Y_{ij}(0) - \mu_0) = \tau_{ij} - \tau$, so $D_{ij}e_{ij}(1) + (1 - D_{ij})e_{ij}(0) = e_{ij}(0) + D_{ij}(\tau_{ij} - \tau)$. Multiplying by $(D_{ij} - p)$ and using $D_{ij}(D_{ij} - p) = D_{ij}(1 - p)$ (since $D_{ij}^2 = D_{ij}$ for $D_{ij} \in \{0, 1\}$) defines
\begin{equation}\label{eq:s_oracle_u}
  u_{ij}^* = (D_{ij} - p)\big(D_{ij} e_{ij}(1) + (1 - D_{ij}) e_{ij}(0)\big)
  = (D_{ij} - p)\,e_{ij}(0) + D_{ij}(1 - p)(\tau_{ij} - \tau),
\end{equation}
and we set $c_i^* = \sum_{j \neq k} u_{ij}^* u_{ik}^*$.

\subsection{Proposition~1(1): Variance-Gap Identification and Two-Tier Interpretation}

\begin{lemma}[Oracle Cross-Round Score Factorization]\label{lem:c1}
  Under Assumptions~(A1) and (A3), for any respondent $i \in \mathcal{S}$ and distinct rounds $j \neq k$:
  \begin{equation}\label{eq:s_c1_exact}
    \mathbb{E}\big[u_{ij}^* u_{ik}^* \mid \mathcal{S}\big] = v_p^2\,(\tau_{ij} - \tau)(\tau_{ik} - \tau).
  \end{equation}
\end{lemma}

\begin{proof}
  Conditional on $\mathcal{S}$, potential outcomes $(e_{ij}(0), \tau_{ij})$ are fixed, while $D_{ij}$ and $D_{ik}$ are independent $\mathrm{Bernoulli}(p)$ random variables. Taking conditional expectations of \eqref{eq:s_oracle_u} removes the baseline term because $\mathbb{E}[D_{ij} - p \mid \mathcal{S}] = 0$, leaving
  \[
    \mathbb{E}[u_{ij}^* \mid \mathcal{S}]
    = \mathbb{E}[D_{ij} - p]\,e_{ij}(0) + \mathbb{E}[D_{ij}](1 - p)(\tau_{ij} - \tau)
    = p(1 - p)(\tau_{ij} - \tau)
    = v_p(\tau_{ij} - \tau).
  \]
  Because $D_{ij} \perp D_{ik}$ conditional on $\mathcal{S}$, the product expectation factorizes:
  \[
    \mathbb{E}[u_{ij}^* u_{ik}^* \mid \mathcal{S}]
    = \mathbb{E}[u_{ij}^* \mid \mathcal{S}]\,\mathbb{E}[u_{ik}^* \mid \mathcal{S}]
    = v_p^2\,(\tau_{ij} - \tau)(\tau_{ik} - \tau).
  \]
  In particular, the cross-round baseline term $(D_{ij} - p)(D_{ik} - p)e_{ij}(0)e_{ik}(0)$ has expectation $\mathbb{E}[D_{ij} - p]\,\mathbb{E}[D_{ik} - p]\,e_{ij}(0)e_{ik}(0) = 0$, regardless of how strongly $Y_{ij}(0)$ and $Y_{ik}(0)$ correlate within respondent~$i$.
\end{proof}

\begin{proof}[Proof of Proposition~1(1)]
  Consider the balanced-$J$ design ($J_i \equiv J \ge 2$, $n_S = NJ$, $P_S = NJ(J-1)$).
  \begin{enumerate}
    \item \emph{Population expectation and within/between decomposition.} Let $a_j = \tau_{ij} - \tau$, so $\sum_{j=1}^J a_j = J(\bar{\tau}_i - \tau)$. Writing $a_j = (\tau_{ij} - \bar{\tau}_i) + (\bar{\tau}_i - \tau)$ and expanding the square eliminates the cross-term because $\sum_{j=1}^J(\tau_{ij} - \bar{\tau}_i) = 0$, giving $\sum_{j=1}^J a_j^2 = J s_{\tau,i}^2 + J(\bar{\tau}_i - \tau)^2$ where $s_{\tau,i}^2 = J^{-1}\sum_{j=1}^J(\tau_{ij} - \bar{\tau}_i)^2$. Applying $\sum_{j \neq k} a_j a_k = (\sum_{j=1}^J a_j)^2 - \sum_{j=1}^J a_j^2$ therefore yields
          \begin{align*}
            \sum_{j \neq k}(\tau_{ij} - \tau)(\tau_{ik} - \tau)
             & = J^2(\bar{\tau}_i - \tau)^2 - \big[J s_{\tau,i}^2 + J(\bar{\tau}_i - \tau)^2\big] \\
             & = J(J - 1)(\bar{\tau}_i - \tau)^2 - J s_{\tau,i}^2.
          \end{align*}
          Summing \eqref{eq:s_c1_exact} over all $J(J - 1)$ ordered pairs $(j \neq k)$ and averaging across $i \in \mathcal{U}$ under Assumption~(A2) yields $\mathbb{E}[N^{-1}\sum_{i \in \mathcal{S}} c_i^*] = J(J - 1)v_p^2\sigma_\tau^2$, where
          \[
            \sigma_\tau^2
            = \frac{1}{MJ(J - 1)}\sum_{i=1}^M \sum_{j \neq k}(\tau_{ij} - \tau)(\tau_{ik} - \tau)
            = V_{\bar{\tau}} - \frac{1}{J - 1}\bar{s}_{\tau,\mathrm{within}}^2,
          \]
          with $V_{\bar{\tau}} = M^{-1}\sum_{i=1}^M (\bar{\tau}_i - \tau)^2$ and $\bar{s}_{\tau,\mathrm{within}}^2 = (MJ)^{-1}\sum_{i,j}(\tau_{ij} - \bar{\tau}_i)^2$.
    \item \emph{Plug-in consistency.} Expanding the sample residual $\hat{e}_{ij} = e_{ij}(D_{ij}) - D_{ij}(\bar{Y}_1 - \mu_1) - (1 - D_{ij})(\bar{Y}_0 - \mu_0)$ and $\bar{D} = p + (\bar{D} - p)$ writes $u_{ij} - u_{ij}^*$ as a linear combination of the $O_p(N^{-1/2})$ estimation errors $(\bar{Y}_1 - \mu_1, \bar{Y}_0 - \mu_0, \bar{D} - p)$ times bounded-moment unit-round variables. Under the fourth-moment bound in Assumption~(A4), $\mathrm{Var}(N^{-1}\sum_{i \in \mathcal{S}} c_i^*) = O(N^{-1})$ (with finite-population sampling factor $1 - q \le 1$, reducing to pure randomization variance at $q = 1$), so $N^{-1}\sum_{i \in \mathcal{S}} c_i^* = J(J - 1)v_p^2\sigma_\tau^2 + O_p(N^{-1/2})$ by Chebyshev's inequality, while $N^{-1}\sum_{i \in \mathcal{S}}(c_i - c_i^*) = O_p(N^{-1/2})$ and $S_{DD}/n_S = \bar{D}(1 - \bar{D}) = v_p + O_p(N^{-1/2})$. Substituting $S_{DD}^2 = (NJ)^2\bar{D}^2(1 - \bar{D})^2$ into $NJ\,C = (NJ/S_{DD}^2)\sum_{i \in \mathcal{S}} c_i$ gives
          \[
            N J\,C
            = \frac{N J}{S_{DD}^2}\sum_{i \in \mathcal{S}} c_i
            = \frac{N^{-1}\sum_{i \in \mathcal{S}} c_i}{J\,\bar{D}^2(1 - \bar{D})^2}
            = \frac{J(J - 1)v_p^2\sigma_\tau^2 + O_p(N^{-1/2})}{J v_p^2 + O_p(N^{-1/2})}
            = (J - 1)\sigma_\tau^2 + O_p(N^{-1/2}).
          \]
    \item \emph{Constant-effect limit.} When $\tau_{ij} \equiv \tau$, \eqref{eq:s_oracle_u} gives $\mathbb{E}[u_{ij}^* \mid \mathcal{S}] = 0$ identically, so $\mathbb{E}[c_i^* \mid \mathcal{S}] = 0$ and $N^{-1}\sum_{i \in \mathcal{S}} c_i^* = O_p(N^{-1/2})$. Dividing by $NJ v_p^2$ yields $C = O_p(N^{-3/2})$ (with a small $O(N^{-2})$ negative leverage bias from estimating $(\bar{Y}_1, \bar{Y}_0)$ in finite samples), whereas both $\hat{V}_{\mathrm{HC2}}$ and $\hat{V}_{\mathrm{CR0}}$ are of order $O_p(N^{-1})$; hence $\hat{V}_{\mathrm{CR0}}/\hat{V}_{\mathrm{HC2}} = 1 + O_p(N^{-1/2}) \xrightarrow{p} 1$ and the two variance estimators are asymptotically equivalent. \qedhere
  \end{enumerate}
\end{proof}

\begin{remark}[Two-Tier Identification and Without-Replacement Assignment]\label{rem:two_tier}\leavevmode
  \begin{enumerate}
    \item \emph{Lower bound versus point identification.} Under Assumptions~(A1)--(A4) alone, $\sigma_\tau^2 = V_{\bar{\tau}} - (J - 1)^{-1}\bar{s}_{\tau,\mathrm{within}}^2$ is a signed cross-round covariance whose positive part always lower-bounds between-respondent variance: $\max(\sigma_\tau^2, 0) \le V_{\bar{\tau}}$. Without round-to-round stability, $\sigma_\tau^2$ can be negative---for instance, in a four-round design with independent binary traits $X_i, Z_i \in \{-1, 1\}$ and $(\tau_{i1}, \tau_{i2}, \tau_{i3}, \tau_{i4}) = (X_i+Z_i,\allowbreak X_i+Z_i,\allowbreak X_i-Z_i,\allowbreak X_i-Z_i)$, we have $\bar{\tau}_i = X_i$ (so $V_{\bar{\tau}} = 1$) and $s_{\tau,i}^2 = Z_i^2 = 1$, giving $\sigma_\tau^2 = 1 - 1/3 = 2/3$; conditioning on $X_i$ leaves residual effects $(+Z_i,\allowbreak +Z_i,\allowbreak -Z_i,\allowbreak -Z_i)$ with between-variance $0$ and within-variance $1$, giving $\sigma_{\tau \mid X}^2 = 0 - 1/3 = -1/3$ and ratio $1 - (-1/3)/(2/3) = 1.50$. Point-identifying non-negative persistent variance (so $\sqrt{\sigma_\tau^2}$ is an SD and $R^2_{\mathrm{het}} \in [0, 1]$) therefore rests on Tier-2 stability: under constant within-respondent effects ($\tau_{ij} = \bar{\tau}_i$), $\sigma_\tau^2 = V_{\bar{\tau}}$ exactly; under i.i.d.\ random round contexts around $\mu_i = \mathbb{E}_C[\tau_i(C)]$, taking expectations over the independent round contexts sets $\mathbb{E}[\tau_{ij} - \tau \mid i] = \mu_i - \tau$ and yields $\sigma_\tau^2 = \mathrm{Var}(\mu_i)$ (while $\sigma_\tau^2 = V_{\bar{\tau}} - (J-1)^{-1}\bar{s}_{\tau,\mathrm{within}}^2$ still holds for the realized $J$-round average $\bar{\tau}_i$).
    \item \emph{Without-replacement round assignment.} Forcing a fixed number $m = pJ$ of treated rounds per respondent implies $\mathrm{Var}(\sum_{j=1}^J D_{ij}) = 0$. Expanding $0 = J v_p + J(J - 1)\mathrm{Cov}(D_{ij}, D_{ik})$ gives $\mathrm{Cov}(D_{ij}, D_{ik}) = -v_p/(J - 1) < 0$, violating Assumption~(A3) and injecting a mechanical negative baseline covariance into $C$.
  \end{enumerate}
\end{remark}

\subsection{Proposition~1(2): Interpolated Finite-Population Variance \texorpdfstring{$\hat{V}(q)$}{V-hat(q)}}

\begin{proof}[Proof of Proposition~1(2)]
  \begin{enumerate}
    \item \emph{Exact design-plus-sampling variance.} Decompose the estimation error into design and sampling components:
          \[
            \hat{\tau} - \tau_{\mathrm{PATE}} = (\hat{\tau} - \tau_{\mathrm{SATE}}) + (\tau_{\mathrm{SATE}} - \tau_{\mathrm{PATE}}).
          \]
          Because $\mathbb{E}[\hat{\tau} \mid \mathcal{S}] = \tau_{\mathrm{SATE}} + O_p(N^{-1})$, the law of total variance decouples the two pieces to leading order: $\mathrm{Var}(\hat{\tau} - \tau_{\mathrm{PATE}}) = \mathbb{E}[\mathrm{Var}(\hat{\tau} - \tau_{\mathrm{SATE}} \mid \mathcal{S})] + \mathrm{Var}(\tau_{\mathrm{SATE}} - \tau_{\mathrm{PATE}}) + o(N^{-1})$.
          \begin{itemize}
            \item For the design variance, conditional on $\mathcal{S}$ the $n_S = NJ$ treatments are independent $\mathrm{Bernoulli}(p)$ draws, so standard Neyman variance gives
                  \[
                    N J\,\mathrm{Var}(\hat{\tau} - \tau_{\mathrm{SATE}} \mid \mathcal{S})
                    = \frac{S_{1,\mathcal{S}}^2}{p} + \frac{S_{0,\mathcal{S}}^2}{1 - p} - V_{\mathrm{total},\mathcal{S}} + o_p(1),
                  \]
                  where $S_{d,\mathcal{S}}^2$ is the sample variance of $Y_{ij}(d)$ and $V_{\mathrm{total},\mathcal{S}} = n_S^{-1}\sum_{i \in \mathcal{S}}\sum_{j=1}^J (\tau_{ij} - \tau_{\mathrm{SATE}})^2$.
            \item For the sampling variance, $\tau_{\mathrm{SATE}} = N^{-1}\sum_{i \in \mathcal{S}} \bar{\tau}_i$ is the mean of a simple random sample of $N$ respondents drawn without replacement from $M$ ($q = N/M$), so $\mathrm{Var}(\tau_{\mathrm{SATE}} - \tau_{\mathrm{PATE}}) = (1 - q)N^{-1}V_{\bar{\tau}} + O(M^{-1})$; multiplying by $NJ$ gives $(1 - q)J V_{\bar{\tau}} + O(M^{-1})$.
          \end{itemize}
          Adding the two scaled pieces yields $N J\,\mathrm{Var}(\hat{\tau} - \tau_{\mathrm{PATE}}) = p^{-1}S_1^2 + (1 - p)^{-1}S_0^2 - V_{\mathrm{total}} + (1 - q)J V_{\bar{\tau}} + o(1)$. Now split $-V_{\mathrm{total}} = -(1 - q)V_{\mathrm{total}} - q V_{\mathrm{total}}$ to isolate $(1 - q)(J V_{\bar{\tau}} - V_{\mathrm{total}}) - q V_{\mathrm{total}}$, and substitute the ANOVA identity $V_{\mathrm{total}} = V_{\bar{\tau}} + \bar{s}_{\tau,\mathrm{within}}^2$:
          \[
            J V_{\bar{\tau}} - V_{\mathrm{total}}
            = (J - 1)V_{\bar{\tau}} - \bar{s}_{\tau,\mathrm{within}}^2
            = (J - 1)\!\left(V_{\bar{\tau}} - \frac{1}{J - 1}\bar{s}_{\tau,\mathrm{within}}^2\right)
            = (J - 1)\sigma_\tau^2.
          \]
          Within-respondent variance $\bar{s}_{\tau,\mathrm{within}}^2$ thus cancels cleanly from the $(1 - q)$ term, giving
          \begin{equation}\label{eq:s_true_var}
            N J\,\mathrm{Var}(\hat{\tau} - \tau_{\mathrm{PATE}})
            = \frac{S_1^2}{p} + \frac{S_0^2}{1 - p} + (1 - q)(J - 1)\sigma_\tau^2 - q\,V_{\mathrm{total}} + o(1).
          \end{equation}
    \item \emph{Asymptotic conservatism.} Standard LLN convergence gives $N J\,\hat{V}_{\mathrm{HC2}} \xrightarrow{p} p^{-1}S_1^2 + (1-p)^{-1}S_0^2$, while Proposition~1(1) gives $N J\,C \xrightarrow{p} (J - 1)\sigma_\tau^2$. Subtracting \eqref{eq:s_true_var} from $\hat{V}(q) = \hat{V}_{\mathrm{HC2}} + (1 - q)C$ cancels the first three terms and leaves $N J(\hat{V}(q) - \mathrm{Var}(\hat{\tau})) \xrightarrow{p} q_\infty V_{\mathrm{total}} \ge 0$, matching \citet[][eq.~14]{AAIW2023}.
    \item \emph{Deterministic non-negativity.} Substituting $C = \hat{V}_{\mathrm{CR0}} - \hat{V}_{\mathrm{HC0}}$ into $\hat{V}(q) = \hat{V}_{\mathrm{HC2}} + (1 - q)C$ and adding and subtracting $\hat{V}_{\mathrm{HC0}}$ rearranges the estimator as a sum of three non-negative terms:
          \[
            \hat{V}(q) = (\hat{V}_{\mathrm{HC2}} - \hat{V}_{\mathrm{HC0}}) + q\,\hat{V}_{\mathrm{HC0}} + (1 - q)\hat{V}_{\mathrm{CR0}}.
          \]
          In two-arm OLS, observation leverages are $h_{ij} = N_1^{-1}$ for treated observations and $h_{ij} = N_0^{-1}$ for control observations, so $h_{ij} \in (0, 1)$, $(1 - h_{ij})^{-1} > 1$, and $\hat{V}_{\mathrm{HC2}} - \hat{V}_{\mathrm{HC0}} = S_{DD}^{-2}\sum_{i,j}[(1 - h_{ij})^{-1} - 1]u_{ij}^2 \ge 0$. Since $q \in [0, 1]$ and $\hat{V}_{\mathrm{HC0}}, \hat{V}_{\mathrm{CR0}} \ge 0$, every term is non-negative, giving $\hat{V}(q) \ge \hat{V}_{\mathrm{HC2}} - \hat{V}_{\mathrm{HC0}} \ge 0$ on every finite sample. \qedhere
  \end{enumerate}
\end{proof}

\noindent\emph{Context-averaged target note.} Suppose round contexts are drawn i.i.d.\ each round ($\tau_{ij} = \mu_i + \eta_{ij}$ with $\mathbb{E}[\eta_{ij} \mid i] = 0$, $\mathrm{Var}(\eta_{ij} \mid i) = s_{\mathrm{ctx},i}^2$, and population average $s_{\mathrm{ctx}}^2$, so $\mathbb{E}[\bar{s}_{\tau,\mathrm{within}}^2] = \frac{J - 1}{J}s_{\mathrm{ctx}}^2$ and $\mathbb{E}[V_{\mathrm{total}}] = \sigma_\tau^2 + s_{\mathrm{ctx}}^2$) and the estimand is respondents' context-averaged effect $\tau_{\mathrm{ctx}} = M^{-1}\sum_{i=1}^M \mu_i$ rather than the realized-round average. Decomposing $\hat{\tau} - \tau_{\mathrm{ctx}} = (\hat{\tau} - \tau_{\mathrm{SATE}}) + (\tau_{\mathrm{SATE}} - \tau_{\mathcal{S},\mathrm{ctx}}) + (\tau_{\mathcal{S},\mathrm{ctx}} - \tau_{\mathrm{ctx}})$ with $\tau_{\mathcal{S},\mathrm{ctx}} = N^{-1}\sum_{i \in \mathcal{S}}\mu_i$ yields three asymptotically uncorrelated components with $NJ$-scaled variances $p^{-1}S_1^2 + (1-p)^{-1}S_0^2 - (\sigma_\tau^2 + s_{\mathrm{ctx}}^2)$, $NJ\,\mathrm{Var}(N^{-1}\sum_{i \in \mathcal{S}}\bar{\eta}_i) = s_{\mathrm{ctx}}^2$, and $(1 - q)J\sigma_\tau^2$. Summing cancels $-s_{\mathrm{ctx}}^2$ against $+s_{\mathrm{ctx}}^2$ (adding $+q s_{\mathrm{ctx}}^2 = +q\frac{J}{J-1}\mathbb{E}[\bar{s}_{\tau,\mathrm{within}}^2]$ relative to \eqref{eq:s_true_var}) and yields $N J\,\mathrm{Var}(\hat{\tau} - \tau_{\mathrm{ctx}}) = p^{-1}S_1^2 + (1 - p)^{-1}S_0^2 + (1 - q)(J - 1)\sigma_\tau^2 - q\sigma_\tau^2 + o(1)$, reducing the conservatism gap of $\hat{V}(q)$ to $q\sigma_\tau^2$---which $\hat{V}_{\mathrm{sharp}}(q)$ below cancels asymptotically exactly.

\subsection{Proposition~1(3): Sharpened Finite-Population Variance and Unequal-\texorpdfstring{$J_i$}{Ji} Scaling}

Allowing general unequal round counts $J_i \ge 1$ (with at least one $J_i \ge 2$), define
\begin{equation}\label{eq:s_csharp}
  C_{\mathrm{sharp}} = \frac{1}{S_{DD}^2}\sum_{i \in \mathcal{S}:\, J_i \ge 2} \frac{c_i}{J_i - 1},
  \qquad
  \hat{V}_{\mathrm{sharp}}(q) = \hat{V}_{\mathrm{HC2}} + (1 - q)C - q\max(C_{\mathrm{sharp}}, 0).
\end{equation}
When $J_i \equiv J$, $C_{\mathrm{sharp}} = C/(J - 1)$ identically.

\begin{proposition}[Deterministic Non-Negativity and Asymptotic Conservatism of $\hat{V}_{\mathrm{sharp}}(q)$]\label{prop:s_c3}
  On every finite sample and for all $q \in [0, 1]$, $\hat{V}_{\mathrm{sharp}}(q) \ge \hat{V}_{\mathrm{HC2}} - \hat{V}_{\mathrm{HC0}} \ge 0$. Under (A1)--(A4) with bounded $J_i$, $\hat{V}_{\mathrm{sharp}}(q)$ is asymptotically conservative for $\mathrm{Var}(\hat{\tau})$. Letting $\theta_{\mathrm{sharp}} = n_{\mathcal{U}}^{-1}\sum_{i:\, J_i \ge 2}\big[J_i(\bar{\tau}_i - \tau)^2 - \frac{J_i}{J_i - 1}s_{\tau,i}^2\big]$ denote the probability limit of $n_S C_{\mathrm{sharp}}$, $\hat{V}_{\mathrm{sharp}}(q)$ strictly improves on $\hat{V}(q)$ asymptotically whenever $q > 0$ and $\theta_{\mathrm{sharp}} > 0$---which reduces to $\sigma_\tau^2 > 0$ under balanced $J$, or holds under unequal $J_i$ whenever within-respondent effects are constant ($\tau_{ij} = \bar{\tau}_i$) with non-degenerate heterogeneity among respondents having $J_i \ge 2$.
\end{proposition}

\begin{proof}
  \begin{enumerate}
    \item \emph{Deterministic non-negativity.} For each respondent $i$ with $J_i \ge 2$, the Cauchy--Schwarz inequality gives $(\sum_{j=1}^{J_i} u_{ij})^2 \le J_i\sum_{j=1}^{J_i} u_{ij}^2$. Substituting $(\sum_{j=1}^{J_i} u_{ij})^2 = \sum_{j=1}^{J_i} u_{ij}^2 + c_i$ and subtracting $\sum_{j=1}^{J_i} u_{ij}^2$ from both sides yields
          \[
            c_i \le (J_i - 1)\sum_{j=1}^{J_i} u_{ij}^2
            \quad\Longrightarrow\quad
            \frac{c_i}{J_i - 1} \le \sum_{j=1}^{J_i} u_{ij}^2.
          \]
          Summing over $i \in \mathcal{S}$ with $J_i \ge 2$ (and adding the non-negative terms $\sum_{j=1}^{J_i} u_{ij}^2$ for any $J_i = 1$ respondents) and dividing by $S_{DD}^2$ yields $C_{\mathrm{sharp}} \le \hat{V}_{\mathrm{HC0}}$. If $C_{\mathrm{sharp}} \le 0$, then $\hat{V}_{\mathrm{sharp}}(q) = \hat{V}(q) \ge \hat{V}_{\mathrm{HC2}} - \hat{V}_{\mathrm{HC0}} \ge 0$ by Proposition~1(2). If $C_{\mathrm{sharp}} > 0$, subtracting $q C_{\mathrm{sharp}}$ from the Step~3 identity of Proposition~1(2) gives
          \[
            \hat{V}_{\mathrm{sharp}}(q) = (\hat{V}_{\mathrm{HC2}} - \hat{V}_{\mathrm{HC0}}) + (1 - q)\hat{V}_{\mathrm{CR0}} + q(\hat{V}_{\mathrm{HC0}} - C_{\mathrm{sharp}}) \ge \hat{V}_{\mathrm{HC2}} - \hat{V}_{\mathrm{HC0}} \ge 0.
          \]
    \item \emph{Asymptotic conservatism and sharpening under unequal $J_i$.} First extend \eqref{eq:s_true_var} to unequal bounded round counts $J_i \ge 1$ (with population mean $\mu_J = n_{\mathcal{U}}/M$ and ordered-pair sum $P_M = \sum_{i=1}^M P_i$). Linearizing the ratio $\tau_{\mathrm{SATE}} - \tau_{\mathrm{PATE}} = n_S^{-1}\sum_{i \in \mathcal{S}} J_i(\bar{\tau}_i - \tau) = (N\mu_J)^{-1}\sum_{i \in \mathcal{S}} J_i(\bar{\tau}_i - \tau) + O_p(N^{-1})$ gives sampling variance $n_S\,\mathrm{Var}(\tau_{\mathrm{SATE}} - \tau_{\mathrm{PATE}}) = (1 - q)n_{\mathcal{U}}^{-1}\sum_{i=1}^M J_i^2(\bar{\tau}_i - \tau)^2 + o(1)$. Adding the conditional Neyman design variance $p^{-1}S_1^2 + (1 - p)^{-1}S_0^2 - V_{\mathrm{total}}$, splitting $-V_{\mathrm{total}} = -(1 - q)V_{\mathrm{total}} - q V_{\mathrm{total}}$ with $V_{\mathrm{total}} = n_{\mathcal{U}}^{-1}\sum_{i=1}^M [J_i(\bar{\tau}_i - \tau)^2 + J_i s_{\tau,i}^2]$, and using $J_i^2 - J_i = J_i(J_i - 1)$ (with $s_{\tau,i}^2 = 0$ whenever $J_i = 1$) yields
          \[
            n_S\,\mathrm{Var}(\hat{\tau} - \tau_{\mathrm{PATE}})
            = \frac{S_1^2}{p} + \frac{S_0^2}{1 - p} + (1 - q)\frac{P_M}{n_{\mathcal{U}}}\sigma_\tau^2 - q V_{\mathrm{total}} + o(1),
          \]
          where $n_S C \xrightarrow{p} (P_M/n_{\mathcal{U}})\sigma_\tau^2$ by the plug-in argument of Proposition~1(1). Next, applying Lemma~\ref{lem:c1} and the within/between identity from Proposition~1(1) to respondent $i$ with $J_i \ge 2$ (where $s_{\tau,i}^2 = J_i^{-1}\sum_{j=1}^{J_i}(\tau_{ij} - \bar{\tau}_i)^2$) gives $\mathbb{E}[c_i^* \mid \mathcal{S}] = v_p^2[J_i(J_i - 1)(\bar{\tau}_i - \tau)^2 - J_i s_{\tau,i}^2]$. Dividing by $J_i - 1$ yields
          \[
            \mathbb{E}\!\left[\frac{c_i^*}{J_i - 1} \,\Big|\, \mathcal{S}\right]
            = v_p^2\!\left[J_i(\bar{\tau}_i - \tau)^2 - \frac{J_i}{J_i - 1}s_{\tau,i}^2\right]
            \le v_p^2\,J_i(\bar{\tau}_i - \tau)^2.
          \]
          Multiplying $C_{\mathrm{sharp}}$ by $n_S$ and using $S_{DD}^2/n_S = n_S\bar{D}^2(1-\bar{D})^2$ gives $n_S C_{\mathrm{sharp}} \xrightarrow{p} \theta_{\mathrm{sharp}} \le n_{\mathcal{U}}^{-1}\sum_{i=1}^M J_i(\bar{\tau}_i - \tau)^2 \le V_{\mathrm{total}}$. Subtracting the unequal-$J_i$ variance expansion above therefore leaves $n_S(\hat{V}_{\mathrm{sharp}}(q) - \mathrm{Var}(\hat{\tau})) \xrightarrow{p} q_\infty(V_{\mathrm{total}} - \max(\theta_{\mathrm{sharp}}, 0)) \ge 0$, matching $\sigma_\tau^2$ under balanced $J$ and cancelling $q_\infty V_{\mathrm{total}}$ exactly when $\tau_{ij} = \bar{\tau}_i$ and all $J_i \ge 2$. Under unequal $J_i$ with round-varying effects, because $\sigma_\tau^2$ weights respondents by ordered pairs $J_i(J_i - 1)$ whereas $\theta_{\mathrm{sharp}}$ weights them by $J_i$, one can have $\sigma_\tau^2 > 0$ while $\theta_{\mathrm{sharp}} \le 0$: for example, an equal mixture of $J_i = 2$ units with $\tau_{ij} \in \{+3, -3\}$ (contributing $c_i^*/v_p^2 = 2(-9) = -18$, $P_i = 2$) and $J_i = 10$ units with $\tau_{ij} \equiv \pm 1$ (contributing $c_i^*/v_p^2 = 10 \times 9 = 90$, $P_i = 90$) yields pair-weighted $\sigma_\tau^2 = (-18 + 90)/(2 + 90) = 18/23 > 0$, whereas $\theta_{\mathrm{sharp}} = (-18/1 + 90/9)/(2 + 10) = -2/3 < 0$. In that case $\max(C_{\mathrm{sharp}}, 0) \xrightarrow{p} 0$ and $\hat{V}_{\mathrm{sharp}}(q)$ coincides asymptotically with $\hat{V}(q)$ while remaining conservative. By contrast, global rescaling $(n_S/P_S)C$ weights respondent $i$ by $P_i/\bar{P}$ and can exceed $V_{\mathrm{total}}$ if heterogeneity concentrates on high-$J_i$ respondents. \qedhere
  \end{enumerate}
\end{proof}

\subsection{Proposition~1(4): Variance-Gap Estimator, Test Power, and Influence Function}

Let $\bar{J} = n_S/N$, $\bar{P} = P_S/N$, and $\hat{\kappa} = \bar{P}\,\bar{D}^2(1 - \bar{D})^2$. Because $S_{DD} = n_S\bar{D}(1 - \bar{D}) = N\bar{J}\bar{D}(1 - \bar{D})$, the general variance-gap estimator is
\[
  \hat{\sigma}_\tau^2 = \frac{n_S^2}{P_S}\,C = \frac{n_S^2}{N\bar{P}\,n_S^2\bar{D}^2(1 - \bar{D})^2}\sum_{i \in \mathcal{S}} c_i = \frac{1}{N\hat{\kappa}}\sum_{i \in \mathcal{S}} c_i.
\]

\paragraph{Null distribution and local test power.} Under constant effects ($\tau_{ij} \equiv \tau$), \eqref{eq:s_oracle_u} reduces to $u_{ij}^* = (D_{ij} - p)e_{ij}(0)$, so Lemma~\ref{lem:c1} gives $\mathbb{E}[c_i^* \mid \mathcal{S}] = 0$. Because $c_i^*$ is quadratic in outcomes, the uniformly bounded $(4 + \eta)$-th moment condition in Assumption~(A4) yields $\mathbb{E}[|c_i^*|^{2 + \eta/2}] < \infty$ by H\"older's inequality; together with $\liminf \mathrm{Var}(c_i^*) > 0$ (and the fact that all plug-in gradient limits vanish under constant effects), the Lyapunov CLT and sample-variance consistency yield $T = \sqrt{N}\bar{c}/s_c \xrightarrow{d} \mathcal{N}(0, 1)$. To derive the exact null variance under balanced $J$ and equicorrelated Gaussian baseline errors ($\mathrm{Var}(e_{ij}(0)) = \sigma_Y^2$, $\mathrm{Corr}(e_{ij}(0), e_{ik}(0)) = \rho_\varepsilon$ for $j \neq k$), write $c_i^* = 2\sum_{1 \le j < k \le J} u_{ij}^* u_{ik}^*$ and expand
\[
  \mathrm{Var}(c_i^*) = \mathbb{E}[(c_i^*)^2] = 4\sum_{j < k}\sum_{j' < k'} \mathbb{E}[u_{ij}^* u_{ik}^* u_{ij'}^* u_{ik'}^*].
\]
Whenever $\{j, k\} \neq \{j', k'\}$, at least one round index appears only once in the four-way product; because $(D_{i1} - p), \dots, (D_{iJ} - p)$ are mutually independent with mean zero, every such cross-term vanishes identically. Only the $\binom{J}{2} = J(J - 1)/2$ matched pairs $\{j, k\} = \{j', k'\}$ survive, each contributing
\[
  4\,\mathbb{E}[(D_{ij} - p)^2]\,\mathbb{E}[(D_{ik} - p)^2]\,\mathbb{E}[e_{ij}(0)^2 e_{ik}(0)^2]
  = 4 v_p^2\,\mathbb{E}[e_{ij}(0)^2 e_{ik}(0)^2].
\]
For jointly Gaussian equicorrelated errors, Isserlis' theorem gives $\mathbb{E}[e_{ij}(0)^2 e_{ik}(0)^2] = \mathrm{Var}(e_{ij}(0))\,\mathrm{Var}(e_{ik}(0)) + 2\,\mathrm{Cov}(e_{ij}(0), e_{ik}(0))^2 = (1 + 2\rho_\varepsilon^2)\sigma_Y^4$. Multiplying by $\binom{J}{2} = J(J - 1)/2$ yields $\mathrm{Var}(c_i^*) = 2J(J - 1)(1 + 2\rho_\varepsilon^2)v_p^2\sigma_Y^4$. Under local alternatives with mean $\mathbb{E}[c_i^*] = J(J - 1)v_p^2\sigma_\tau^2$, dividing $\sqrt{N}\,\mathbb{E}[c_i^*]$ by $\sqrt{\mathrm{Var}(c_i^*)}$ cancels $v_p\sqrt{J(J - 1)}$ and yields the local non-centrality parameter of $T$ and $T_{\mathrm{IF}}$:
\[
  \frac{\sqrt{N}\,J(J - 1)v_p^2\sigma_\tau^2}{\sqrt{2J(J - 1)(1 + 2\rho_\varepsilon^2)}\,v_p\,\sigma_Y^2}
  = \frac{\sqrt{N J(J - 1)}\,v_p\,\sigma_\tau^2}{\sqrt{2(1 + 2\rho_\varepsilon^2)}\,\sigma_Y^2},
\]
scaling roughly linearly in $J$ versus $\sqrt{N}$ and attenuated by at most $\sqrt{3}$ as $\rho_\varepsilon \to 1$.

\paragraph{General unequal-$J_i$ influence function.} View $\hat{\sigma}_\tau^2$ as a smooth function of the four sample averages $(\bar{Y}_1, \bar{Y}_0, \bar{D}, \bar{P})$ and $\bar{c}(\bar{Y}_1, \bar{Y}_0, \bar{D}) = N^{-1}\sum_{i \in \mathcal{S}} c_i(\bar{Y}_1, \bar{Y}_0, \bar{D})$. Parameterize each observation's score by $(\theta_1, \theta_0, \theta_D)$:
\[
  u_{ij}(\theta_1, \theta_0, \theta_D) = (D_{ij} - \theta_D)\big(Y_{ij} - D_{ij}\theta_1 - (1 - D_{ij})\theta_0\big).
\]
Using $D_{ij}(D_{ij} - \theta_D) = D_{ij}(1 - \theta_D)$ and $(1 - D_{ij})(D_{ij} - \theta_D) = -\theta_D(1 - D_{ij})$, the exact partial derivatives at any $(\theta_1, \theta_0, \theta_D)$ are $\partial u_{ij}/\partial \theta_1 = -(1 - \theta_D)D_{ij}$, $\partial u_{ij}/\partial \theta_0 = \theta_D(1 - D_{ij})$, and $\partial u_{ij}/\partial \theta_D = -(Y_{ij} - D_{ij}\theta_1 - (1 - D_{ij})\theta_0)$. By symmetry of $c_i = \sum_{j \neq k} u_{ij} u_{ik}$, the product rule gives $\partial c_i/\partial\theta = 2\sum_{j \neq k}(\partial u_{ij}/\partial\theta)u_{ik}$ for each $\theta \in \{\theta_1, \theta_0, \theta_D\}$. Meanwhile, differentiating $\kappa(\theta_D, \theta_P) = \theta_P\,\theta_D^2(1 - \theta_D)^2$ yields $\partial\kappa/\partial\theta_P = \theta_D^2(1 - \theta_D)^2$ and $\partial\kappa/\partial\theta_D = 2\theta_P\theta_D(1 - \theta_D)(1 - 2\theta_D)$.

Let $\mu_J = \mathbb{E}[J_i]$, $\mu_P = \mathbb{E}[P_i]$, and $\kappa = \mu_P v_p^2$, and define the \emph{population-centered} respondent sums $N_{1i} = \sum_{j=1}^{J_i} D_{ij}$, $S_{1i}^* = \sum_{j=1}^{J_i} D_{ij} e_{ij}(1)$, and $S_{0i}^* = \sum_{j=1}^{J_i}(1 - D_{ij})e_{ij}(0)$. Linearizing the four sample averages around $(\mu_1, \mu_0, p, \mu_P)$ gives
\begin{align*}
  \bar{Y}_1 - \mu_1 & = \frac{\sum_{i \in \mathcal{S}} S_{1i}^*}{\sum_{i \in \mathcal{S}} N_{1i}} = \frac{1}{N}\sum_{i \in \mathcal{S}} \frac{S_{1i}^*}{\mu_J p} + O_p(N^{-1}),             \\
  \bar{Y}_0 - \mu_0 & = \frac{\sum_{i \in \mathcal{S}} S_{0i}^*}{\sum_{i \in \mathcal{S}}(J_i - N_{1i})} = \frac{1}{N}\sum_{i \in \mathcal{S}} \frac{S_{0i}^*}{\mu_J(1 - p)} + O_p(N^{-1}), \\
  \bar{D} - p       & = \frac{\sum_{i \in \mathcal{S}}(N_{1i} - J_i p)}{\sum_{i \in \mathcal{S}} J_i} = \frac{1}{N}\sum_{i \in \mathcal{S}} \frac{N_{1i} - J_i p}{\mu_J} + O_p(N^{-1}),     \\
  \bar{P} - \mu_P   & = \frac{1}{N}\sum_{i \in \mathcal{S}}(P_i - \mu_P).
\end{align*}
Applying a first-order Taylor expansion of $\bar{c}(\bar{Y}_1, \bar{Y}_0, \bar{D})/\hat{\kappa}(\bar{D}, \bar{P})$ around $(\mu_1, \mu_0, p, \mu_P)$ via the quotient rule $\mathrm{d}(\bar{c}/\kappa) = \kappa^{-1}(\mathrm{d}\bar{c} - \sigma_\tau^2\,\mathrm{d}\kappa)$ yields the asymptotically linear representation $\sqrt{N}(\hat{\sigma}_\tau^2 - \sigma_\tau^2) = N^{-1/2}\sum_{i \in \mathcal{S}} \psi_i + o_p(1)$, where
\[
  \psi_i = \frac{c_i^* - \sigma_\tau^2 P_i v_p^2}{\kappa}
  + \frac{G_1}{\kappa}\cdot\frac{S_{1i}^*}{\mu_J p}
  + \frac{G_0}{\kappa}\cdot\frac{S_{0i}^*}{\mu_J(1 - p)}
  + \frac{G_D}{\kappa}\cdot\frac{N_{1i} - J_i p}{\mu_J},
\]
with $\mathbb{E}[\psi_i] = 0$ and population gradient limits $G_1 = -2(1 - p)\mathbb{E}[\sum_{j \neq k} D_{ij}u_{ik}^*]$, $G_0 = 2p\,\mathbb{E}[\sum_{j \neq k}(1 - D_{ij})u_{ik}^*]$, and $G_D = -2\,\mathbb{E}[\sum_{j \neq k} e_{ij}(D_{ij})u_{ik}^*] - 2\sigma_\tau^2\mu_P v_p(1 - 2p)$. Under the $(4 + \eta)$-th moment and non-degenerate variance conditions in Assumption~(A4), the Lyapunov CLT gives $\sqrt{N}(\hat{\sigma}_\tau^2 - \sigma_\tau^2) \xrightarrow{d} \mathcal{N}(0, \mathrm{Var}(\psi_i))$ at $q = 0$.

To obtain a feasible variance estimator, substitute the $\sqrt{N}$-consistent sample estimates $(\bar{Y}_1, \bar{Y}_0, \bar{D}, \bar{J}, \hat{\kappa})$ and plug-in gradients
\begin{align*}
  \hat{G}_1 & = -2(1 - \bar{D})N^{-1}\sum_{i,\, j \neq k} D_{ij} u_{ik},
  \qquad
  \hat{G}_0 = 2\bar{D}N^{-1}\sum_{i,\, j \neq k}(1 - D_{ij})u_{ik},                                                              \\
  \hat{G}_D & = -2N^{-1}\sum_{i,\, j \neq k}\hat{e}_{ij} u_{ik} - 2\hat{\sigma}_\tau^2\bar{P}\bar{D}(1 - \bar{D})(1 - 2\bar{D}),
\end{align*}
replacing $(c_i^*, S_{1i}^*, S_{0i}^*, N_{1i} - J_i p)$ by $(c_i, S_{1i}, S_{0i}, N_{1i} - J_i\bar{D})$ with $S_{1i} = \sum_{j=1}^{J_i} D_{ij}\hat{e}_{ij}$ and $S_{0i} = \sum_{j=1}^{J_i}(1 - D_{ij})\hat{e}_{ij}$:
\begin{equation}\label{eq:s_psi_full}
  \hat{\psi}_i = \frac{c_i - \hat{\sigma}_\tau^2 P_i \bar{D}^2(1 - \bar{D})^2}{\hat{\kappa}}
  + \frac{\hat{G}_1}{\hat{\kappa}}\cdot\frac{S_{1i}}{\bar{J}\bar{D}}
  + \frac{\hat{G}_0}{\hat{\kappa}}\cdot\frac{S_{0i}}{\bar{J}(1 - \bar{D})}
  + \frac{\hat{G}_D}{\hat{\kappa}}\cdot\frac{N_{1i} - J_i\bar{D}}{\bar{J}}.
\end{equation}
Although $\sum_{i \in \mathcal{S}} S_{1i} = \sum_{i \in \mathcal{S}} S_{0i} = \sum_{i \in \mathcal{S}}(N_{1i} - J_i\bar{D}) = 0$ identically by the OLS normal equations (ensuring $N^{-1}\sum_{i \in \mathcal{S}}\hat{\psi}_i = 0$ identically), the respondent-level errors $S_{1i} - S_{1i}^*$, $S_{0i} - S_{0i}^*$, and $c_i - c_i^*$ are uniformly $O_p(N^{-1/2})$ in $L^2$, so $s_{\hat{\psi}}^2 \xrightarrow{p} \mathrm{Var}(\psi_i)$. Setting $\mathrm{SE}_{\mathrm{IF}} = s_{\hat{\psi}}/\sqrt{N}$ gives $(\hat{\sigma}_\tau^2 - \sigma_\tau^2)/\mathrm{SE}_{\mathrm{IF}} \xrightarrow{d} \mathcal{N}(0, 1)$ at $q = 0$ even when $\bar{\tau}_i$ correlates with $J_i$.

\paragraph{Balanced-$J$ projection efficiency.} When $J_i \equiv J$, $P_i = J(J - 1)$ is deterministic (so the $\bar{P}$ term is constant) and the population limits of $\hat{G}_1$ and $\hat{G}_0$ vanish identically: by independence of $D_{ij}$ and $D_{ik}$ ($j \neq k$), $\mathbb{E}[D_{ij}u_{ik}^* \mid \mathcal{S}] = p v_p(\tau_{ik} - \tau)$, whose population average over all $(i, k)$ is zero because $n_{\mathcal{U}}^{-1}\sum_{i,k}(\tau_{ik} - \tau) = 0$ (and symmetrically for $(1 - D_{ij})u_{ik}^*$). Writing $\kappa_p = J(J - 1)v_p^2$ and $\gamma_D = G_D/\kappa_p$, the population influence function therefore simplifies to
\[
  \psi_i = \frac{c_i^*}{\kappa_p} - \sigma_\tau^2 + \gamma_D(\bar{D}_i - p),
\]
where $\bar{D}_i = J^{-1}\sum_{j=1}^J D_{ij}$ satisfies $\mathrm{Var}_{\mathbf{D}}(\bar{D}_i - p) = v_p/J$. Crucially, the plug-in term $\gamma_D(\bar{D}_i - p)$ is \emph{negatively} correlated with $c_i^*/\kappa_p$: for any round $j$, direct two-point evaluation over $D_{ij} \in \{0, 1\}$ verifies the exact identity
\[
  \mathbb{E}_{\mathbf{D}}\big[(D_{ij} - p)u_{ij}^*\big]
  = v_p\Big[\big(p\,e_{ij}(1) + (1 - p)\,e_{ij}(0)\big) + (1 - 2p)(\tau_{ij} - \tau)\Big].
\]
Multiplying by $2\,\mathbb{E}_{\mathbf{D}}[u_{ik}^*] = 2 v_p(\tau_{ik} - \tau)$, summing over all $j \neq k$ (since every term with $r \notin \{j, k\}$ has $\mathbb{E}_{\mathbf{D}}[D_{ir} - p] = 0$), and dividing by $J\kappa_p$ reproduces the exact respondent-level projection identity
\[
  \mathrm{Cov}_{\mathbf{D}}\!\left(\frac{c_i^*}{\kappa_p},\, \bar{D}_i - p\right) = -\gamma_{D,i}\,\frac{v_p}{J},
\]
where $\gamma_{D,i}$ is respondent~$i$'s contribution to $\gamma_D = M^{-1}\sum_{i=1}^M \gamma_{D,i}$. Because $\mathbb{E}_{\mathbf{D}}[\bar{D}_i - p] = 0$ for every respondent~$i$, averaging over $i \in \mathcal{U}$ yields $\mathrm{Cov}(c_i^*/\kappa_p, \bar{D}_i - p) = -\gamma_D v_p/J$, and therefore
\[
  \mathrm{Var}(\psi_i)
  = \mathrm{Var}\!\left(\frac{c_i^*}{\kappa_p}\right) + 2\gamma_D\!\left(-\gamma_D\frac{v_p}{J}\right) + \gamma_D^2\frac{v_p}{J}
  = \mathrm{Var}\!\left(\frac{c_i^*}{\kappa_p}\right) - \gamma_D^2\frac{v_p}{J}
  \le \mathrm{Var}\!\left(\frac{c_i^*}{\kappa_p}\right).
\]
Under balanced $J$, naive $s_c/(\sqrt{N}\hat{\kappa})$ is thus always asymptotically conservative, while $\mathrm{SE}_{\mathrm{IF}}$ captures this exact projection efficiency gain. Under unequal $J_i$, random $P_i$ and non-zero $(\hat{G}_1, \hat{G}_0)$ break this Pythagorean inequality, so $\mathrm{SE}_{\mathrm{IF}}$ is required for valid coverage. \hfill$\square$

\subsection{Forced-Choice Conjoints (\texorpdfstring{$K \ge 2$}{K >= 2}): Mechanical Bias and Cross-Task Cancellation}

Consider a $K$-profile forced-choice conjoint ($K \ge 2$, $T_i$ independent tasks per respondent, $n_T = \sum_{i \in \mathcal{S}} T_i$) with zero-sum outcomes $\sum_{a=1}^K Y_{i,t,a} = 1$ and independent $D_{i,t,a} \sim \mathrm{Bernoulli}(p)$.

\paragraph{Mechanical within-task bias.} Fix two distinct profiles $a \neq b$ in the \emph{same} task $t$, drop $(i, t)$ subscripts for readability, and assume constant AMCE $\tau$ ($\sigma_\tau^2 = 0$). Write $m_a = K^{-1} + \tau(D_a - p)$ for profile~$a$'s marginal conditional mean, so the oracle profile score is $u_a^* = (D_a - p)(Y_a - m_a)$. Expanding the residual product gives
\[
  (Y_a - m_a)(Y_b - m_b) = Y_a Y_b - Y_a m_b - Y_b m_a + m_a m_b.
\]
Assume symmetric additive-probability conditional means $\mathbb{E}[Y_a \mid D_a, D_b] = m_a - \frac{\tau}{K - 1}(D_b - p)$ alongside either mutual exclusivity ($Y_a Y_b = 0$) in binary forced choice or linear zero-sum displacement in continuous allocation. For symmetric paired designs ($K = 2$), every binary forced-choice model satisfies this additive-probability condition identically; for $K \ge 3$, it rules out pairwise treatment interactions in choice probabilities.
\begin{itemize}
  \item \emph{Binary forced choice ($Y_a Y_b \equiv 0$).} Multiplying $(-Y_a m_b - Y_b m_a + m_a m_b)$ by $(D_a - p)(D_b - p)$ and taking expectations first conditional on $(D_a, D_b)$ and then over independent $(D_a, D_b)$, every term that remains linear in $(D_a - p)$ or $(D_b - p)$ vanishes because $\mathbb{E}[D_a - p] = \mathbb{E}[D_b - p] = 0$. In particular, the cross-profile shift $-\frac{\tau}{K - 1}(D_b - p)$ inside $\mathbb{E}[Y_a \mid D_a, D_b]$ carries no $(D_a - p)$ factor and drops out identically. Collecting the surviving $(D_a - p)^2(D_b - p)^2$ terms from $-Y_a m_b$ ($-\tau^2$), $-Y_b m_a$ ($-\tau^2$), and $+m_a m_b$ ($+\tau^2$) yields $(-\tau^2 - \tau^2 + \tau^2)\,\mathbb{E}[(D_a - p)^2]\,\mathbb{E}[(D_b - p)^2] = -v_p^2\tau^2$.
  \item \emph{Continuous linear zero-sum allocation.} Suppose $Y_a = K^{-1} + \tau(D_a - p) - \frac{\tau}{K - 1}\sum_{c \neq a}(D_c - p) + \varepsilon_a$ with zero-sum disturbances $(\varepsilon_1, \dots, \varepsilon_K) \perp \mathbf{D}$ ($\sum_{a=1}^K \varepsilon_a = 0$). Then $Y_a - m_a = -\frac{\tau}{K - 1}(D_b - p) - \frac{\tau}{K - 1}\sum_{c \notin \{a,b\}}(D_c - p) + \varepsilon_a$ (and symmetrically for $Y_b - m_b$). Multiplying $(D_a - p)(Y_a - m_a)$ by $(D_b - p)(Y_b - m_b)$ and taking expectations over mutually independent $(D_1, \dots, D_K)$ and $\boldsymbol{\varepsilon} \perp \mathbf{D}$ kills every term linear in $(D_a - p)$ or $(D_b - p)$ (including $\mathbb{E}[(D_a - p)(D_b - p)\varepsilon_a\varepsilon_b] = 0$), leaving only the cross-displacement product $(-\frac{\tau}{K - 1})^2 (D_a - p)^2(D_b - p)^2$, whose expectation is $+\frac{v_p^2}{(K - 1)^2}\tau^2$.
\end{itemize}
Collecting both cases (the exact hypotheses verified in \texttt{Extensions.lean} as \texttt{prop6a\_fc\_binary\_naive\_bias} and \texttt{prop6a\_fc\_continuous\_naive\_bias}),
\begin{equation}\label{eq:s_fc_bias}
  \mathbb{E}[u_{i,t,a}^* u_{i,t,b}^*] =
  \begin{cases}
    -v_p^2\,\tau^2                    & \text{(binary: all symmetric } K = 2\text{, or additive-probability } K \ge 3\text{)}, \\[4pt]
    +\dfrac{v_p^2}{(K - 1)^2}\,\tau^2 & \text{(continuous linear zero-sum allocation)}.
  \end{cases}
\end{equation}
In a balanced design with $N T$ tasks, there are $N T K(K - 1)$ ordered within-task pairs $(a \neq b)$, while the profile-level denominator is $S_{DD}^2 \approx (N T K v_p)^2$; dividing $N T K(K - 1)\,\mathbb{E}[u_{i,t,a}^* u_{i,t,b}^*]$ by $(N T K v_p)^2$ gives the exact naive profile-level bias in $C$: $-(K - 1)\tau^2/(K N T)$ (binary) or $+\tau^2/((K - 1)K N T)$ (continuous). Under general nonlinear binary choice models with $K \ge 3$, pairwise treatment interactions in $\mathbb{E}[Y_{i,t,a} \mid D_{i,t,a}, D_{i,t,b}]$ add an extra term that can reverse the downward sign: for example, under a symmetric $K = 3$, $p = 1/2$ rule that selects a unique treated profile with probability $1$ ($\mathbb{P}(Y_1 = 1 \mid 1,0,0) = 1$) and otherwise chooses uniformly among all three profiles with probability $1/3$ ($\mathbb{P}(Y_1 = 1 \mid 1,1,0) = \mathbb{P}(Y_1 = 1 \mid 0,1,1) = \mathbb{P}(Y_1 = 1 \mid 0,0,0) = \mathbb{P}(Y_1 = 1 \mid 1,1,1) = 1/3$), averaging over the four equally likely $(D_2, D_3)$ states gives $\mathbb{E}[Y_1 \mid D_1 = 1] = \frac{1}{4}(1 + \frac{1}{3} + \frac{1}{3} + \frac{1}{3}) = \frac{1}{2}$ and $\mathbb{E}[Y_1 \mid D_1 = 0] = \frac{1}{4}(0 + 0 + \frac{1}{3} + \frac{1}{3}) = \frac{1}{6}$, so $\tau = 1/3$, yet direct enumeration over all eight treatment triples gives $\mathbb{E}[u_{i,t,1}^* u_{i,t,2}^*] = +1/144$ rather than $-v_p^2\tau^2 = -1/144$.

\paragraph{Cross-task restoration.} Let $\mathbf{W}_{i,t,a}$ denote the profile design row (independently randomized across both profiles within a task and tasks within a respondent), $\mathbf{Q} = \mathbb{E}[\mathbf{W}_{i,t,a}\mathbf{W}_{i,t,a}^\top]$, and $\mathbf{H} = (\mathbf{W}^\top\mathbf{W})^{-1}$. Aggregating scores within each task as $\mathbf{U}_{i,t} = \sum_{a=1}^K \mathbf{u}_{i,t,a}$ and forming the cross-task gap
\begin{equation}\label{eq:s_cross}
  \mathbf{C}_{\mathrm{cross}} = \hat{\mathbf{V}}_{\mathrm{CR0}} - \hat{\mathbf{V}}_{\mathrm{task}} = \mathbf{H}\!\left(\sum_{i \in \mathcal{S}}\sum_{t \neq t'} \mathbf{U}_{i,t}\mathbf{U}_{i,t'}^\top\right)\!\mathbf{H}
\end{equation}
drops every within-task pair identically. Crucially, unlike \eqref{eq:s_fc_bias}, cross-task aggregation requires no additive-probability or linear-choice assumption: in the scalar two-arm case, each profile's single-profile expectation $\mathbb{E}[u_{i,t,a}^* \mid \mathcal{S}] = v_p(\tau_{i,t,a} - \tau)$ depends only on marginal $D_{i,t,a} \sim \mathrm{Bernoulli}(p)$, so summing over $a = 1, \dots, K$ gives $\mathbb{E}[U_{i,t}^* \mid \mathcal{S}] = K v_p(\bar{\tau}_{i,t} - \tau)$ with $\bar{\tau}_{i,t} = K^{-1}\sum_{a=1}^K \tau_{i,t,a}$ (and $\mathbb{E}[\mathbf{U}_{i,t}^* \mid \mathcal{S}] = K\mathbf{Q}\bar{\boldsymbol{\tau}}_{i,t}$ in the multi-attribute vector case, with task-average AMCE deviation vector $\bar{\boldsymbol{\tau}}_{i,t} = K^{-1}\sum_{a=1}^K \boldsymbol{\tau}_{i,t,a}$) for arbitrary nonlinear within-task choice rules. Because tasks $t \neq t'$ are randomized independently, $\mathbb{E}[U_{i,t}^* U_{i,t'}^* \mid \mathcal{S}] = K^2 v_p^2(\bar{\tau}_{i,t} - \tau)(\bar{\tau}_{i,t'} - \tau)$. Dividing by the profile-level denominator $S_{DD}^2 \approx (K n_T v_p)^2$ cancels $K^2$ identically, reducing the problem verbatim to Proposition~1 over $T_i$ tasks with sharpening denominator $T_i - 1$ for every $K \ge 2$ (verified in \texttt{Extensions.lean}, \texttt{prop6b\_fc\_cross\_task\_K2\_cancel\_and\_nonneg}). \hfill$\square$

\subsection{Multi-Attribute Conjoints and Profile Restrictions}

Let $\mathbf{W}_{ij} = (1, \mathbf{X}_{ij}^\top)^\top$ encode $L$ independently randomized categorical attributes with marginal probabilities $\pi_{\ell,r} > 0$ (reference level $r = 0$, non-reference probability vector $\boldsymbol{\pi}_\ell = (\pi_{\ell,1}, \dots, \pi_{\ell,L_\ell - 1})^\top$, $\pi_{\ell,0} = 1 - \mathbf{1}^\top\boldsymbol{\pi}_\ell > 0$), population Gram matrix $\mathbf{Q} = \mathbb{E}[\mathbf{W}_{ij}\mathbf{W}_{ij}^\top]$, sample bread $\mathbf{H} = (\mathbf{W}^\top\mathbf{W})^{-1}$, population OLS residuals $\tilde{e}_{ij} = Y_{ij} - \mathbf{W}_{ij}^\top\boldsymbol{\beta}$, and matrix gap $\mathbf{C} = \widehat{\mathbf{V}}_{\mathrm{CR0}} - \widehat{\mathbf{V}}_{\mathrm{HC0}}$.

\paragraph{Unrestricted designs.} Because attributes are mutually independent, $\mathrm{Var}(\mathbf{X}_{ij}) = \mathrm{diag}(\boldsymbol{\Sigma}_1, \dots, \boldsymbol{\Sigma}_L)$ is block-diagonal, where each attribute's non-reference dummy vector $\mathbf{X}_{ij}^{(\ell)}$ has multinomial covariance $\boldsymbol{\Sigma}_\ell = \mathrm{diag}(\boldsymbol{\pi}_\ell) - \boldsymbol{\pi}_\ell\boldsymbol{\pi}_\ell^\top$. Applying the Sherman--Morrison formula to this rank-one update---noting that $\boldsymbol{\pi}_\ell^\top\mathrm{diag}(\boldsymbol{\pi}_\ell)^{-1}\boldsymbol{\pi}_\ell = \mathbf{1}^\top\boldsymbol{\pi}_\ell = 1 - \pi_{\ell,0}$, so the Sherman--Morrison denominator is $1 - (1 - \pi_{\ell,0}) = \pi_{\ell,0}$---yields
\[
  \boldsymbol{\Sigma}_\ell^{-1} = \mathrm{diag}(\boldsymbol{\pi}_\ell)^{-1} + \pi_{\ell,0}^{-1}\mathbf{1}\mathbf{1}^\top.
\]
By the partitioned inverse of $\mathbf{Q}$ with intercept~$1$, the $(\ell, r)$-slope row satisfies $\mathbf{e}_{\ell r}^\top \mathbf{Q}^{-1}\mathbf{W}_{ij} = \mathbf{e}_r^\top\boldsymbol{\Sigma}_\ell^{-1}(\mathbf{X}_{ij}^{(\ell)} - \boldsymbol{\pi}_\ell)$. Using $\mathbf{1}^\top\mathbf{X}_{ij}^{(\ell)} = 1 - \mathbf{1}(A_{ij}^{(\ell)} = 0)$ and $\mathbf{1}^\top\boldsymbol{\pi}_\ell = 1 - \pi_{\ell,0}$, the two constant terms ($-1$ and $+1$) cancel:
\[
  \mathbf{e}_{\ell r}^\top \mathbf{Q}^{-1}\mathbf{W}_{ij}
  = \frac{\mathbf{1}(A_{ij}^{(\ell)} = r) - \pi_{\ell,r}}{\pi_{\ell,r}} + \frac{(1 - \mathbf{1}(A_{ij}^{(\ell)} = 0)) - (1 - \pi_{\ell,0})}{\pi_{\ell,0}}
  = \frac{\mathbf{1}(A_{ij}^{(\ell)} = r)}{\pi_{\ell,r}} - \frac{\mathbf{1}(A_{ij}^{(\ell)} = 0)}{\pi_{\ell,0}}.
\]
This contrast weight has mean zero ($\pi_{\ell,r}/\pi_{\ell,r} - \pi_{\ell,0}/\pi_{\ell,0} = 0$) and depends only on attribute~$\ell$. Taking expectations over $\mathbf{A}_{ij}$ therefore annihilates the intercept and every other attribute $\ell' \neq \ell$ inside $\mathbf{W}_{ij}^\top\boldsymbol{\beta}$, while isolating $\mathbb{E}[Y_{ij} \mid A_{ij}^{(\ell)} = r] - \mathbb{E}[Y_{ij} \mid A_{ij}^{(\ell)} = 0] - \beta_{\ell r} = \tau_{\ell r, ij} - \tau_{\ell r}$. Thus $\mathbb{E}_{\mathbf{A}_{ij}}[(\mathbf{e}_{\ell r}^\top \mathbf{Q}^{-1}\mathbf{W}_{ij})\tilde{e}_{ij}] = \tau_{\ell r, ij} - \tau_{\ell r}$. Writing transformed scores $\tilde{\mathbf{u}}_{ij} = \mathbf{H}\mathbf{u}_{ij}$ (so $n_S\tilde{\mathbf{u}}_{ij} \approx \mathbf{Q}^{-1}\mathbf{W}_{ij}\tilde{e}_{ij}$), cross-round independence ($j \neq k$) gives $\mathbb{E}[n_S^2 \tilde{u}_{ij,\ell r}^* \tilde{u}_{ik,\ell' r'}^* \mid \mathcal{S}] = (\tau_{\ell r, ij} - \tau_{\ell r})(\tau_{\ell' r', ik} - \tau_{\ell' r'})$, and summing over all $P_S$ ordered pairs yields
\begin{equation}\label{eq:s_multi}
  \frac{n_S^2}{P_S}\,\mathbf{C}_{[-0]} \xrightarrow{p} \boldsymbol{\Sigma}_\tau,
  \qquad
  (\boldsymbol{\Sigma}_\tau)_{\ell r, \ell' r'} = \frac{1}{P_M}\sum_{i=1}^M\sum_{j \neq k}(\tau_{\ell r, ij} - \tau_{\ell r})(\tau_{\ell' r', ik} - \tau_{\ell' r'}).
\end{equation}
Diagonal entries consistently estimate per-contrast heterogeneity $\sigma_{\tau,k}^2$; off-diagonal entries consistently estimate cross-attribute effect covariances (used in Section~\ref{sec:audit_supp} to test scale versus taste heterogeneity). Coordinate-wise Cauchy--Schwarz on $\tilde{\mathbf{u}}_{ij} = \mathbf{H}\mathbf{u}_{ij}$ preserves Proposition~\ref{prop:s_c3} for every contrast.

\paragraph{Randomization restrictions.} Two remedies restore \eqref{eq:s_multi}:
\begin{enumerate}
  \item \emph{Non-uniform full-support probabilities ($\pi(\mathbf{A}_{ij}) > 0$):} Profile-level IPW WLS with weights $w_{ij}^{\mathrm{IPW}} = \pi^*(\mathbf{A}_{ij})/\pi(\mathbf{A}_{ij})$ converts weighted expectations under $\pi$ into unweighted expectations under the target product distribution $\pi^*$ ($\mathbb{E}_\pi[w_{ij}^{\mathrm{IPW}} g(\mathbf{A}_{ij})] = \mathbb{E}_{\pi^*}[g(\mathbf{A}_{ij})]$), restoring block-diagonality of $\mathbf{Q}^*$ and the exact contrast-weight derivation above.
  \item \emph{Strictly prohibited combinations ($\pi(\mathbf{a}) = 0$):} Suppose profile strata $S_{ij}$ are randomized independently across rounds $j \neq k$, and conditional on $S_{ij} = s$ in each common-support stratum $s \in \mathcal{R}_0$ (occurring with probability $p_s = \mathbb{P}(S_{ij} = s) > 0$ and sample size $n_s \approx n_S p_s$), attribute randomization satisfies full-support independence (or IPW-restored independence). Fitting OLS separately within each stratum $s$ gives stratum bread $\mathbf{H}_s$ satisfying $n_S\mathbf{H}_s = (n_S/n_s)(n_s\mathbf{H}_s) \xrightarrow{p} p_s^{-1}\mathbf{Q}_s^{-1}$ and transformed scores $\tilde{\mathbf{u}}_{ij}^{(s)} = \mathbf{H}_s\mathbf{u}_{ij}^{(s)}$. Combining round scores via $\tilde{u}_{ij,k}^{\mathrm{strat}} = \sum_{s \in \mathcal{R}_0}\omega_s \mathbf{1}(S_{ij} = s)\tilde{u}_{ij,k}^{(s)}$ gives
        \[
          \mathbb{E}\big[n_S\tilde{u}_{ij,k}^{\mathrm{strat},*} \mid \mathcal{S}\big]
          = \sum_{s \in \mathcal{R}_0} \omega_s\,\mathbb{P}(S_{ij} = s)\cdot p_s^{-1}\big(\tau_{k,ij}^{(s)} - \tau_k^{(s)}\big)
          = \sum_{s \in \mathcal{R}_0} \omega_s\big(\tau_{k,ij}^{(s)} - \tau_k^{(s)}\big),
        \]
        cancelling $p_s$ against $p_s^{-1}$ identically and identifying the stratum-averaged AMCE covariance across all within-respondent round pairs $(j \neq k)$ without restricting to same-stratum pairs. \hfill$\square$
\end{enumerate}

\subsection{Round Effects, Fatigue, Covariates, and Respondent Fixed Effects}

\paragraph{Round effects and fatigue.} Additive baseline round shifts $\lambda_j$ enter both $Y_{ij}(1)$ and $Y_{ij}(0)$ identically and therefore cancel from $\tau_{ij} = Y_{ij}(1) - Y_{ij}(0)$ and $\sigma_\tau^2$; adding round fixed effects preserves $\hat{\sigma}_{\tau,\mathrm{RFE}}^2 \xrightarrow{p} \sigma_\tau^2$ while lowering baseline residual variance. Under round-varying treatment effects $\tau_{ij} = \bar{\tau}_i + \delta_j + \eta_{ij}$ ($\sum_j \delta_j = 0$, $\sum_i \eta_{ij} = \sum_j \eta_{ij} = 0$), expanding $(\tau_{ij} - \bar{\tau}_i)^2 = (\delta_j + \eta_{ij})^2$ and averaging across $i \in \mathcal{U}$ kills the cross-term $2\sum_j \delta_j (M^{-1}\sum_i \eta_{ij}) = 0$, giving $\bar{s}_{\tau,\mathrm{within}}^2 = J^{-1}\sum_j \delta_j^2 + (MJ)^{-1}\sum_{i,j}\eta_{ij}^2$ and therefore
\[
  \sigma_\tau^2 = V_{\bar{\tau}} - \frac{1}{J(J - 1)}\sum_{j=1}^J \delta_j^2 - \frac{1}{MJ(J - 1)}\sum_{i=1}^M\sum_{j=1}^J \eta_{ij}^2,
\]
which is biased downward by common round drift $\delta_j$. Centering residuals at round-specific arm means ($\hat{e}_{ij}^{\mathrm{RT}} = Y_{ij} - [D_{ij}\bar{Y}_{1j} + (1 - D_{ij})\bar{Y}_{0j}]$) replaces $\tau_{ij} - \tau$ in \eqref{eq:s_oracle_u} by $\tau_{ij} - \bar{\tau}_{\cdot j} = (\bar{\tau}_i - \tau) + \eta_{ij}$, absorbing $\delta_j$ and eliminating $-[J(J - 1)]^{-1}\sum_j \delta_j^2$ identically.

\paragraph{Pre-treatment covariates.} Additive pre-treatment covariates $\mathbf{Z}_{ij}^\top\boldsymbol{\gamma}$ satisfy $\mathbb{E}[(D_{ij} - p)\mathbf{Z}_{ij}^\top\boldsymbol{\gamma} \mid \mathcal{S}] = 0$ by randomization independence, leaving $\mathbb{E}[u_{ij}^* \mid \mathcal{S}] = v_p(\tau_{ij} - \tau)$ and $\sigma_\tau^2$ unchanged while reducing residual variance. \citet{Lin2013}-interacted respondent covariates $\tilde{\mathbf{Z}}_i$ absorb $\tilde{\mathbf{Z}}_i^\top\boldsymbol{\theta}$ from the slope, replacing $\tau_{ij} - \tau$ by $(\tau_{ij} - \tau) - \tilde{\mathbf{Z}}_i^\top\boldsymbol{\theta}$, so $(n_S^2/P_S)C_{\mathrm{Lin}}$ identifies residual cross-round covariance $\sigma_{\tau \mid Z}^2$.

\paragraph{Respondent fixed effects.} Within-respondent demeaning drops all-treated and all-control respondents with probability $\pi_0(J, p) = p^J + (1 - p)^J > 0$ ($0.50$ at $J = 2, p = 0.5$). Let $K_i = \sum_{j=1}^J D_{ij}$, $d_{ij} = D_{ij} - \bar{D}_i$, $A_i = \sum_{j=1}^J d_{ij}^2 = K_i(1 - K_i/J)^2 + (J - K_i)(K_i/J)^2 = K_i(J - K_i)/J$, $\tilde{\tau}_i = \bar{\tau}_i - \tau$, $\tilde{e}_{ij}(0) = Y_{ij}(0) - \bar{Y}_i(0)$, and $s_{e,i}^2 = (J - 1)^{-1}\sum_{j=1}^J \tilde{e}_{ij}(0)^2$ with population mean $\bar{s}_e^2 = M^{-1}\sum_{i=1}^M s_{e,i}^2$. Under constant within-respondent effects ($\tau_{ij} = \bar{\tau}_i$), the within-demeaned outcome minus $\tau d_{ij}$ is $\tilde{e}_{ij}(0) + \tilde{\tau}_i d_{ij}$, giving oracle FE score
\[
  u_{ij}^{\mathrm{FE},*} = d_{ij}\tilde{e}_{ij}(0) + \tilde{\tau}_i d_{ij}^2,
  \qquad
  \sum_{j=1}^J u_{ij}^{\mathrm{FE},*} = \sum_{j=1}^J d_{ij}\tilde{e}_{ij}(0) + A_i\tilde{\tau}_i.
\]
Conditional on $K_i$, all $\binom{J}{K_i}$ placements of the $K_i$ treated rounds are equally likely (permutation symmetry). Therefore $\mathbb{E}[d_{ij} \mid K_i] = 0$, $\mathbb{E}[d_{ij}^2 \mid K_i] = A_i/J$, and---since $\sum_{k=1}^J d_{ik} = 0$---for every $j \neq k$, $\mathbb{E}[d_{ij}d_{ik} \mid K_i] = -A_i/[J(J - 1)]$. Both cross-terms between $\tilde{e}_{ij}(0)$ and $\tilde{\tau}_i$ vanish conditional on $K_i$: $\mathbb{E}[A_i\sum_j d_{ij}\tilde{e}_{ij}(0) \mid K_i] = 0$ because $\mathbb{E}[d_{ij} \mid K_i] = 0$, and $\mathbb{E}[\sum_j d_{ij}^3\tilde{e}_{ij}(0) \mid K_i] = \mathbb{E}[d_{i1}^3 \mid K_i]\sum_j \tilde{e}_{ij}(0) = 0$ because $\sum_j \tilde{e}_{ij}(0) = 0$. For the squared baseline terms, using $\sum_{j \neq k}\tilde{e}_{ij}(0)\tilde{e}_{ik}(0) = -\sum_j \tilde{e}_{ij}(0)^2 = -(J - 1)s_{e,i}^2$ gives
\[
  \mathbb{E}\!\left[\Big(\sum_{j=1}^J d_{ij}\tilde{e}_{ij}(0)\Big)^2 \,\Big|\, K_i\right]
  = \frac{A_i}{J}(J - 1)s_{e,i}^2 + \frac{A_i}{J(J - 1)}(J - 1)s_{e,i}^2
  = A_i\,s_{e,i}^2,
\]
whereas $\mathbb{E}[\sum_{j=1}^J d_{ij}^2\tilde{e}_{ij}(0)^2 \mid K_i] = \frac{A_i}{J}\sum_{j=1}^J \tilde{e}_{ij}(0)^2 = \frac{J - 1}{J}A_i\,s_{e,i}^2$. Averaging over $K_i \sim \mathrm{Binomial}(J, p)$ yields
\[
  \mathbb{E}\!\left[\Big(\sum_{j=1}^J u_{ij}^{\mathrm{FE},*}\Big)^2\right] = \mathbb{E}[A_i]\,s_{e,i}^2 + \mathbb{E}[A_i^2]\,\tilde{\tau}_i^2,
  \qquad
  \mathbb{E}\!\left[\sum_{j=1}^J (u_{ij}^{\mathrm{FE},*})^2\right] = \frac{J - 1}{J}\mathbb{E}[A_i]\,s_{e,i}^2 + \mathbb{E}\!\left[\sum_{j=1}^J d_{ij}^4\right]\tilde{\tau}_i^2.
\]
Dividing by the FE variance denominator $(\sum_{i \in \mathcal{S}} A_i)^2 \approx (N\,\mathbb{E}[A_i])^2$ with $\mathbb{E}[A_i] = (J - 1)v_p$ shows that unadjusted $N C_{\mathrm{FE}}$ carries positive incidental-parameter bias $[1 - (J - 1)/J]\bar{s}_e^2/\mathbb{E}[A_i] = [J(J - 1)v_p]^{-1}\bar{s}_e^2$ even when $\tilde{\tau}_i \equiv 0$. Scaling $\hat{V}_{\mathrm{HC0}}^{\mathrm{FE}}$ by $J/(J - 1)$ cancels $\bar{s}_e^2$ identically, leaving coefficient $\mathbb{E}[A_i^2 - \frac{J}{J - 1}\sum_{j=1}^J d_{ij}^4]/(\mathbb{E}[A_i])^2$ on $V_{\bar{\tau}}$. Substituting the exact $\mathrm{Binomial}(J, p)$ moment identity $\mathbb{E}[A_i^2 - \frac{J}{J - 1}\sum_{j=1}^J d_{ij}^4] = \frac{(J - 2)v_p}{J}[1 + (J - 3)(J + 2)v_p]$ (verified in \texttt{Extensions.lean}, \texttt{prop8cd\_exact\_binomial\_fe\_moments}) and dividing by $(\mathbb{E}[A_i])^2 = (J - 1)^2 v_p^2$ yields
\begin{equation}\label{eq:s_fe_adj}
  N\left(\hat{V}_{\mathrm{CR0}}^{\mathrm{FE}} - \frac{J}{J - 1}\hat{V}_{\mathrm{HC0}}^{\mathrm{FE}}\right) \xrightarrow{p} \phi_{\mathrm{FE}}(J, p)\,V_{\bar{\tau}},
  \qquad
  \phi_{\mathrm{FE}}(J, p) = \frac{(J - 2)\big(1 + (J - 3)(J + 2)v_p\big)}{J(J - 1)^2 v_p}.
\end{equation}
At $J = 2$, $\phi_{\mathrm{FE}}(2, p) = 0$ (non-identification: every retained respondent has $d_{i1} = -d_{i2} = \pm 1/2$ and $\tilde{Y}_{i1} = -\tilde{Y}_{i2}$, so $u_{i1}^{\mathrm{FE}} = u_{i2}^{\mathrm{FE}}$ and $\hat{V}_{\mathrm{CR0}}^{\mathrm{FE}} - 2\hat{V}_{\mathrm{HC0}}^{\mathrm{FE}} \equiv 0$ deterministically); at $J = 4, p = 0.5$, $\phi_{\mathrm{FE}}(4, 0.5) = 5/9 \approx \pv[lean]{0.556}{phi_fe_J4_p05_dec}$. Moreover, when effects vary across rounds ($\bar{s}_{\tau,\mathrm{within}}^2 > 0$), $C_{\mathrm{FE}}^{\mathrm{adj}}$ acquires an additional bias whose sign depends on both $p$ and the within-respondent covariance between baseline errors $\tilde{e}_{ij}(0)$ and round-varying effects $\tau_{ij} - \bar{\tau}_i$: for example, at $J = 3$ with $\bar{\tau}_i \equiv \tau$, exact evaluation over all $2^3$ draws gives scaled limit $\frac{1 - 3p}{12 v_p}\,\bar{s}_{\tau,\mathrm{within}}^2 + \frac{1 - 2p}{4 v_p}\,\bar{s}_{e\tau}$, where $\bar{s}_{e\tau} = (3M)^{-1}\sum_{i,j}\tilde{e}_{ij}(0)(\tau_{ij} - \bar{\tau}_i)$. This limit is strictly positive for $p < 1/3$ when $\bar{s}_{e\tau} = 0$ (verified in \texttt{Extensions.lean}, \texttt{prop8\_rem7\_stau\_J3\_polynomial}), but can flip sign when baseline shocks negatively co-vary with round-varying effects (e.g., at $p = 0.1$ with $(\tau_{i1},\tau_{i2},\tau_{i3}) = (1, -1, 0)$, it equals $+35/81$ under $\tilde{e}_{ij}(0) \equiv 0$ versus $-85/81$ under $\tilde{e}_{ij}(0) = -(\tau_{ij} - \bar{\tau}_i)$). Because pooled OLS (with additive covariates or stratum FEs) avoids both boundary dropout and this sign-indeterminate distortion, it is preferred for heterogeneity auditing.\hfill$\square$

\subsection{Small-Sample CR2 Correction and Survey Weights}

\paragraph{Exact scalar CR2.} In two-arm pooled OLS, assume no single respondent comprises an entire treatment arm ($K_i < N_1$ and $J_i - K_i < N_0$ for all $i \in \mathcal{S}$). Respondent~$i$'s score weight vector $\mathbf{w}_i$ has entries $w_{ij} = (D_{ij} - \bar{D})/S_{DD}$ equal to $+1/N_1$ on treated rounds ($D_{ij} = 1$) and $-1/N_0$ on control rounds ($D_{ij} = 0$). Ordering respondent~$i$'s $K_i$ treated rounds before their $J_i - K_i$ control rounds makes the respondent block of the hat matrix $\mathbf{H}_{ii} = \mathbf{W}_i(\mathbf{W}^\top\mathbf{W})^{-1}\mathbf{W}_i^\top$ block-diagonal, so $\mathbf{I}_{J_i} - \mathbf{H}_{ii} = \mathrm{diag}(\mathbf{B}_{i1}, \mathbf{B}_{i0})$ with $\mathbf{B}_{i1} = \mathbf{I}_{K_i} - N_1^{-1}\mathbf{1}_{K_i}\mathbf{1}_{K_i}^\top$ and $\mathbf{B}_{i0} = \mathbf{I}_{J_i - K_i} - N_0^{-1}\mathbf{1}_{J_i - K_i}\mathbf{1}_{J_i - K_i}^\top$. Each block $\mathbf{B}_{id}$ has eigenvalues $1$ (multiplicity $k - 1$) and $1 - k/N_d > 0$ (on $\mathrm{span}\{\mathbf{1}_k\}$), so $\mathbf{I}_{J_i} - \mathbf{H}_{ii}$ is symmetric positive definite and its unique symmetric inverse square root $(\mathbf{I}_{J_i} - \mathbf{H}_{ii})^{-1/2}$ exists. The symmetric CR2 estimator replaces $\hat{\mathbf{e}}_i$ by $(\mathbf{I}_{J_i} - \mathbf{H}_{ii})^{-1/2}\hat{\mathbf{e}}_i$, so respondent~$i$'s CR2 score sum is $\mathbf{w}_i^\top(\mathbf{I}_{J_i} - \mathbf{H}_{ii})^{-1/2}\hat{\mathbf{e}}_i = [(\mathbf{I}_{J_i} - \mathbf{H}_{ii})^{-1/2}\mathbf{w}_i]^\top\hat{\mathbf{e}}_i$. Because $\mathbf{1}_k$ is an eigenvector of $\mathbf{B}_{id}$ with eigenvalue $1 - k/N_d$ ($\mathbf{B}_{id}\mathbf{1}_k = \mathbf{1}_k - (k/N_d)\mathbf{1}_k$) and $\mathbf{w}_i$ is constant on each block, $\mathbf{B}_{id}^{-1/2}\mathbf{1}_k = (1 - k/N_d)^{-1/2}\mathbf{1}_k$, reducing CR2 without matrix square roots to
\begin{equation}\label{eq:s_cr2}
  \hat{V}_{\mathrm{CR2}} = \sum_{i \in \mathcal{S}}\left(\frac{1}{\sqrt{1 - K_i/N_1}}\sum_{j:\, D_{ij}=1} \frac{u_{ij}}{S_{DD}} + \frac{1}{\sqrt{1 - (J_i - K_i)/N_0}}\sum_{j:\, D_{ij}=0} \frac{u_{ij}}{S_{DD}}\right)^2.
\end{equation}
Since $(1 - K_i/N_1)^{-1/2} = 1 + O(N^{-1})$ and $(1 - h_{ij})^{-1} = 1 + O(N^{-1})$ under bounded $J_i$, both $\hat{V}_{\mathrm{CR2}} - \hat{V}_{\mathrm{CR0}}$ and $\hat{V}_{\mathrm{HC2}} - \hat{V}_{\mathrm{HC0}}$ are $O_p(N^{-2})$; setting $C_{\mathrm{CR2}} = \hat{V}_{\mathrm{CR2}} - \hat{V}_{\mathrm{HC2}}$ therefore preserves all Proposition~1 limits ($C_{\mathrm{CR2}} = C + O_p(N^{-2})$) while eliminating the leading $O(N^{-2})$ leverage attenuation under equicorrelated constant effects.

\paragraph{Survey weights.} Consider a balanced-$J$ design under independent Poisson sampling across respondents with known inclusion probabilities $\pi_i \in [\underline{\pi}, 1]$ ($R_i \sim \mathrm{Bernoulli}(\pi_i)$ independent across~$i$) and Horvitz--Thompson weights $w_i = 1/\pi_i$. Naive WLS enters $w_i$ linearly in each score $u_{ij}^w = w_i u_{ij}^{\mathrm{raw}}$ and therefore squares it in $c_i^w = w_i^2 c_i^{\mathrm{raw}}$. Taking expectations over $R_i$ yields $\mathbb{E}[\sum_{i=1}^M R_i c_i^w] = \sum_{i=1}^M \pi_i w_i^2\,\mathbb{E}[c_i^{\mathrm{raw}}] = \sum_{i=1}^M w_i\,\mathbb{E}[c_i^{\mathrm{raw}}]$, distorting $\sigma_\tau^2$ whenever weights correlate with heterogeneity. Linear H\'ajek weighting $\hat{\sigma}_{\tau,w}^2 = (\sum_{i \in \mathcal{S}} w_i c_i^{\mathrm{raw}})/[(\sum_{i \in \mathcal{S}} w_i)J(J - 1)\bar{D}_w^2(1 - \bar{D}_w)^2]$ cancels $\pi_i w_i = 1$ in the numerator and denominator and consistently estimates $\sigma_\tau^2$. For variance estimation of the weighted difference in means $\hat{\tau}_w = \bar{Y}_{1,w} - \bar{Y}_{0,w}$, linearizing around $\sum_{i \in \mathcal{S}} w_i \approx M$ gives two asymptotically uncorrelated variance components: conditional on $\mathcal{S}$, the Neyman design variance of $\hat{\tau}_w - \tau_{\mathrm{SATE},w}$ scales with $(M J)^{-2}\sum_{i \in \mathcal{S}} w_i^2 J[p^{-1}S_{1,i}^2 + (1 - p)^{-1}S_{0,i}^2 - V_{\mathrm{total},i}]$ (whose expectation over $R_i$ carries $\mathbb{E}[R_i]w_i^2 = \pi_i w_i^2$), while the Poisson sampling variance of $\tau_{\mathrm{SATE},w} - \tau_{\mathrm{PATE}} \approx (M J)^{-1}\sum_{i=1}^M R_i w_i J(\bar{\tau}_i - \tau)$ carries $\mathrm{Var}(R_i)w_i^2 J^2(\bar{\tau}_i - \tau)^2 = \pi_i(1 - \pi_i)w_i^2 J^2(\bar{\tau}_i - \tau)^2$. Applying the same ANOVA cancellation as Proposition~1(2) to each respondent~$i$ combines the $\tau$-terms into $\pi_i(1 - \pi_i)w_i^2 J(J - 1)\sigma_{\tau,i}^2 - \pi_i^2 w_i^2 J V_{\mathrm{total},i}$. Matching these two factors against $\mathbb{E}[R_i(1 - \pi_i)c_i^w] \propto \pi_i(1 - \pi_i)w_i^2$ and $\mathbb{E}[R_i\pi_i c_i^w] \propto \pi_i^2 w_i^2$ (with $(S_{DD}^w)^2 \approx (M J v_p)^2$) shows that $\hat{V}_w(\boldsymbol{\pi}) = \hat{V}_{\mathrm{HC2},w} + (S_{DD}^w)^{-2}\sum_{i \in \mathcal{S}}(1 - \pi_i)c_i^w$ and $\hat{V}_{\mathrm{sharp},w}(\boldsymbol{\pi}) = \hat{V}_w(\boldsymbol{\pi}) - (J - 1)^{-1}\max((S_{DD}^w)^{-2}\sum_{i \in \mathcal{S}} \pi_i c_i^w, 0)$ remain asymptotically conservative for $\mathrm{Var}(\hat{\tau}_w)$. \hfill$\square$

\subsection{First-Order Carryover and Lag-Dependent Persistence Diagnostic}

Consider first-order carryover $Y_{ij}(\mathbf{D}_i) = \alpha_i + \varepsilon_{ij} + \tau_i D_{ij} + \gamma_i D_{i,j-1} + \delta_i D_{ij}D_{i,j-1}$ with either $D_{i,0} \equiv 0$ or stationary $D_{i,0} \sim \mathrm{Bernoulli}(p)$, and round shocks $\varepsilon_{ij}$ independent of $\mathbf{D}_i$ with $\mathbb{E}[\varepsilon_{ij} \mid \alpha_i, \tau_i, \gamma_i, \delta_i] = 0$. Writing $D_{i,j-1} = p + (D_{i,j-1} - p)$ shows that under stationary initialization the population arm means are $\mu_0 = \bar{\alpha} + p\bar{\gamma}$ and $\mu_1 = \mu_0 + \bar{\tau} + p\bar{\delta}$. Defining centered stationary baseline and effective-slope deviations $\tilde{a}_i = (\alpha_i + p\gamma_i) - (\bar{\alpha} + p\bar{\gamma})$ and $\tilde{t}_i = (\tau_i + p\delta_i) - (\bar{\tau} + p\bar{\delta})$, the centered residual is $e_{ij} = (\tilde{a}_i + \varepsilon_{ij}) + D_{ij}\tilde{t}_i + (\gamma_i + \delta_i D_{ij})(D_{i,j-1} - p)$. Multiplying by $(D_{ij} - p)$ and using $D_{ij}(D_{ij} - p) = D_{ij}(1 - p)$ gives the exact oracle score
\[
  u_{ij}^* = (D_{ij} - p)(\tilde{a}_i + \varepsilon_{ij}) + D_{ij}(1 - p)\tilde{t}_i
  + \big[(D_{ij} - p)\gamma_i + D_{ij}(1 - p)\delta_i\big](D_{i,j-1} - p).
\]
\begin{enumerate}
  \item \emph{Invariance to pure additive lagged carryover ($\delta_i \equiv 0$).} When $\delta_i \equiv 0$, $\tilde{t}_i = \tau_i - \bar{\tau}$ and the lagged term reduces to $(D_{ij} - p)\gamma_i(D_{i,j-1} - p)$. For any $j > k$, $D_{ij}$ is independent of $(D_{i,j-1},\allowbreak D_{ik},\allowbreak D_{i,k-1})$ and the shocks. Conditioning on $(D_{i,j-1},\allowbreak D_{ik},\allowbreak D_{i,k-1})$ therefore kills both terms multiplying $(D_{ij} - p)$ because $\mathbb{E}[D_{ij} - p] = 0$, leaving $\mathbb{E}_{\mathbf{D}}[u_{ij}^* \mid D_{i,j-1},\allowbreak D_{ik},\allowbreak D_{i,k-1}] = v_p(\tau_i - \bar{\tau})$ (free of $D_{ik}$ and $D_{i,k-1}$). By the law of iterated expectations, $\mathbb{E}_{\mathbf{D}}[u_{ij}^* u_{ik}^*] = v_p(\tau_i - \bar{\tau})\,\mathbb{E}_{\mathbf{D}}[u_{ik}^*] = v_p^2(\tau_i - \bar{\tau})^2$ for every $j > k$ (and by symmetry all $j \neq k$): arbitrary heterogeneous additive lagged carryover introduces zero asymptotic bias in $C$ or $\hat{\sigma}_\tau^2$.
  \item \emph{Interactive carryover ($\delta_i \not\equiv 0$) and lag-persistence test $T_{\mathrm{carry}}$.} Under stationary initialization, holding respondent~$i$'s parameters and round shocks $\boldsymbol{\varepsilon}_i$ fixed and conditioning $u_{ij}^*$ on $(D_{i,j-1}, D_{i,j-2})$ removes both $(D_{ij} - p)$ terms and leaves $\mathbb{E}_{\mathbf{D}}[u_{ij}^* \mid D_{i,j-1}, D_{i,j-2}] = v_p[\tilde{t}_i + \delta_i(D_{i,j-1} - p)]$, with unconditional design mean $\mathbb{E}_{\mathbf{D}}[u_{ij}^*] = v_p\tilde{t}_i$. For non-adjacent pairs ($|j - k| \ge 2$), the treatment pairs $(D_{ij}, D_{i,j-1})$ and $(D_{ik}, D_{i,k-1})$ are mutually independent, so $\mathbb{E}_{\mathbf{D}}[u_{ij}^* u_{ik}^*] = v_p^2\tilde{t}_i^2$ (zero adjacent covariance bias). For adjacent pairs ($k = j - 1$), because $u_{i,j-1}^*$ is determined by $(D_{i,j-1}, D_{i,j-2})$ given $\boldsymbol{\varepsilon}_i$, the law of iterated expectations over $\mathbf{D}_i$ yields
        \[
          \mathbb{E}_{\mathbf{D}}[u_{i,j-1}^* u_{ij}^*]
          = v_p\tilde{t}_i\,\mathbb{E}_{\mathbf{D}}[u_{i,j-1}^*] + v_p\delta_i\,\mathbb{E}_{\mathbf{D}}\big[u_{i,j-1}^*(D_{i,j-1} - p)\big].
        \]
        The first term is $v_p^2\tilde{t}_i^2$. In the second term, multiplying $u_{i,j-1}^*$ by $(D_{i,j-1} - p)$ kills the lagged $(D_{i,j-2} - p)$ term (which has mean zero and is independent of $D_{i,j-1}$), while $\mathbb{E}[(D_{i,j-1} - p)^2] = v_p$ and $\mathbb{E}[D_{i,j-1}(1 - p)(D_{i,j-1} - p)] = p(1 - p)^2 = v_p(1 - p)$ give $\mathbb{E}_{\mathbf{D}}[u_{i,j-1}^*(D_{i,j-1} - p)] = v_p[\tilde{a}_i + \varepsilon_{i,j-1} + (1 - p)\tilde{t}_i]$. Conditional on fixed round shocks, adjacent pairs therefore carry exact excess covariance
        \[
          \frac{\mathrm{Cov}_{\mathbf{D}}(u_{i,j-1}^*, u_{ij}^*)}{v_p^2}
          = \delta_i\big[\tilde{a}_i + \varepsilon_{i,j-1} + (1 - p)\tilde{t}_i\big].
        \]
        Averaging over respondents and conditionally mean-zero round shocks ($\mathbb{E}[\varepsilon_{i,j-1} \mid \delta_i] = 0$, so $\mathbb{E}[\delta_i\varepsilon_{i,j-1}] = 0$) and noting that $2(J - 1)$ of the $J(J - 1)$ ordered pairs $(j \neq k)$ are adjacent (a share $2/J$) shifts $\hat{\sigma}_\tau^2$ by
        \[
          \frac{2}{J}\Big[\mathrm{Cov}(\alpha_i, \delta_i) + p\,\mathrm{Cov}(\gamma_i, \delta_i) + (1 - p)\,\mathrm{Cov}(\tau_i, \delta_i) + p(1 - p)\,\mathrm{Var}(\delta_i)\Big].
        \]
        Testing $C_{|j-k|=1} - C_{|j-k|\ge 2} = 0$ ($T_{\mathrm{carry}}$, requiring $J$ or $T \ge 4$ when dropping round~1) therefore detects first-order interactive carryover under stationary direct effects. As noted in Remark~\ref{rem:two_tier}, non-stationary respondent-by-round effects without carryover also produce larger adjacent than non-adjacent products, so $T_{\mathrm{carry}}$ formally tests lag-dependent treatment-effect persistence. Conversely, non-rejection of $T_{\mathrm{carry}}$ cannot exclude interactive carryover: the covariance and variance terms in the bracketed adjacent-pair shift can cancel, higher-order ($\ge 2$-round) interactive carryover also contaminates non-adjacent pairs and attenuates $C_{|j-k|=1} - C_{|j-k|\ge 2}$, and finite-sample power is limited at small $J$ or $T$. \hfill$\square$
\end{enumerate}

\paragraph{Formal Verification Archive.} All core finite-sample algebraic identities, exact expectations, variance bounds, and influence-function derivative identities are machine-checked in Lean~4 (replication materials \texttt{theory/lean/}). Asymptotic convergence, CLT, and delta-method remainder steps rely on standard analytical arguments.

\section{Simulation Validation and Stress Tests}\label{sec:sim_supp}

Table~\ref{tab:s1_sim} summarizes all eight simulation setups (\pv[sim]{4,198}{total_cells} cells $\times$ \pv[sim]{5,000}{reps_per_cell} replications $=$ \pv[sim]{20.99}{total_mc_reps_millions}~million simulated datasets), evaluated under $3\,\mathrm{MCSE}$ tolerances ($\ge \pv[sim]{0.9408}{tol_cov}$ for 95\% coverage and $\le \pv[sim]{0.0592}{tol_size}$ for $\alpha = 0.05$ null size). The \pv[sim]{3,120}{vg_cells}-cell main validation grid holds $\rho_\varepsilon = 0.5$ fixed and crosses $N \in \{200, 500, 1{,}000, 2{,}000\}$, $J \in \{2, 3, 5, 10, 20\}$, $p \in \{0.2, 0.5\}$, and six $q \in [0, 1]$ ($240$ base cells) with one constant-effect null ($\sigma_\tau = 0$; $240$ cells) plus four nonzero levels $\sigma_\tau \in \{0.1, 0.25, 0.5, 1.0\}$ across three heterogeneity shapes (normal, skewed, two-point; $2{,}880$ cells), totaling $240 + 2{,}880 = 3{,}120$ cells; baseline correlation $\rho_\varepsilon \in \{0.1, 0.5, 0.9\}$ is varied in the dedicated power-map (441 cells) and analytical edge-case (63 cells) suites. The few coverage misses for $\hat{V}(q)$ (\pv[sim]{8}{vg_c2_miss_n}/\pv[sim]{3,120}{vg_cells}) and $\hat{V}_{\mathrm{sharp}}(q)$ (\pv[sim]{19}{vg_c3_miss_n}/\pv[sim]{3,120}{vg_cells}) occur predominantly at $N = 200$ (\pv[sim]{6}{vg_c2_miss_n200_n}/\pv[sim]{8}{vg_c2_miss_n} and \pv[sim]{14}{vg_c3_miss_n200_n}/\pv[sim]{19}{vg_c3_miss_n}) or skewed $p = 0.2$ tails.

\paragraph{Zero-truncation under constant effects.} In constant-effect SATE cells ($\sigma_\tau = 0, q = 1$, 8 cells per $J$), truncating $C_{\mathrm{sharp}}$ at zero lowers mean 95\% coverage of $\hat{V}_{\mathrm{sharp}}(1)$ by at most $0.26$~pp at $J \in \{2, 3\}$ (\pv[sim]{0.9457}{vsharp_null_q1_J2_c3} and \pv[sim]{0.9463}{vsharp_null_q1_J3_c3} vs.\ \pv[sim]{0.9483}{vsharp_null_q1_J2_hc2} and \pv[sim]{0.9477}{vsharp_null_q1_J3_hc2} for $\hat{V}_{\mathrm{HC2}}$) and vanishes by $J \ge 5$ (\pv[sim]{0.9505}{vsharp_null_q1_J5_c3}, \pv[sim]{0.9500}{vsharp_null_q1_J10_c3}, and \pv[sim]{0.9490}{vsharp_null_q1_J20_c3} at $J = 5, 10, 20$). Untruncated $\hat{V}_{\mathrm{lin}}(1)$ tracks $\hat{V}_{\mathrm{HC2}}$ within $0.04$~pp across all $J$ (\pv[sim]{0.9479}{vsharp_null_q1_J2_lin}--\pv[sim]{0.9509}{vsharp_null_q1_J5_lin}).

\begin{figure}[!htbp]
  \centering
  \includegraphics[width=0.92\textwidth]{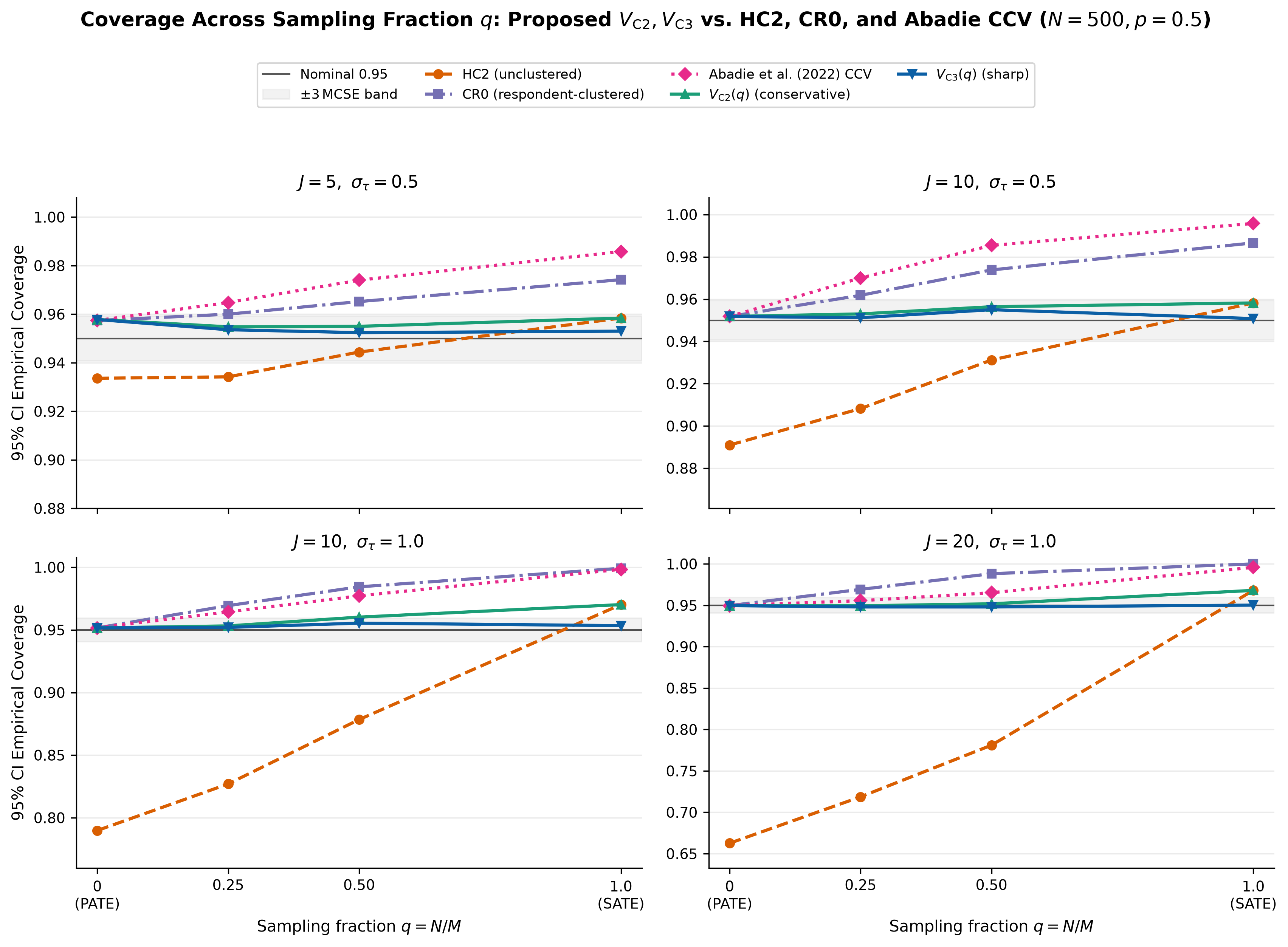}
  \caption{Empirical 95\% confidence interval coverage across target sampling share $q \in [0, 1]$}
  \label{fig:s1_cov}
\end{figure}

\begin{figure}[!htbp]
  \centering
  \includegraphics[width=0.92\textwidth]{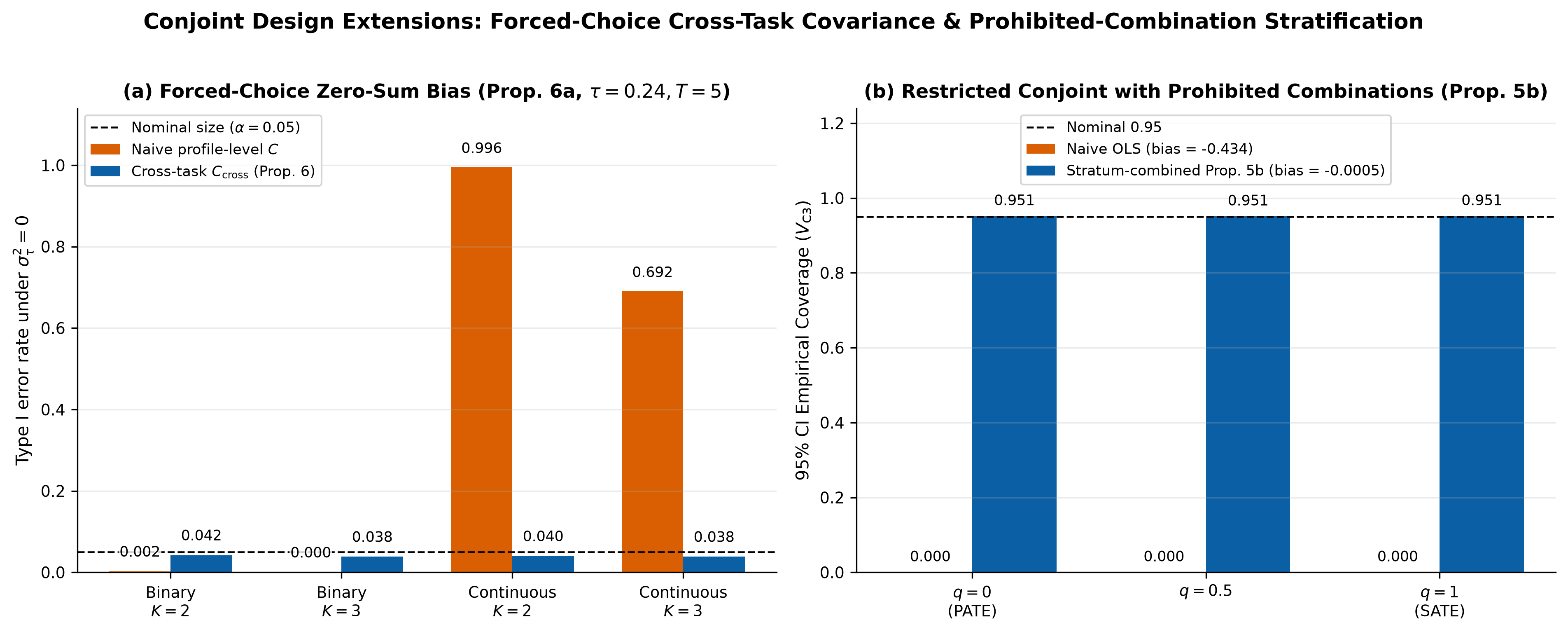}
  \caption{Conjoint simulation diagnostics: cross-task vs.\ naive profile-level clustering in forced-choice conjoints ($K \in \{2, 3\}$) and IPW/stratum-conditional adjustment under prohibited attribute combinations.}
  \label{fig:s2_conj}
\end{figure}

\begin{figure}[!htbp]
  \centering
  \includegraphics[width=0.92\textwidth]{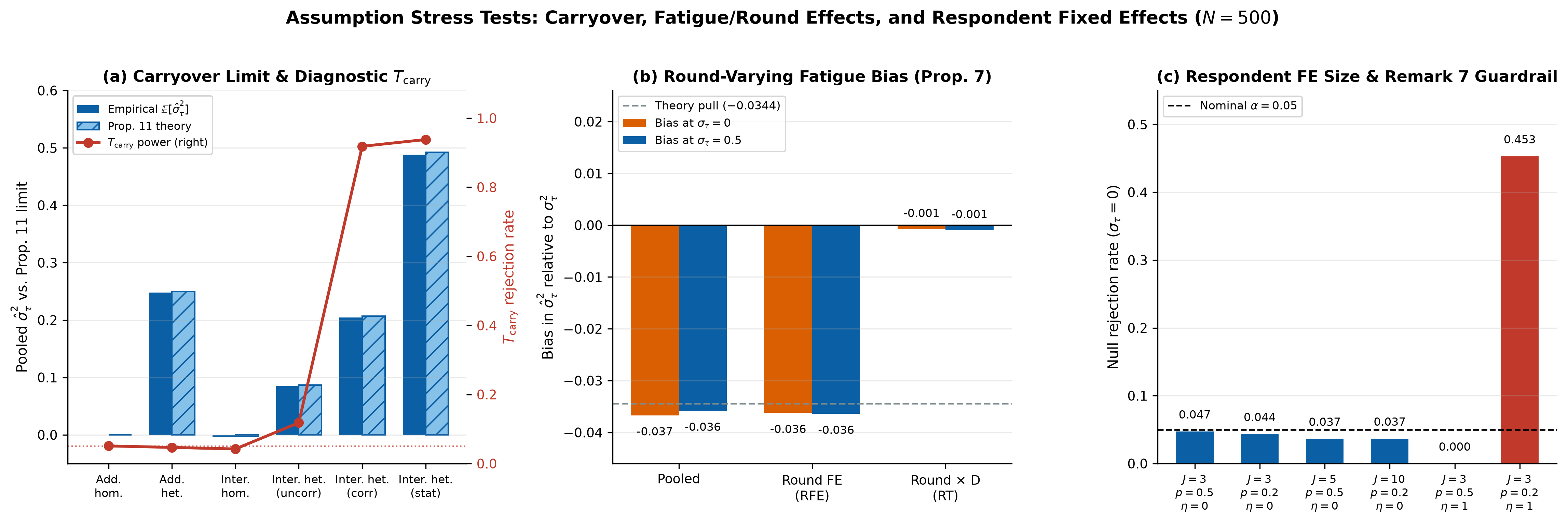}
  \caption{Stress-test diagnostics: first-order additive vs.\ interactive carryover ($T_{\mathrm{carry}}$), round-by-treatment fatigue adjustment, and respondent-FE attenuation $\phi_{\mathrm{FE}}(J, p)$.}
  \label{fig:s3_stress}
\end{figure}

\begin{figure}[!htbp]
  \centering
  \includegraphics[width=0.92\textwidth]{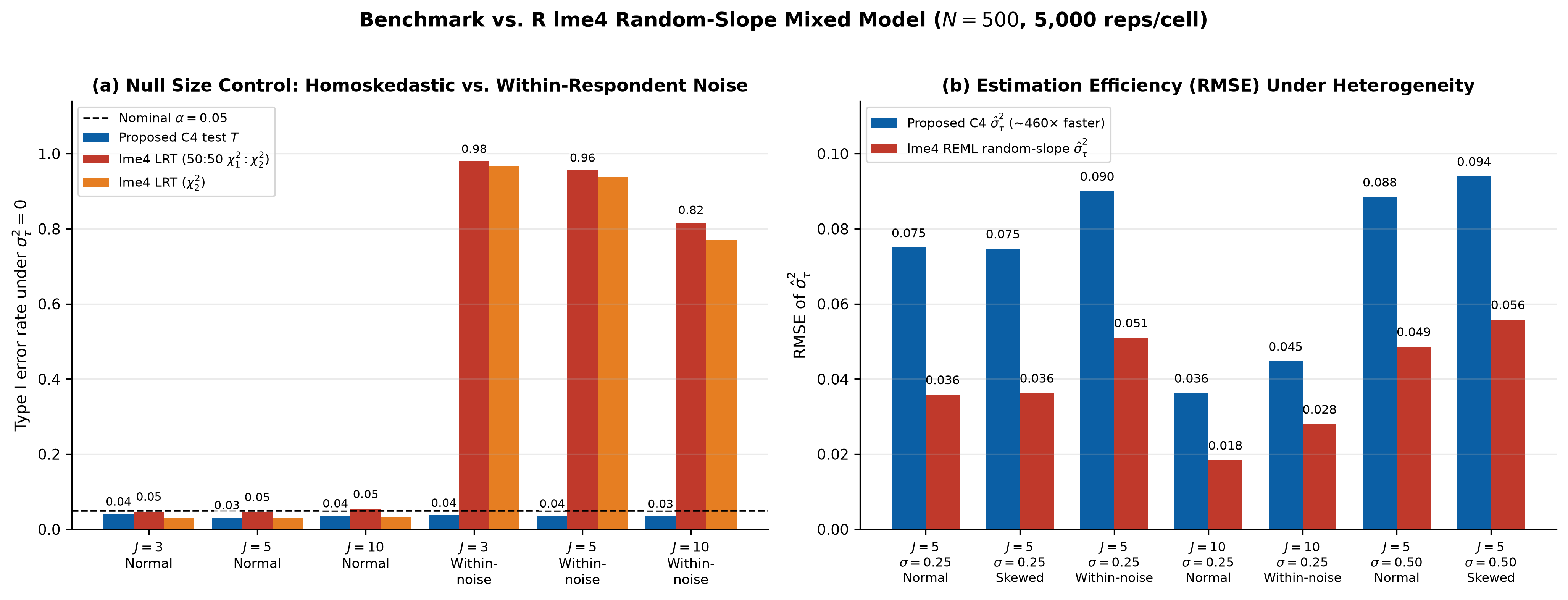}
  \caption{Comparison of the variance-gap estimator and test vs.\ R \texttt{lme4} REML/LRT}
  \label{fig:s4_lme4}
\end{figure}

\begin{figure}[!htbp]
  \centering
  \includegraphics[width=0.92\textwidth]{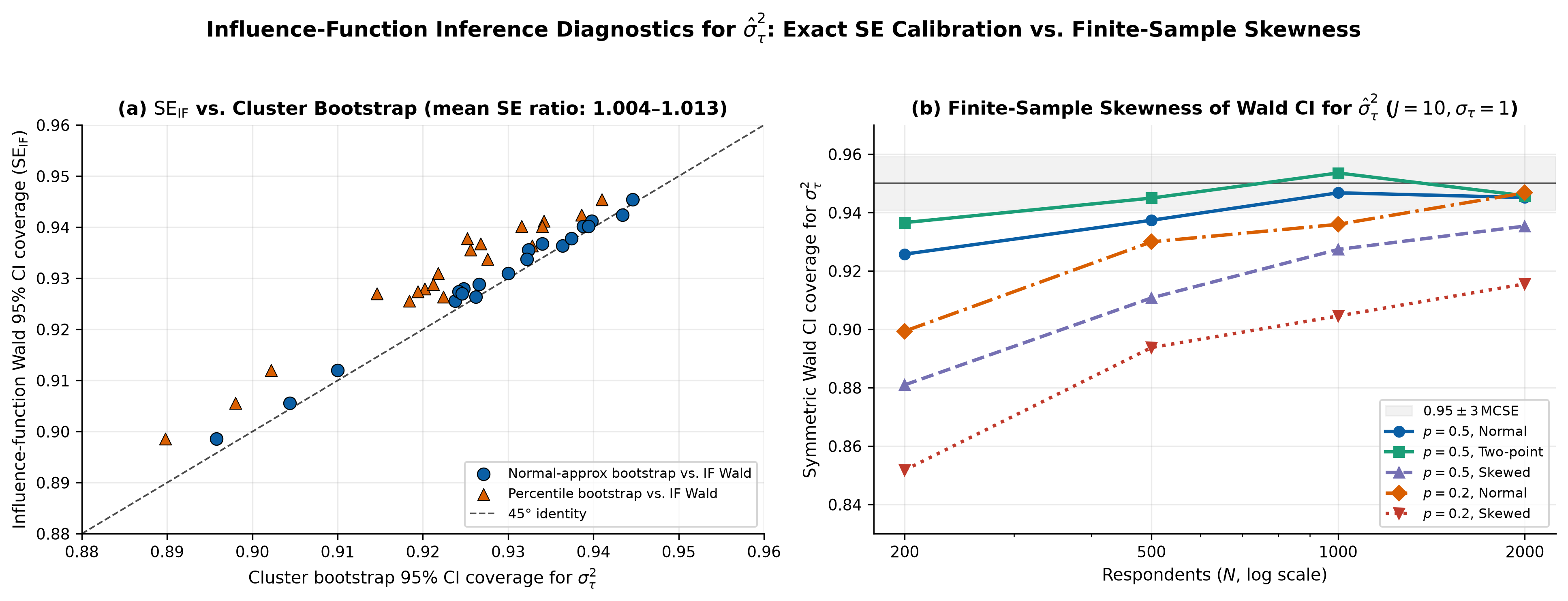}
  \caption{Small-$(N, J)$ Wald CI skewness diagnostics}
  \label{fig:s5_seif}
\end{figure}

\paragraph{Power map, Wald CIs, and mixed-effects benchmark.} Across the empirical studies we considered ($N$ IQR [\pv[corp]{699}{N_q25}, \pv[corp]{2,179}{N_q75}], $J$ IQR [\pv[corp]{6}{J_q25}, \pv[corp]{12}{J_q75}], $T$ IQR [\pv[corp]{3}{T_q25}, \pv[corp]{6}{T_q75}]), effective $(N, T)$ power at $\sigma_\tau = 0.25$ has IQR \pv[sim]{0.121}{emp_power.sig25.nt_iqr_low}--\pv[sim]{0.659}{emp_power.sig25.nt_iqr_high}. At $\sigma_\tau = 0.10$, even $N = 3{,}000, J = 20$ reaches only \pv[sim]{0.429}{pm_N3000_J20_rho05_sig10}; at $N = 1{,}000, J = 10, \sigma_\tau = 0.25$, power declines from \pv[sim]{0.898}{pm_N1000_J10_rho01_sig25} ($\rho_\varepsilon = 0.1$) to \pv[sim]{0.622}{pm_N1000_J10_rho09_sig25} ($\rho_\varepsilon = 0.9$). Because $\hat{\sigma}_\tau^2$ is right-skewed in small panels, symmetric Wald CIs ($\hat{\sigma}_\tau^2 \pm 1.96\,\mathrm{SE}_{\mathrm{IF}}$) dip to \pv[sim]{0.8118}{vg_sig_if_min} overall (\pv[sim]{76.9}{wald_n1000_j5_pass_pct}\% pass, min \pv[sim]{0.9028}{wald_n1000_j5_min} at $N = 1{,}000, J = 5$; \pv[sim]{91.0}{wald_n2000_j10_pass_pct}\% pass, min \pv[sim]{0.9156}{wald_n2000_j10_min} at $N = 2{,}000, J = 10$). The R \texttt{lme4} REML benchmark (\pv[sim]{16}{blm_total_cells} cells) uses a unit-variance baseline with $\rho_\varepsilon = 0.5$ (residual SD $\approx 0.71$) and, in the heteroskedastic stress test, adds transient treated-arm noise (i.e., random, one-off variation in how a respondent answers a single task or round) $\eta_{ij} \sim \mathcal{N}(0, 0.8^2)$ under $\sigma_\tau^2 = 0$. Figures~\ref{fig:s1_cov}--\ref{fig:s5_seif} display key finite-sample diagnostics.

\begin{table}[!htbp]
  \centering
  \caption{Summary of All Eight Monte Carlo Simulation Suites ($5{,}000$ Replications per Cell)}
  \label{tab:s1_sim}
  \scriptsize
  \setlength{\tabcolsep}{4pt}
  \renewcommand{\arraystretch}{1.15}
  \begin{tabularx}{\textwidth}{>{\raggedright\arraybackslash}p{3.6cm} r >{\raggedright\arraybackslash}X}
    \toprule
    \textbf{Simulation Setup}               & \textbf{Cells} & \textbf{Verification Outcome}                                                                                                                                                                                                                                                                                             \\
    \midrule
    Main validation grid                    & 3,120          & $\hat{V}(q)$: 3,112/3,120 (99.74\%); $\hat{V}_{\mathrm{sharp}}(q)$: 3,101/3,120 (99.39\%); $\hat{V}_{\mathrm{lin}}(q)$: 3,109/3,120 (99.65\%); Null $T, T_{\mathrm{IF}}$: 240/240 (100\%); $\mathrm{SE}_{\mathrm{IF}}$ Wald CI: 1,852/3,120 (skewness caveat).                                                            \\
    Correlated $(\alpha_i, \tau_i)$ IF grid & 192            & $\hat{V}(q)$: 190/192; $\hat{V}_{\mathrm{sharp}}(q)$: 190/192; $\hat{V}_{\mathrm{lin}}(q)$: 190/192; confirms IF calibration when $\mathrm{Corr}(\alpha_i, \tau_i) \neq 0$.                                                                                                                                               \\
    Power map                               & 441            & $(N, J, \rho_\varepsilon, \sigma_\tau)$ surface ($N \in [100, 3000], J \in [2, 20]$); empirical corpus overlay in Main Fig.~1.                                                                                                                                                                                            \\
    Conjoint \& restricted grid             & 170            & Multi-attribute/restricted: $\hat{V}(q)$ 60/60, $\hat{V}_{\mathrm{sharp}}(q)$ 58/60; Cross-task FC ($K \in \{2,3\}$): $\hat{V}(q)$ 52/52, $\hat{V}_{\mathrm{sharp}}(q)$ 52/52, null 32/32.                                                                                                                                \\
    CCV/TSCB \& bootstrap                   & 68             & 48 CCV/TSCB cells (CCV half-split fallback 71.9\% at $J=3$, 44.3\% at $J=5$; TSCB 100\% undefined at $J\le 5$, 62.5\% at $J=10$); 20 bootstrap cells ($\mathrm{SE}_{\mathrm{IF}}/\mathrm{SE}_{\mathrm{boot}} \in [1.0039, 1.0128]$).                                                                                      \\
    R \texttt{lme4} benchmark               & 16             & 80,000 REML/LRT fits: Gaussian efficiency gain vs.\ 81.7\%--98.0\% false positives under transient arm noise (variance-gap test: 3.5\%--3.7\%).                                                                                                                                                                           \\
    Analytical edge-case verification       & 63             & $\hat{V}(q)$: 63/63; $\hat{V}_{\mathrm{sharp}}(q)$: 63/63; verifies analytical edge-case derivations.                                                                                                                                                                                                                     \\
    Design-departure stress tests           & 128            & Pass 126/128: small-$N$ CR2 (39/39), resp.-FE $\phi_{\mathrm{FE}}$ (36/36), within-noise (18/18), round fatigue (12/12), carryover (7/7), covariates (3/3), survey weights (1/1), unequal-$J_i$/attrition (10/12: 9/9 exogenous/MCAR pass; 2/3 treatment-induced attrition cells fail at $q \in \{0, 0.5\}$ as expected). \\
    \bottomrule
  \end{tabularx}
\end{table}

\clearpage
\section{33-Study Replication Corpus and Deterministic Screening Protocol}\label{sec:corpus_supp}

This section provides further detail on the screening protocol used to assemble the empirical studies re-analyzed in the main paper. I constructed an initial list of repeated-measures surveys published across \emph{APSR}, \emph{AJPS}, \emph{JOP}, \emph{JEPS}, and \emph{Political Analysis} (2018--2026) using Crossref and Dataverse archives. Studies were initially selected using strict keyword matching across article titles, abstract, and descriptions. Table \ref{tab:search_tracks} lists the search terms and strategies used to identify conjoint, non-conjoint and elite survey repeated-measures experiments. I then ran a full-index search via the Dataverse API searching across metadata, keywords, and file descriptions (which was particularly helpful in identifying additional \emph{JOP} candidate studies). In total, these steps yielded $\pv[corp]{327}{candidates_total}$ studies (after de-duplication). Table \ref{tab:candidate_breakdown_journal} reports the distribution of articles identified across journals and study type.

\begin{table}[htbp]
  \centering
  \begin{threeparttable}
    \caption{Search Tracks, Boolean Logic, and Keywords (2018--2026)}
    \label{tab:search_tracks}
    \footnotesize
    \setlength{\tabcolsep}{4.5pt}
    \renewcommand{\arraystretch}{1.2}
    \begin{tabularx}{\textwidth}{
      >{\raggedright\arraybackslash}p{3.4cm}
      >{\raggedright\arraybackslash}p{3.0cm}
      >{\raggedright\arraybackslash}X
      }
      \toprule
      \textbf{Track (Queue)} & \textbf{Boolean Logic}                                                                                                                                                                                                                                                                                                                       & \textbf{Exact Search Terms} \\
      \midrule
      \textbf{Track A:} Conjoint Survey Experiments \newline (\texttt{Queue3\_Conjoint}\tnote{a})
                             & Any term in title, abstract, or Dataverse metadata.
                             & ``conjoint'', ``paired profile'' / ``paired-profile'', ``AMCE'', ``average marginal component effect'', ``candidate choice experiment'', ``rating conjoint''.\tnote{b}                                                                                                                                                                                                     \\
      \addlinespace[4pt]
      \textbf{Track B:} Non-Conjoint Repeated-Measures \newline (\texttt{Queue2\_NonConjoint}\tnote{a})
                             & (\emph{Design term}) \texttt{AND} (\emph{Experimental term}).\tnote{c}
                             & \emph{Design terms:} ``repeated vignette'', ``vignette experiment'', ``factorial survey'', ``within-subject'', ``within-respondent'', ``repeated measures'' / ``repeated-measures'', ``multi-round'', ``multiple rounds'', ``multiple vignettes'', ``multiple scenarios'', ``survey game'', ``repeated task'', ``repeated choice''. \newline
      \emph{Experimental terms:} ``experiment'', ``randomized'' / ``randomised'', ``randomly assigned''.                                                                                                                                                                                                                                                                                                  \\
      \addlinespace[4pt]
      \textbf{Track C:} Finite-Population / Elite Supplement \newline (\texttt{Queue1\_Elite})
                             & (\emph{Track A} \texttt{OR} \emph{Track B}) \texttt{AND} (\emph{Elite / official term}).\tnote{d}
                             & \emph{Elite / official terms:} ``legislator'', ``politician'', ``elected official'', ``local official'', ``mayor'', ``councilor'' / ``councillor'', ``member of parliament'', ``bureaucrat'', ``civil servant'', ``public official'', ``elite'', ``judge'', ``party delegate'', ``diplomat'', ``municipal''.                                                               \\
      \bottomrule
    \end{tabularx}
    \begin{tablenotes}[flushleft]
      \footnotesize
      \item \textit{Notes:} Applied across five journals (\textit{APSR}, \textit{AJPS}, \textit{JOP}, \textit{PA}, and \textit{JEPS}, 2018--2026) over Crossref bibliographic metadata and official Harvard Dataverse journal replication collections, deduplicated on normalized article DOI ($N_{\text{pool}} = 327$).
      \item[a] Queue assignment is mutually exclusive and prioritized as Track C $\to$ \texttt{Queue1\_Elite} ($M_1 = 220$), Track B without Track A $\to$ \texttt{Queue2\_NonConjoint} ($M_2 = 32$), and remaining Track A candidates (including A+B overlap) $\to$ \texttt{Queue3\_Conjoint} ($M_3 = 75$).
      \item[b] The Stage 2 Harvard Dataverse full-index query used \texttt{conjoint OR AMCE OR "paired profile" OR "candidate choice"} to capture Dataverse keywords and file descriptions (including \textit{JOP}, which deposits no abstracts in Crossref).
      \item[c] In the Stage 2 Harvard Dataverse full-index expansion, ``vignette'' and all other Track B design terms were queried without the \texttt{AND} experimental co-occurrence filter because journal replication archives are already empirical deposits.
      \item[d] To maximize recall for finite-population elite studies whose repository metadata omit conjoint/vignette phrasing, the Stage 2 Dataverse full-index query broadened the left-hand clause to \texttt{(conjoint OR vignette OR experiment OR survey)} paired with pluralized elite/official terms (including ``elite survey'' and ``elites''). A symmetric Stage 3 Crossref check matched ``elite survey'', ``elite conjoint'', and ``elite experiment'' across all 2018--2026 titles and abstracts, adding one additional article (\textit{APSR} 2025).
    \end{tablenotes}
  \end{threeparttable}
\end{table}

\begin{table}[htbp]
  \centering
  \begin{threeparttable}
    \caption{Harvested Records, Deduplicated Candidate Pool, and Included Studies by Journal (2018--2026)}
    \label{tab:candidate_breakdown_journal}
    \footnotesize
    \setlength{\tabcolsep}{4pt}
    \renewcommand{\arraystretch}{1.15}
    \begin{tabular}{l rrr rrrr r}
      \toprule
                       & \multicolumn{3}{c}{\textbf{Raw Harvest (2018--2026)}} & \multicolumn{4}{c}{\textbf{Candidate Pool by Screening Queue}} &                                                                                                                            \\
      \cmidrule(lr){2-4} \cmidrule(lr){5-8}
      \textbf{Journal} & \textbf{Crossref}                                     & \textbf{w/ Abstract}                                           & \textbf{Dataverse} & \textbf{Q1: Elite} & \textbf{Q2: Non-CJ} & \textbf{Q3: Conjoint} & \textbf{Total} & \textbf{Included} \\
      \midrule
      \textit{APSR}    & 1,061                                                 & 910                                                            & 703                & 45                 & 5                   & 13                    & 63             & 8                 \\
      \textit{AJPS}    & 757                                                   & 710                                                            & 569                & 70                 & 8                   & 17                    & 95             & 7                 \\
      \textit{JOP}     & 1,460                                                 & 0\tnote{a}                                                     & 970                & 63                 & 6                   & 18                    & 87             & 10                \\
      \textit{PA}      & 419                                                   & 343                                                            & 325                & 14                 & 4                   & 16                    & 34             & 1                 \\
      \textit{JEPS}    & 291                                                   & 240                                                            & 227                & 28                 & 9                   & 11                    & 48             & 7                 \\
      \midrule
      \textbf{Total}   & \textbf{3,988}                                        & \textbf{2,203}                                                 & \textbf{2,794}     & \textbf{220}       & \textbf{32}         & \textbf{75}           & \textbf{327}   & \textbf{33}       \\
      \bottomrule
    \end{tabular}
    \begin{tablenotes}[flushleft]
      \footnotesize
      \item \textit{Notes:} Crossref counts cover all \texttt{journal-article} records (2018--2026) queried by primary ISSN; Dataverse counts cover datasets published in 2018--2026 within each journal's official Harvard Dataverse collection (\texttt{the\_review}, \texttt{ajps}, \texttt{jop}, \texttt{pan}, \texttt{xps}). Of the 327 deduplicated candidates, 315 carry Crossref article DOIs and 12 are Dataverse-only records; 326 have a linked Harvard Dataverse repository. Sequential stopping ranks were $(K_1, K_2, K_3) = (220, 32, 0)$, yielding 33 included studies (31 from Q1, 2 from Q2, and 0 from Q3; all 75 Q3 candidates remained unscreened under \texttt{E14\_QUOTA\_MET\_UNSCREENED}).
      \item[a] \textit{JOP} does not deposit article abstracts in Crossref; candidate recall for \textit{JOP} therefore relies on article titles and the Stage 2 Harvard Dataverse full-index search.
    \end{tablenotes}
  \end{threeparttable}
\end{table}

The replication archives for these studies were then screened and harmonized with assistance from Google's Co-Scientist Workbench under a pre-specified protocol. I targeted a minimum of 20 usable studies, with quotas to ensure at least five focused on finite-population/elite samples and a further 5 focused on non-conjoint designs. Replication archives were interleaved across journals, and sorted into elite, non-conjoint and conjoint queues. Queue~1 (elite and political-actor keywords: \pv[corp]{220}{q1_total}/\pv[corp]{220}{q1_total} screened $\to$ \pv[corp]{31}{q1_included} included), Queue~2 (non-conjoint designs: \pv[corp]{32}{q2_total}/\pv[corp]{32}{q2_total} screened $\to$ \pv[corp]{2}{q2_included} included), and Queue~3 (remaining general conjoints: \pv[corp]{0}{q3_included}/\pv[corp]{75}{q3_total} unscreened). All studies were screened without inspecting outcome variance ratios. Because broad keyword matching in Queue~1 captured general-population conjoint experiments about politicians alongside genuine elite surveys, exhaustively screening all 252 deposits in Queues~1--2 satisfied the above quotas, triggering the stopping rule before Queue~3. \pv[corp]{11}{pii_purged} archives contained raw email, IP address, or unhashed worker IDs and so I excluded these studies prior to harmonization and permanently deleted any downloaded data. Table~\ref{tab:s2_excl} details all exclusions, and Table~\ref{tab:s3_corpus} lists all \pv[corp]{33}{included_studies} included studies.

\begin{table}[!htbp]
  \centering
  \caption{Deterministic Screening Exclusion Breakdown ($N_{\mathrm{cand}} = \pv[corp]{327}{candidates_total} \to \pv[corp]{33}{included_studies}$ Included, $\pv[corp]{294}{excluded_total}$ Excluded)}
  \label{tab:s2_excl}
  \scriptsize
  \setlength{\tabcolsep}{6pt}
  \renewcommand{\arraystretch}{1.12}

}

\clearpage
\section{Empirical Re-Analysis Details and Robustness Tests}\label{sec:audit_supp}

\subsection{R \texttt{lme4} Benchmark, Moderator Conditioning, and Proportional-Scale Diagnostics}

Table~\ref{tab:s4_lme4} compares the variance-gap estimator with random-slope mixed-effects models (\texttt{lme4}) across seven design subgroups, including a comparison of task-differenced and stacked-profile specifications for forced-choice conjoints ($n = \pv[aud]{311}{n_contrasts_fc_k2}$). Across all \pv[aud]{419}{n_contrasts_ok} contrasts, after adjusting for multiple testing, the two methods agree on 70.6\% of calls ($\kappa = \pv[aud]{0.398}{lme4_kappa}$): both detect heterogeneity in \pv[aud]{114}{lme4_both_bh_n} contrasts, neither in \pv[aud]{182}{lme4_neither_bh_n}, the variance-gap test alone in \pv[aud]{55}{lme4_c4only_bh_n}, and \texttt{lme4} alone in \pv[aud]{68}{lme4_lmeonly_bh_n}.

Disagreements follow two clear patterns. Many variance-gap-only detections (\pv[aud]{41.8}{lme4_c4only_sing_pct}\%) occur where \texttt{lme4} hits a boundary singularity and shrinks the random slope to zero---mostly in short panels with five or fewer tasks (\pv[aud]{74.5}{lme4_c4only_le5_pct}\%). Conversely, \texttt{lme4}-only detections rarely hit the boundary and usually still yield positive variance-gap estimates (\pv[aud]{77.9}{lme4_lmeonly_c4pos_pct}\%). Finally, comparing raw variance estimates directly is distorted by a single 0--100 feeling-thermometer study \citep{animosity2020_ajps} (slope $6.845$). Once standardized by outcome variance ($\hat{\sigma}_\tau^2/\widehat{\mathrm{Var}}(Y)$), the two estimators track each other closely, with a regression slope of \pv[aud]{0.833}{lme4_ols_slope_norm} overall (\pv[aud]{0.966}{lme4_nonconj_ols_slope_norm} outside conjoints) and a median heterogeneity-SD ratio of \pv[aud]{1.176}{lme4_med_sd_ratio}.

\paragraph{Follow-up empirical diagnostics.} To help sharpen the interpretation of the main findings reported in the paper, I conducted three further diagnostic checks:
\begin{enumerate}
  \item \emph{Meta-analytic average and concentration across studies:} Pooling standardized heterogeneity estimates ($\hat{\sigma}_\tau^2/\widehat{\mathrm{Var}}(Y)$, including negative values) across all 33 studies in a random-effects model\footnote{I use a DerSimonian--Laird random-effects model as it avoids Gaussian likelihood assumptions (which is useful since $\hat{\sigma}_\tau^2$ is right-skewed at small $N$), has good convergence properties, and pairs easily with a study-clustered sandwich SE.} yields a mean heterogeneity variance of \pv[aud]{0.1175}{dl_re_mu} (study-clustered SE $= \pv[aud]{0.0281}{dl_re_se_cl}$, 95\% CI [\pv[aud]{0.0625}{dl_re_ci_lo_cl}, \pv[aud]{0.1726}{dl_re_ci_hi_cl}]; unclustered contrast-level SE $= \pv[aud]{0.0072}{dl_re_se}$). On the standard-deviation scale, this equals an individual treatment-effect dispersion of \pv[aud]{0.343}{dl_re_sqrt_sd}\,$\mathrm{SD}(Y)$ (95\% CI [\pv[aud]{0.25}{dl_re_sqrt_ci_lo_cl}, \pv[aud]{0.42}{dl_re_sqrt_ci_hi_cl}]; equal-weight study median \pv[aud]{0.29}{study_eq_sqrt_med}\,$\mathrm{SD}(Y)$). Splitting by specification parity, the \pv[aud]{15}{pooled15_studies_n} studies matching authors' exact pooled models average \pv[aud]{0.063}{exact15_dl_re_mu} (\pv[aud]{0.25}{exact15_dl_re_sqrt_sd}\,$\mathrm{SD}(Y)$), compared with \pv[aud]{0.156}{std18_dl_re_mu} (\pv[aud]{0.40}{std18_dl_re_sqrt_sd}\,$\mathrm{SD}(Y)$) across the \pv[aud]{18}{nonpool18_studies_n} remaining studies. Collapsing multi-level contrasts to unique study--attribute pairs, \pv[aud]{92}{unique_attr_sig}/\pv[aud]{197}{unique_attr_total} (\pv[aud]{46.7}{unique_attr_sig_pct}\%) show BH-significant heterogeneity on at least one level. Among non-conjoint designs, \citet{gift2026_jeps} accounts for \pv[aud]{18}{gift_c4_bh_n}/\pv[aud]{25}{gift_contrasts_n} detections, leaving \pv[aud]{5}{nonconj_no_gift_c4_bh_n}/\pv[aud]{32}{nonconj_no_gift_contrasts_n} (\pv[aud]{15.6}{nonconj_no_gift_c4_bh_pct}\%) across the other six studies.

  \item \emph{Explanatory power of observed moderators (in-sample vs.\ cross-fitted):} Table~\ref{tab:s5_mod} compares authors' published subgroup claims (Panel~A) with covariate-interacted \citet{Lin2013} regressions using each study's observed moderators across \pv[aud]{31}{mod_studies_n} studies (Panel~B). Because in-sample linear interactions overfit upward while unpenalized 5-fold cross-fitting adds out-of-sample estimation noise (which can push $R^2_{\mathrm{het}}$ below zero), both are reported alongside 95\% study-clustered bootstrap confidence intervals (5,000 replications):
        \begin{itemize}
          \item \emph{All contrasts:} Observed moderators explain \pv[aud]{8.5}{mod_pooled_all_r2_pct}\% of pooled heterogeneity variance in-sample (95\% CI [\pv[aud]{-1.9}{mod_pooled_all_ci_lo_pct}\%, \pv[aud]{20.5}{mod_pooled_all_ci_hi_pct}\%], $n = \pv[aud]{404}{mod_pooled_all_n}$; \pv[aud]{15.1}{mod_exact15_pooled_all_pct}\% in exact-pooled studies vs.\ \pv[aud]{7.0}{mod_std18_pooled_all_pct}\% in the remaining studies) and \pv[aud]{-12.0}{mod_cf_pooled_all_r2_pct}\% under cross-fitting (95\% CI [\pv[aud]{-35.4}{mod_cf_pooled_all_ci_lo_pct}\%, \pv[aud]{1.1}{mod_cf_pooled_all_ci_hi_pct}\%], $n = \pv[aud]{410}{mod_cf_all_n}$).
          \item \emph{BH-significant contrasts:} In-sample moderators explain \pv[aud]{6.1}{mod_insample_pooled_sig_r2_pct}\% pooled (95\% CI [\pv[aud]{-4.3}{mod_insample_pooled_sig_ci_lo_pct}\%, \pv[aud]{18.3}{mod_insample_pooled_sig_ci_hi_pct}\%]) and a median of \pv[aud]{4.9}{mod_r2_med_pct_1d}\% ($n = \pv[aud]{159}{mod_c4bh_finite_n}$). Under cross-fitting, they explain \pv[aud]{-3.4}{mod_cf_pooled_sig_r2_pct}\% pooled (95\% CI [\pv[aud]{-25.2}{mod_cf_pooled_sig_ci_lo_pct}\%, \pv[aud]{8.4}{mod_cf_pooled_sig_ci_hi_pct}\%]) and a median of \pv[aud]{0.0}{mod_cf_med_trunc_pct}\% when floored at zero (IQR \pv[aud]{0.0}{mod_cf_med_trunc_pct}\%--\pv[aud]{5.0}{mod_cf_q75_trunc_pct}\%; raw median \pv[aud]{-3.1}{mod_cf_med_raw_pct}\%, $n = \pv[aud]{163}{mod_cf_sig_n}$), leaving \pv[aud]{156}{mod_cf_resid_sig_n}/\pv[aud]{163}{mod_cf_sig_n} (\pv[aud]{95.7}{mod_cf_resid_sig_pct}\%) significantly heterogeneous after conditioning on observed covariates.
        \end{itemize}

  \item \emph{Testing for uniform inattention or response-scale heterogeneity \citep{FiebigEtAl2010}:} Heterogeneity could simply reflect differences in respondent attentiveness, whereby some respondents answer carefully while others guess at random. If each respondent's effects scaled proportionally across all attributes ($\tau_{ia} = s_i \tau_a$), two patterns would hold within a study: the heterogeneity-to-ATE ratio ($\sigma_{\tau,a}/|\tau_a|$) would stay roughly constant across attributes, and respondents reacting more strongly to one attribute would also react more strongly to others ($\mathrm{Cov}(\tau_{ia}, \tau_{ib}) \propto \tau_a\tau_b$). Neither prediction holds across the studies I examine. Across the \pv[aud]{27}{svt_cv_n_studies} studies with at least three attributes showing significant ATEs and positive $\hat{\sigma}_\tau$, the ratio $\hat{\sigma}_\tau/|\hat{\tau}|$ varies by a median factor of \pv[aud]{5.0}{svt_cv_med_ratio}$\times$ between the highest and lowest attribute in the same study (IQR \pv[aud]{3.2}{svt_cv_q25_ratio}$\times$--\pv[aud]{6.7}{svt_cv_q75_ratio}$\times$). Likewise, across \pv[aud]{2,297}{svt_pairs_total} distinct attribute pairs in \pv[aud]{26}{svt_pairs_studies_total} multi-attribute studies, the \pv[aud]{351}{svt_pairs_het_ate} pairs where both attributes have significant ATEs and BH-significant heterogeneity (\pv[aud]{15}{svt_pairs_studies_het_ate} studies) show near-zero sign-aligned cross-attribute correlation: median $\mathrm{sign}(\hat{\tau}_a\hat{\tau}_b)\widehat{\mathrm{Corr}}(\tau_{ia},\tau_{ib}) = \pv[aud]{-0.004}{svt_med_aligned_corr}$ (IQR \pv[aud]{-0.09}{svt_q25_aligned_corr} to \pv[aud]{0.09}{svt_q75_aligned_corr}; \pv[aud]{48.7}{svt_share_aligned_pos_pct}\% positive, only \pv[aud]{2.0}{svt_share_aligned_ge05_pct}\% $\ge 0.5$), and $\hat{\tau}_a\hat{\tau}_b$ explains a median of just \pv[aud]{3.2}{svt_med_r2_tauprod_pct}\% of within-study cross-attribute covariances. These results rule out simple proportional inattention or random-guessing accounts, though they cannot exclude nonlinear scale differences in latent discrete-choice utilities (which can shift choice probabilities unevenly across attributes).
\end{enumerate}

\begin{table}[!htbp]
  \centering
  \caption{Empirical Benchmark of the Variance-Gap Method Against R \texttt{lme4}}
  \label{tab:s4_lme4}
  \scriptsize
  \setlength{\tabcolsep}{3.5pt}
  \renewcommand{\arraystretch}{1.12}
  \begin{tabularx}{\textwidth}{>{\raggedright\arraybackslash}X r r r r r r r r}
    \toprule
    \textbf{Stratum}                                                  & \textbf{$n$} & \textbf{Sing.}     & \textbf{Spearman $\rho$} & \textbf{Pearson $r$} & \textbf{BH Agree} & \textbf{$\kappa$} & \textbf{McNemar $p$} & \textbf{\texttt{lme4} (s)}                                                                                                                                                                                            \\
    \midrule
    All estimable contrasts                                           & 419          & 36.0\%             & 0.545                    & 0.971                & 70.6\%            & 0.398             & 0.279                & 2183.2                                                                                                                                                                                                                \\
    Conjoint designs                                                  & 362          & 38.4\%             & 0.505                    & 0.534                & 70.4\%            & 0.388             & 0.847                & 2108.8                                                                                                                                                                                                                \\
    Non-conjoint RM designs                                           & 57           & 21.1\%             & 0.785                    & 0.996                & 71.9\%            & 0.455             & 0.021                & 74.4                                                                                                                                                                                                                  \\
    Binary forced-choice ($K \ge 2$, task-diff lme4)                  & 311          & 41.2\%             & 0.491                    & 0.451                & 70.1\%            & 0.366             & 0.679                & 760.5                                                                                                                                                                                                                 \\
    Binary forced-choice ($K \ge 2$, stacked-profile lme4 diagnostic) & 311          & 76.8\%$^{\dagger}$ & 0.284                    & 0.350                & ---               & ---               & ---                  & ---                                                                                                                                                                                                                   \\
    Binary independent outcome                                        & 45           & 17.8\%             & 0.770                    & 0.720                & 73.3\%            & 0.490             & 0.006                & 48.6                                                                                                                                                                                                                  \\
    Ordinal / continuous rating                                       & 45           & 15.6\%             & 0.361                    & 0.977                & 64.4\%            & 0.202             & 0.804                & 1326.1                                                                                                                                                                                                                \\
    \bottomrule
    \multicolumn{9}{p{0.97\textwidth}}{\scriptsize\emph{Notes:} Sing.\ reports the \texttt{lme4} boundary-zero singular-fit rate for rows 1--4 and 6--7. $^{\dagger}$For the stacked-profile diagnostic (row 5), only point-estimate correlations ($\rho = 0.284$, $r = 0.350$) and boundary-zero rate ($76.8\%$, $239/311$) were computed; LRT $p$-values, agreement statistics, and standalone runtimes were not separately computed (``---'').} \\
  \end{tabularx}
\end{table}

\begin{table}[!htbp]
  \centering
  \caption{Published Heterogeneity Claims and Preserved-Moderator \citet{Lin2013} Conditioning}
  \label{tab:s5_mod}
  \scriptsize
  \setlength{\tabcolsep}{3.5pt}
  \renewcommand{\arraystretch}{1.12}
  \begin{tabularx}{\textwidth}{>{\raggedright\arraybackslash}X r r r r r r}
    \toprule
    \textbf{Audit Group}                                 & \textbf{Stud.} & \textbf{$n$} & \textbf{Het.\ BH-Sig} & \textbf{Med $\hat{\sigma}_\tau/\mathrm{SD}(Y)$} & \textbf{Med $\widehat{R}^2_{\mathrm{het}}$} & \textbf{Resid.\ $p<0.05$} \\
    \midrule
    \multicolumn{7}{l}{\emph{Panel A: Published author heterogeneity claims}}                                                                                                                                                                \\
    Author reported heterogeneity detected               & 30             & 258          & 107 (41.5\%)          & 0.236                                           & 7.24\%                                      & 89.7\%                    \\
    Author reported null heterogeneity                   & 5              & 56           & 14 (25.0\%)           & 0.305                                           & 3.86\%                                      & 100.0\%                   \\
    Author did not test heterogeneity                    & 10             & 105          & 48 (45.7\%)           & 0.263                                           & 4.52\%                                      & 91.7\%                    \\
    Well-powered subset: Detected                        & 23             & 162          & 64 (39.5\%)           & 0.207                                           & 7.24\%                                      & ---                       \\
    Well-powered subset: Null                            & 4              & 10           & 5 (50.0\%)            & 0.191                                           & 7.01\%                                      & ---                       \\
    Well-powered subset: Untested                        & 9              & 38           & 25 (65.8\%)           & 0.266                                           & 1.68\%                                      & ---                       \\
    \midrule
    \multicolumn{7}{l}{\emph{Panel B: Preserved-moderator \citet{Lin2013} conditioning}}                                                                                                                                                     \\
    All contrasts with preserved moderators              & 31             & 410          & 163 (39.8\%)          & 0.247                                           & 6.43\%                                      & 94.5\%                    \\
    Reproduced moderator Wald $p < 0.05$                 & 27             & 166          & 87 (52.4\%)           & 0.298                                           & 12.02\%                                     & 95.4\%                    \\
    Reproduced moderator Wald $p \ge 0.05$               & 30             & 244          & 76 (31.1\%)           & 0.201                                           & 3.10\%                                      & 93.4\%                    \\
    Reproduced moderator Wald $q^{\mathrm{BH}} \le 0.05$ & 22             & 143          & 75 (52.4\%)           & 0.294                                           & 14.81\%                                     & 97.3\%                    \\
    Reproduced moderator Wald $q^{\mathrm{BH}} > 0.05$   & 30             & 267          & 88 (33.0\%)           & 0.223                                           & 3.44\%                                      & 92.0\%                    \\
    Primary variance-gap BH-sig target (in-sample Lin)   & 25             & 163          & 163 (100.0\%)         & 0.425                                           & 4.92\%                                      & 94.5\%                    \\
    \bottomrule
  \end{tabularx}
\end{table}

\subsection{Pre-Specified Sensitivity Checks (S1--S7) and LOSO Stability}

Table~\ref{tab:s6_sens} and Figure~\ref{fig:s6_sens} summarize all pre-specified sensitivity checks (S1--S7) and leave-one-study-out (LOSO) stability tests. In the S3a lag-persistence diagnostic ($n = \pv[aud]{335}{carry_elig_contrasts_n}$ contrasts across \pv[aud]{24}{carry_elig_studies_n} testable studies), \pv[aud]{11}{carry_overlap_c4bh_n} of the \pv[aud]{13}{carry_bh_contrasts_n} flagged contrasts overlap with variance-gap detections; excluding all \pv[aud]{5}{carry_bh_studies_n} flagged studies leaves \pv[aud]{132}{carry_excl5_c4bh_n}/\pv[aud]{361}{carry_excl5_total_n} (\pv[aud]{36.57}{carry_excl5_c4bh_pct}\%) BH-significant, and dropping adjacent pairs ($|j - k| \ge 2$) leaves median $\hat{\sigma}_\tau^2$ virtually unchanged (\pv[aud]{0.0157}{carry_elig_med_nonadj} vs.\ \pv[aud]{0.0155}{carry_elig_med_prim}; \pv[aud]{79.7}{carry_elig_pos_nonadj_pct}\% vs.\ \pv[aud]{82.7}{carry_elig_pos_prim_pct}\% positive), with only two party contrasts in \citet{thomas2024_ajps} attenuating toward zero.

\begin{table}[!htbp]
  \centering
  \caption{Sensitivity Checks (S1--S7) and Leave-One-Study-Out Stability}
  \label{tab:s6_sens}
  \scriptsize
  \setlength{\tabcolsep}{3.5pt}
  \renewcommand{\arraystretch}{1.12}
  \begin{tabularx}{\textwidth}{>{\raggedright\arraybackslash}p{2.9cm} l >{\raggedright\arraybackslash}p{3.4cm} >{\raggedright\arraybackslash}X}
    \toprule
    \textbf{Check}                                    & \textbf{$n$}  & \textbf{Primary Reference}                                              & \textbf{Sensitivity Finding}                                                                                                                                                                   \\
    \midrule
    S1a: LOSO (33 drops)                              & 419           & Sharpened flip: 2.86\%, Het.\ BH: 40.33\%, $\rho_{\mathrm{lme4}}=0.545$ & Sharpened flip $\in [2.43\%, 3.11\%]$ (max shift 0.43~pp); Het.\ BH $\in [36.57\%$ (143/391, drop Frederiksen)$, 42.26\%]$ (max shift 3.76~pp).                                                \\
    S1b: Drop top-2 studies                           & 348           & Sharpened flip: 2.86\%, Het.\ BH: 40.33\%                               & Drop top-2 contrast studies: flip 2.87\%, Het.\ BH 44.54\%. Drop top-2 discovery-count studies: Het.\ BH 34.15\% (24 studies).                                                                 \\
    S2a: FC cross-task vs.\ naive                     & 311           & Cross-task Het.\ BH: 37.30\%, $\hat{V}(q)$ flip: 2.25\%                 & Naive Het.\ BH: 35.69\% ($+1.61$~pp diff); flip 2.57\% ($-0.32$~pp); 14/311 sign reversals ($C_{\mathrm{cross}}>0, C_{\mathrm{naive}}<0$).                                                     \\
    S2b: Rating \& no-tie FC                          & 36 / 15       & Unrestricted FC ($n=296$): Het.\ BH 38.51\%                             & No-tie FC ($n=15$): Het.\ BH 13.33\%. Paired rating profile vs.\ cross-task: \emph{World Bank} 3/8 vs.\ 1/8; \emph{Frederiksen} 26/28 vs.\ 27/28.                                              \\
    S3a: Lag-1 test ($T_{\mathrm{carry}}$)            & 335           & 24 eligible studies ($J\ge 4$ or $T\ge 4$)                              & Flagged BH $\le 0.05$: 13/335 contrasts in 5/24 studies (20.8\%); excl.\ 5 studies: 132/361 (36.57\%); non-adj $\hat{\sigma}_\tau^2$ $\rho=0.788$.                                             \\
    S3b: Round FE \& fatigue (RT)                     & 413 / 401     & Pooled med $\hat{\sigma}_\tau^2 = 0.01726$                              & RFE med $0.01683$ ($\rho=0.9784$); RT med $0.01660$ ($\rho=0.9796$); negligible fatigue distortion.                                                                                            \\
    S4: Finite-pop.\ tiers                            & 80 / 27 / 312 & Tier~1 $q_{\mathrm{doc}}$ flips: 0/80                                   & Toral ($q=0.892$): med $-5.1\%$ (max $-10.2\%$) SE cut; Tier~3a Het.\ BH 29.6\% (1/27 $q=1$ flip); Tier~3b Het.\ BH 42.9\%.                                                                    \\
    S5: Restricted/nested designs                     & 324           & Full corpus: Het.\ BH 40.33\%, sharpened flip 2.86\%                    & Excl.\ restricted/nested ($n=324$): Het.\ BH 41.05\%, sharpened flip 3.40\%. Vecchiato common-support matches WLS (1/17); drop Eady copartisan: 40.43\%.                                       \\
    S6: Survey weights ($n=5$)                        & 84            & Linear H\'ajek med $\hat{\sigma}_\tau^2 = 0.02167$ (34/84 BH)           & Unweighted med $0.02526$ ($\rho=0.9663$); naive $w_i^2$ DEFF inflates variance $1.14\times$--$1.81\times$.                                                                                     \\
    S7: $\alpha$, CR2, $V_{\mathrm{lin}}$, Sec.\ Out. & 419 / 183     & Primary $\alpha=0.05$: flip 2.86\%, Het.\ BH 40.33\%                    & BY(0.05) 32.94\%, corpus-BH 41.53\%, BH(0.01) 31.98\%, BH(0.10) 47.49\%. $V_{\mathrm{lin}}(1) \le 0$: 0/419. Small-$N$ CR2: 0/8. Complete-$J$: $\rho=0.9903$. Sec.\ outcomes: 74/183 (40.4\%). \\
    \bottomrule
  \end{tabularx}
\end{table}

\begin{figure}[!htbp]
  \centering
  \includegraphics[width=0.95\textwidth]{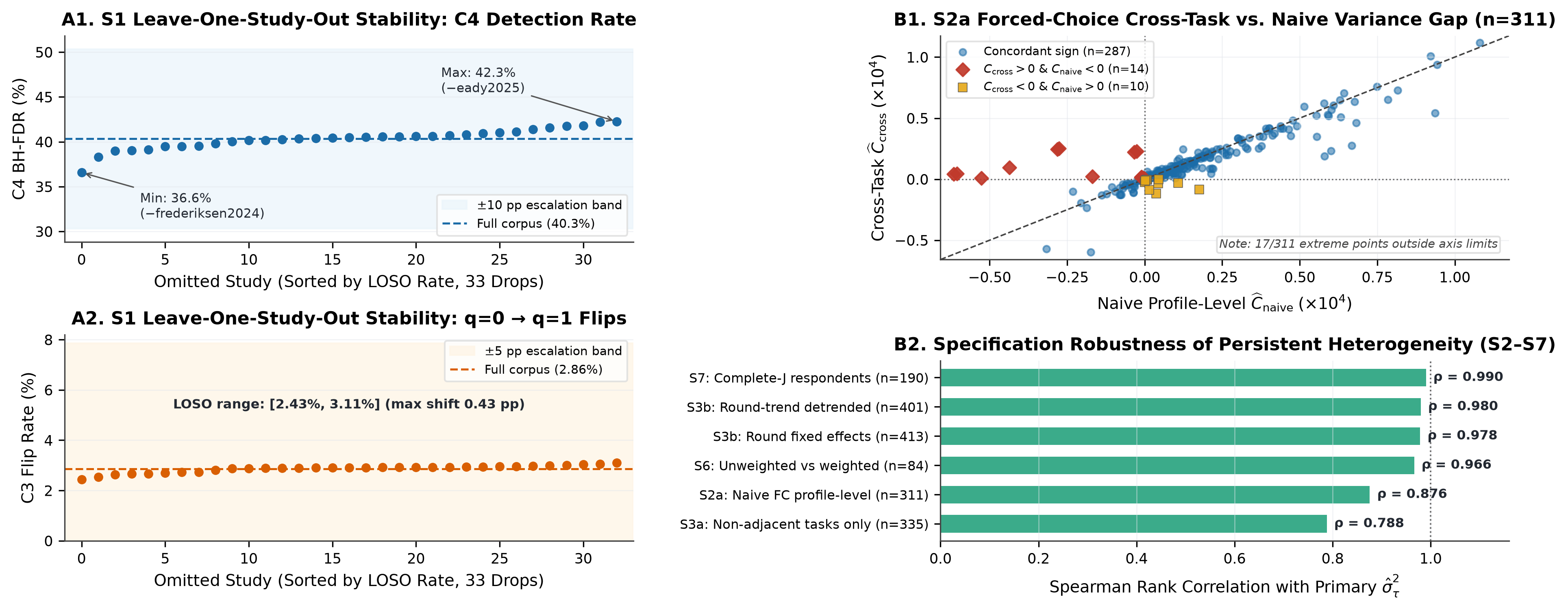}
  \caption{Leave-one-study-out (LOSO) stability of sharpened-variance $q=0 \to 1$ significance flips and variance-gap discovery shares across all 33 studies alongside S2--S7 sensitivity diagnostics (multiple comparisons adjusted).}
  \label{fig:s6_sens}
\end{figure}

\subsection{Implementation Notes, Software Verification, and Methodological Caveats}

\paragraph{Study-specific implementation and design-routing notes.} I applied six study-specific adjustments during the re-analysis of empirical studies:
\begin{enumerate}
  \item \emph{Task-constant forced-choice contrasts:} Seven contrasts across \citet{jiang2026_apsr} (\texttt{attr\_dimension}, 3 levels) and \citet{driscoll2022_jop} (\texttt{attr\_court\_type}, 4 levels) do not vary within paired tasks ($\Delta X_{it} \equiv 0$) and are unidentifiable under cross-task differencing, leaving \pv[aud]{419}{n_contrasts_ok} estimable primary contrasts out of \pv[corp]{426}{n_contrasts_total}.
  \item \emph{Sum-constrained binary attributes:} In \citet{castanhosilva2023_jeps} (24 contrasts), 12 binary issue-priority indicators sum identically to 2 per profile; main attributes (\texttt{a1}--\texttt{a4}) were estimated jointly, and each priority indicator was estimated alongside \texttt{a1}--\texttt{a4} to avoid exact collinearity.
  \item \emph{Prohibited combinations and nested designs:} Prohibited combinations in \citet{vecchiato2025_jeps} (17 contrasts) were handled via common-support stratification (matching WLS in Table~\ref{tab:s6_sens}: 1/17 BH-sig); nested arms in \citet{gift2026_jeps} were estimated on the common-support split; single-profile \citet{barnett2025_jop} ($K=1$) used standard factorial routing rather than $K \ge 2$ cross-task differencing; and \citet{blair2025_ajps} and \citet{eady2025_apsr} followed standard $K=2$ forced-choice routing (excluding respondent-constant \texttt{attr\_party\_\allowbreak pol\_copartisan} in \citet{eady2025_apsr} shifts corpus BH discovery by $+0.10$~pp to $40.43\%$).
  \item \emph{Respondent-constant stratum fixed effects:} Stratum fixed effects were included for \citet{heinzel2026_jop} (international-organization stratum) and \citet{martin2021_jeps} (55-town stratum), while within-respondent \texttt{issue\_ID} in \citet{youthwings2026_jop} was excluded from respondent-constant FEs to preserve within-respondent scores.
  \item \emph{Large-panel \texttt{lme4} fallback:} On \citet{frederiksen2024_jop} ($239{,}356$ rows across 5 countries), correlated random-slope REML timed out on a single worker; the pre-specified uncorrelated random-slope fallback \texttt{(1|respondent) + (0 + xc|respondent)} with 50:50 ML LRT converged on all 28/28 contrasts.
  \item \emph{Collinear Lin-interacted moderator cells:} Under full \citet{Lin2013} treatment-by-moderator interaction, 6 of \pv[aud]{410}{mod_contrasts_n} contrasts (4/\pv[aud]{163}{mod_c4bh_total_n} variance-gap BH-sig) had collinear design matrices; both finite (\pv[aud]{154}{mod_resid_sig_n}/\pv[aud]{159}{mod_c4bh_finite_n} $= \pv[aud]{96.9}{mod_resid_sig_fin_pct}\%$) and total (\pv[aud]{154}{mod_resid_sig_n}/\pv[aud]{163}{mod_c4bh_total_n} $= \pv[aud]{94.5}{mod_resid_sig_tot_pct}\%$) residual-significance denominators are reported alongside the 5-fold cross-fitted rate (\pv[aud]{156}{mod_cf_resid_sig_n}/\pv[aud]{163}{mod_cf_sig_n} $= \pv[aud]{95.7}{mod_cf_resid_sig_pct}\%$).
\end{enumerate}

\paragraph{Software verification.} The reference Python package \texttt{clustered\_errors} (\texttt{pkg/}) implements the complete Proposition~1 estimator, multi-attribute and forced-choice cross-task modules, covariate/\citet{Lin2013} conditioning, round-fatigue models, survey weights, and lag-persistence diagnostics. It also matches an independent blind re-implementation to numerical precision ($\le 7.58 \times 10^{-15}$ max absolute discrepancy). A zero-dependency R companion package \texttt{clusterederrors} (\texttt{rpkg/clusterederrors/}) implements the four-step practitioner workflow (two-arm, CR2, survey-weighted, multi-attribute factorial, forced-choice conjoint, lag-1 carryover, and moderator-$R^2$ routines), passes \texttt{R CMD check} cleanly, and matches the reference Python implementation across all ten cross-language parity suites ($\le 1.52 \times 10^{-14}$ max absolute discrepancy).

\paragraph{Remaining methodological caveats.} There are three general caveats that should qualify interpretation of the empirical re-analysis:
\begin{enumerate}
  \item \emph{Small-$(N, J)$ symmetric Wald CI skewness:} Symmetric $\mathrm{SE}_{\mathrm{IF}}$ Wald intervals for $\hat{\sigma}_\tau^2$ can under-cover in the left tail at small $N$ (e.g., \citealt{bush2024_apsr}, $N=85$; \citealt{jiang2026_apsr}, $N=159$) due to finite-sample right skewness. Hence, all headline significance claims rely on the calibrated one-sided $T / T_{\mathrm{IF}}$ tests.
  \item \emph{Undocumented elite sampling frames:} Four elite surveys (\citealt{bush2024_apsr,heinzel2026_jop,jiang2026_apsr,youthwings2026_jop}; 27 contrasts) omit an exact frame size $M$, so finite-population inference is bounded via $q=0$, $q=1$.
  \item \emph{Specification parity:} All 33 archives were verified exactly against authors' original published estimates (14 exact and 19 minor-difference matches across Marginal Means, subgroup/interaction, and mixed-effects specifications). Under the standardized pooled-AMCE audit specification reported in Main Table~3 and Table~\ref{tab:s3_corpus} (\texttt{Spec.}\ column), \pv[aud]{15}{pooled15_studies_n}/33 studies (\pv[aud]{157}{pooled15_contrasts_n} contrasts, including \citet{heinzel2026_jop} with its respondent-constant IO stratum FEs) match every estimable contrast's published point estimate within $\le 5 \times 10^{-5}$ (\pv[aud]{168}{exact_individual_1e4_n} individual contrasts across all studies match within $\le 10^{-4}$, with 0 significance flips against authors' published SEs in either set), alongside \pv[aud]{18}{nonpool18_studies_n}/33 studies (\pv[aud]{262}{nonpool18_contrasts_n} contrasts) whose published headlines reported Marginal Means, subgroup splits, interactions, or alternate estimators. Both groups show nearly identical detection rates (\pv[aud]{39.49}{pooled15_c4bh_pct}\% vs.\ \pv[aud]{40.84}{nonpool18_c4bh_pct}\%) and sharpened-variance flip rates (\pv[aud]{3.82}{pooled15_flip_c3_pct}\% vs.\ \pv[aud]{2.29}{nonpool18_flip_c3_pct}\%), with smaller untruncated dispersion in the exact-pooled group (\pv[aud]{0.25}{exact15_dl_re_sqrt_sd} vs.\ \pv[aud]{0.40}{std18_dl_re_sqrt_sd}\,$\mathrm{SD}(Y)$).
\end{enumerate}

\section{Use of Artificial Intelligence Tools}\label{sec:ai_supp}

An earlier version of this paper formed part of my doctoral thesis, defended in 2020. This version updates the analysis and argumentation, building on more recent peer-reviewed studies and tailoring the paper to speak more narrowly to repeated-measures designs.

In accordance with the Cambridge University Press Research Publishing Ethics Guidelines and \emph{Political Analysis} policy, this section details all generative AI assistance used in this study.

\paragraph{Authorship and Accountability.}
No AI tool is listed as an author. The author takes sole responsibility for all derivations, code, empirical results, citations, and text.

\paragraph{Tools, Versions, Dates, and Access.}
Three AI tools were used:
\begin{itemize}
  \item \textbf{Google DeepMind Co-Scientist Workbench} (with embedded access to \texttt{Gemini 4 Neon}; used December 2026): accessed via non-financial early research access (not yet publicly available) provided by Google DeepMind \citep{gottweis2026accelerating}.
  \item \textbf{Claude} (Anthropic, \texttt{Fable 5.2}; used November--December 2026): commercially available via Anthropic (\url{https://claude.ai} and API).
  \item \textbf{Astra} (used December 2026): AI-assisted scientific review tool used for independent technical, methodological, and mathematical proof audits of the manuscript and Online Supplement.
\end{itemize}
No AI tool is required to replicate the paper. The Lean~4 proof archive, \texttt{clustered\_errors} and \texttt{clusterederrors} packages, Monte Carlo simulations, empirical harmonization pipeline, and \texttt{ggplot2} figure scripts run deterministically using standard open-source software (Lean~4, Python, and R).

\paragraph{Scope of Use.}
AI tools were used for: (i)~writing, refactoring, and checking Python and R code for the packages, simulations, empirical harmonization, and figure generation; (ii)~assisting with deterministic archive screening under a pre-specified, hash-locked protocol (Section~C); (iii)~drafting Lean~4 proof scripts; and (iv)~drafting assistance, restructuring, copy-editing, and independent technical/proof review of the manuscript and Online Supplement. No AI tool was used to generate or edit visual images directly; all main text figures are rendered programmatically from verified data via \texttt{ggplot2} scripts.

\paragraph{Verification, Credit, and Third-Party Material.}
All core finite-sample algebraic identities, exact expectations, variance bounds, and influence-function derivative identities were checked by the Lean~4 kernel (with asymptotic limit and CLT arguments verified analytically), and all estimators were verified against an independent blind re-implementation. All 33 replication datasets are cited in the main text, References, and Table~\ref{tab:s3_corpus}. Every cited work and bibliographic entry was verified against primary sources by the author.

\paragraph{Modifications and Proprietary Information.}
All three tools were used off the shelf with no fine-tuning, custom training, or model modification. No proprietary or personally identifiable respondent data were supplied to any tool: 11 candidate Dataverse archives containing raw PII were excluded and removed prior to harmonization, and only public replication archives were analyzed.

\paragraph{Competing Interests and Potential Bias.}
The author received no financial compensation from Google DeepMind or Anthropic. Early research access to Co-Scientist Workbench is disclosed in the title footnote and Declarations. To mitigate potential AI-induced biases and coding errors, archive screening was outcome-blinded, core algebraic and expectation identities were machine-checked, estimators were checked against a blind re-implementation, and all references were verified against primary publications.

\bibliographystyle{plainnat}
\bibliography{references}